\documentclass[amsmath, amssymb, twocolumn, showpacs, superscriptaddress, longbibliography, floatfix, nofootinbib, aps, prx]{revtex4-2}

\usepackage{amsfonts, bm}
\usepackage{mathtools}
\usepackage[pdftex]{graphicx}
\usepackage{import}
\usepackage{ulem}
\usepackage{scalerel}
\usepackage{nccmath}
\usepackage{empheq}
\usepackage{lipsum}
\usepackage{xfrac}
\usepackage{tabularray}

\usepackage[breaklinks,hypertexnames=false]{hyperref}
\hypersetup{colorlinks,linkcolor={magenta},citecolor={blue},urlcolor={blue}} 

\usepackage{braket}
\usepackage{xcolor}

\usepackage[capitalize]{cleveref}
\usepackage{glossaries}
\glsdisablehyper

\newacronym{mbs}{MBS}{Majorana bound state}
\newacronym{mzm}{MZM}{Majorana zero mode}
\newacronym{abs}{ABS}{Andreev bound state}
\newacronym{fi}{FI}{ferromagnetic insulator}
\newacronym{jj}{JJ}{Josephson junction}
\newacronym{cpr}{CPR}{current-phase relation}

\usepackage{array}
\usepackage[margin=0.9in]{geometry}
\usepackage[utf8]{inputenc}
\usepackage[inline,shortlabels]{enumitem}
\usepackage[caption=false]{subfig}
\usepackage{multirow}

\usepackage{sidecap,tikz}
\definecolor{lime}{HTML}{A6CE39}
\DeclareRobustCommand{\orcidicon}{\hspace{-1mm}
	\begin{tikzpicture}
		\draw[lime, fill=lime] (0,0) 
		circle [radius=0.16] 
		node[white] {{\fontfamily{qag}\selectfont \tiny \,ID}};
		\draw[white, fill=white] (-0.0525,0.095) 
		circle [radius=0.007];
	\end{tikzpicture}
	\hspace{-3mm}
}
\foreach \x in {A, ..., Z}{\expandafter\xdef\csname orcid\x\endcsname{\noexpand\href{https://orcid.org/\csname orcidauthor\x\endcsname}
		{\noexpand\orcidicon}}
}

\def\be{\begin{equation}}
\def\ee{\end{equation}}
\def\bea{\begin{eqnarray}}
\def\eea{\end{eqnarray}}
\def\bmat{\begin{pmatrix}}
\def\emat{\end{pmatrix}}
\def\bs{\begin{split}}
\def\es{\end{split}}

\newcommand{\up}{\uparrow}
\newcommand{\dw}{\downarrow}

\newcommand{\sgn}{\textrm{sgn}}

\let\Re\undefined
\let\Im\undefined
\DeclareMathOperator{\Re}{\mathfrak{Re}}
\DeclareMathOperator{\Im}{\mathfrak{Im}}

\DeclareMathOperator{\arctanh}{arctanh}
\newcommand{\quarc}{Quantum Advanced Research Center (QuARC), Consejo Superior de Investigaciones Cient{\'i}ficas (CSIC), Sor Juana In{\'e}s de la Cruz 3, 28049 Madrid, Spain}
\newcommand{\icmm}{Instituto de Ciencia de Materiales de Madrid (ICMM), Consejo Superior de Investigaciones Cient{\'i}ficas (CSIC), Sor Juana In{\'e}s de la Cruz 3, 28049 Madrid, Spain}

\begin{document}

\title{Optimizing Majorana parity qubits in hybrid quantum-dot-based Kitaev chains}

\author{Miguel Alvarado}
\email{miguel.alvarado@csic.es}
\affiliation{\quarc}\affiliation{\icmm}
\author{D. Michel Pino}
\affiliation{\quarc}\affiliation{\icmm}
\author{Maria Jos\'e Calder\'on}
\affiliation{\quarc}\affiliation{\icmm}
\author{Rub\'en Seoane Souto}
\affiliation{\quarc}\affiliation{\icmm}
\author{Ram\'on Aguado}
\email{ramon.aguado@csic.es}
\affiliation{\quarc}\affiliation{\icmm}
\date{\today}

\begin{abstract}
Artificial Kitaev chains, built from quantum-dots coupled through superconductor-semiconductor hybrid segments, offer a bottom-up route to Majorana zero modes. Recent experiments have demonstrated sweet-spots, single-shot parity readout and coherent parity oscillations between two chains, realizing the first Majorana parity qubit. As qubit operations are not topologically protected, the coupler between the chains is critical for coherence. We develop a microscopic framework for hybrid quantum-dot arrays including $1/f$ charge noise, linking qubit dynamics and dephasing directly to experimental gate voltages. We uncover the distinct dephasing regimes and their underlying microscopic mechanisms, and show that replacing a normal quantum-dot coupler with a proximitized hybrid segment introduces noise sweet-spots and suppresses near-resonance dephasing. Together with holistic, noise-aware optimization of the Majorana sweet spots, this architecture enables fast ($\sim 100$~MHz) coherent operations with quality factors above $10^2$ in extended chains.
\end{abstract}

\maketitle

\section{Introduction}

Pairs of spatially separated Majorana zero modes (MZMs) define a fermionic mode whose occupation, the fermion parity, is encoded nonlocally and is therefore insensitive to local perturbations~\cite{Kitaev2001,Nayak2008,Alicea2012}. Together with their non-Abelian exchange statistics, this property underlies proposals for topologically protected qubits~\cite{Nayak2008,Alicea2012}.

Arguably, the most extensively studied route to MZMs relies on hybrid semiconductor-superconductor devices \cite{PITAVIDAL20271}, such as proximitized semiconductor nanowires with strong spin-orbit coupling in a magnetic field~\cite{Lutchyn2010,Oreg2010,Aguado2017}, a platform that has recently enabled interferometric single-shot parity measurements in InAs-Al hybrid devices~\cite{Aghaee2025}, as well as loop measurements in a so-called tetron device~\cite{Aghaee2025tetron}. A complementary, bottom-up route is to build a Kitaev chain (KC)~\cite{Kitaev2001} site by site from quantum-dots (QDs) coupled through superconductor-semiconductor hybrid segments~\cite{Sau2012,Leijnse2012,Fulga2013}, where both the chain length and each of its components can be controlled individually. This allows MZMs to be tuned at will and their emergence to be followed step by step, rather than inferred indirectly through elaborate measurement protocols~\cite{Aghaee2023} in extended systems, where disorder, device inhomogeneities and competing subgap states can complicate the interpretation of Majorana signatures~\cite{Prada2020}. 

\begin{figure}[t!]
  \centering
  \includegraphics[width=\columnwidth]{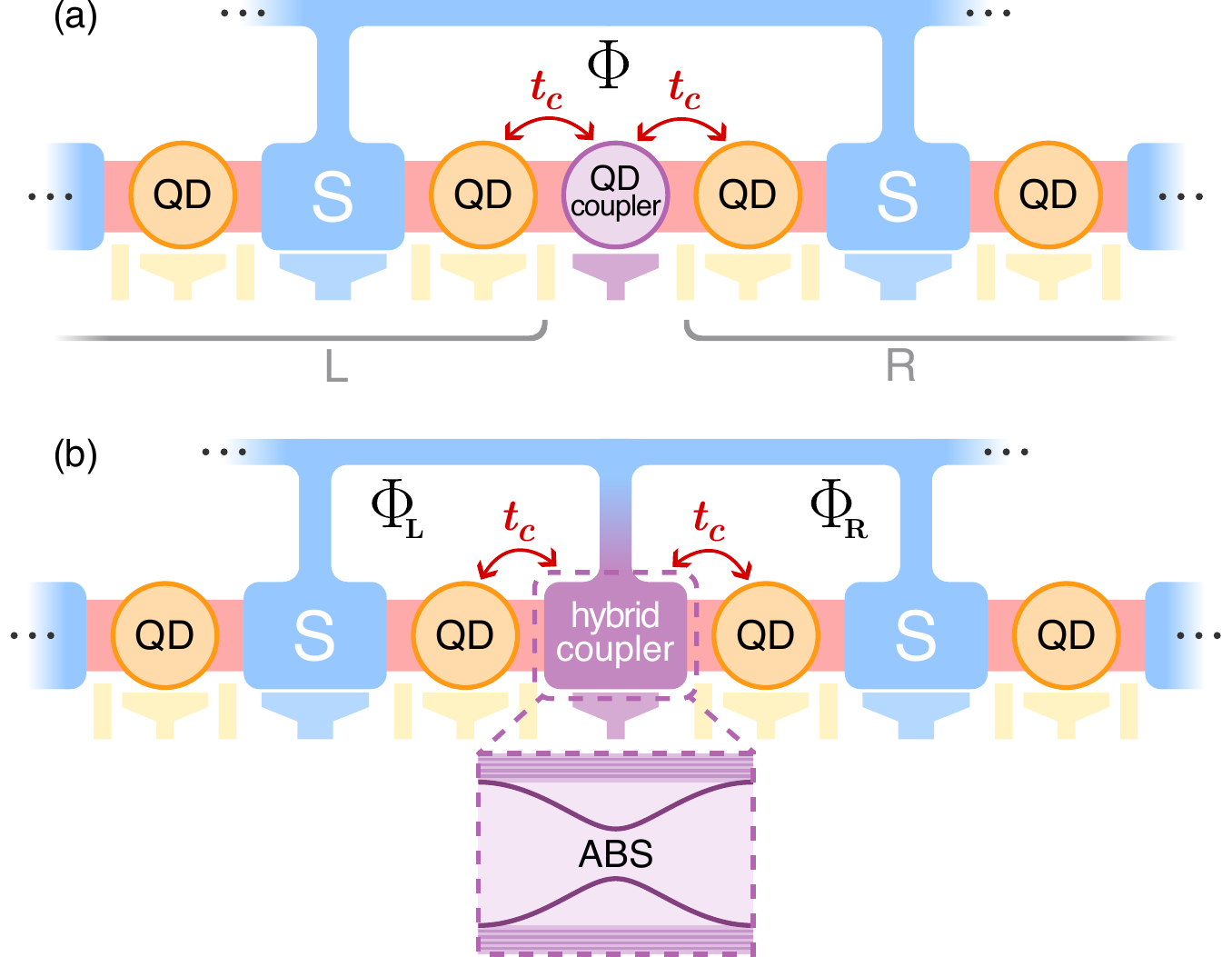}
  \caption{
{\bf Schematics of a Kitaev parity qubit with two different coupler designs}. Each Kitaev chain, left (L)/right (R) in the plot, is formed by an array of quantum-dots (QDs, orange circles) coupled through a hybrid semiconductor-superconductor segment (S, blue), that mediates ECT and CAR between the QDs.
(a)~The inner-dots are coupled through a QD coupler
with tunneling amplitudes $t_c$. A superconducting loop
threaded by an external flux $\Phi$ controls the phase difference between the two chains.
(b)~The central dot is replaced by a hybrid segment coupler (purple).
The three inner hybrids now form two superconducting loops threaded by fluxes
$\Phi_L$ and $\Phi_R$. The blow-up (dashed box) sketches the spectrum of the hybrid, where Andreev bound states, separated from the  quasiparticle continuum, mediate the coupling between chains.}
  \label{fig:schematics}
\end{figure}

By electrostatically balancing the elastic cotunneling (ECT) and crossed Andreev reflection (CAR) mediated by the hybrid segments~\cite{Liu2022,Souto2022}, even a two-dot chain hosts poor man's MZMs at a so-called sweet-spot~\cite{Leijnse2012}. Such Majorana sweet-spots have been demonstrated in two-site chains in nanowires~\cite{Dvir2023} and two-dimensional electron gases~\cite{tenHaaf2024}, and in three-site chains with enhanced stability~\cite{Bordin2025,Bas-Haaf2025}, while single-shot readout of the fermion parity of a minimal Kitaev chain has recently been achieved~\cite{vanloo2026}.

In a generic Majorana parity qubit, the logical states are encoded in the joint fermion parities of two pairs of MZMs, and coherent operations rely on a coupling term that induces parity oscillations. In the specific context of KCs, this is achieved by introducing a tunable tunnel coupling between the adjacent QDs of two chains~\cite{Tsintzis2024,Pino-Kitmon24}. This architecture recently enabled the first experimental observation of coherent parity oscillations, successfully demonstrating a Majorana parity qubit~\cite{Exp2607}. Theoretically, the corresponding Rabi and Ramsey dynamics for tunnel-coupled two-site chains have been analyzed in the presence of charge noise, leakage, and inter-chain coupling fluctuations~\cite{PRB111075416}. More recently, it has been shown that even for long chains featuring exponentially protected MZMs, coherence remains ultimately limited by fluctuations in the coupler~\cite{Theory2610}, although the topological protection of the chains can still be extracted through suitable protocols. Consistently, phenomenological studies indicate that adding static disorder to the effective Kitaev parameters prevents longer chains from systematically improving qubit coherence~\cite{Theory2609}.

These results point to the coupler as the main limiting factor in Majorana parity qubits with well-separated MZMs, 
whose performance ultimately depends on the microscopic details of the device. How these details determine the conversion of noise into qubit dephasing remains, however, largely unexplored. In this work, we address this question with a qubit model for a Majorana parity qubit built directly on a microscopic description of the hybrid QD array~\cite{Alvarado2026}. Within this framework, the inter-chain coupling and its fluctuations are derived from the physical building blocks of the device and directly linked to the gate voltages and the flux tuned in experiments, which allows us to trace, at the microscopic level, how each noise source enters the qubit Hamiltonian. 

We compare two coupler implementations: a normal QD coupler and a proximitized hybrid coupler. While both induce local boundary renormalizations on the adjacent inner-dots, the hybrid coupler operates through the same subgap Andreev bound state (ABS) physics as the intra-chain links, simultaneously mediating ECT and CAR processes. To obtain analytical insight, we first integrate out the hybrid segments perturbatively; we then validate and extend these results using exact single-particle Bogoliubov--de Gennes (BdG) simulations that include all hybrids and the central coupler explicitly, cf. Sec. \ref{sec:discussion} for details.
Including $1/f$ noise in all relevant control parameters, we show that the coupler type sets which fluctuations dominate the qubit dephasing, and find that the hybrid coupler yields the best qubit performance. By analyzing the qubit dynamics, we further identify optimal operating regimes enabling fast ($\sim 100$~MHz) coherent operations with high quality factors.

The paper is organized as follows. In Sec.~\ref{sec:model} we introduce the microscopic model of the hybrid QD array. In Sec.~\ref{sec:qubit} we discuss the resulting analytical Josephson potentials and qubit models considering different coupler schemes and their effect on the qubit spectrum. Section~\ref{sec:dynamics} is devoted to the qubit dynamics, where we analyze in detail the dephasing induced by $1/f$ noise for each coupler, comparing the full numerical results with the approximated analytical expressions. Finally, we discuss in Sec.~\ref{sec:discussion} how to optimize the dephasing and quality factors across minimal and extended chains and provide some ideas towards experimentally implementing this optimization protocol.
Additional technical details are relegated to the Appendices: App.~\ref{app:low_energy_projection} contains the key-elements for the derivation of the effective Josephson potentials, App.~\ref{app:effective-josephson-pot} details the mapping to the idealized Kitaev model, and App.~\ref{app:MP} expands on the microscopic connection with the Majorana quality in Josephson junctions. The full analytical derivations and remaining technical details are developed in the Supplemental Material (SM).

\section{Microscopic Kitaev segments\label{sec:model}}

While idealized Kitaev models provide a foundational starting-point to understanding the Majorana parity qubit, they inherently neglect the complex mesoscopic nature of the experimental building blocks. In QD-based architectures, the central proximitized segment is governed by rich subgap physics such as the finite superconducting (SC) gap, the quasiparticle continuum, and the emergence of spin-split ABSs~\cite{Alvarado2026}. Accounting for these microscopic degrees of freedom is essential to understand how the hybrid segment modifies the low-energy dynamics, the sweet-spot conditions, and ultimately, the coherence time of the parity qubit.

To describe the KC microscopically, we model a spinful chain formed by QDs (odd sites) coupled through semiconductor-superconductor hybrid segments (even sites).  The total Hamiltonian of the system is $h_{kc} = h_0 + h_T + h_S$, where the local chain contribution is given by
\be \label{eq:micro_h0}
h_{0} = \sum^L_{i=1} \sum_{\sigma} \, (\mu_{i}+s_\sigma  V_{z,i}) \, \hat{n}_{i,\sigma} \, ,
\ee 
where $L$ is the total length of the chain and $\hat{n}_{i,\sigma}$ is the number operator on site $i$ with spin $\sigma=\up, \dw$.
The QDs and hybrid segments are characterized by their local chemical potentials $\mu_i$ (specifically, $\mu_{2j-1}\equiv \mu_{j}$ on the QDs and $\mu_{2j} \equiv \mu_{s,j}$ on the proximitized semiconductor segments), which can be tuned by independent electrostatic gates, and local Zeeman energies $V_{z,i}= g_i \,\mu_B \, B/2$ along the $z$-axis ($s_{\up, \dw} = \pm 1$). 

\begin{table*}[t!]
\centering
\begin{tabular}{|@{\hspace{1cm}} l  @{\hspace{1cm}}|@{\hspace{1cm}}  l @{\hspace{1cm}}|}
    \hline\hline 
    & \\ [-8pt]
    \textbf{Local Parameters [$H_0$, Eq.~\eqref{eq:chain_hamiltonian_0}]} & \textbf{Non-Local Couplings [$H_T$, Eq.~\eqref{eq:chain_hamiltonian_t}]} \\ [2pt] \hline  
    & \\ [-8pt]
    $\delta\epsilon_{\up/\dw} = - \dfrac{t^2[\mu_s \mp V_{z,s}\cos(\theta)]}{\Gamma_s^2 + \mu_s^2 - V_{z,s}^2}$ & 
    $t_{\up/\dw} = -\dfrac{t^2[\mu_s\cos(\theta) \mp V_{z,s}]}{\Gamma_s^2 + \mu_s^2 - V_{z,s}^2}$ \\ [8pt]
    $V_y = \dfrac{t^2 \, V_{z,s}\sin(\theta)}{\Gamma_s^2 + \mu_s^2 - V_{z,s}^2}$ & 
    $\alpha = \dfrac{t^2 \mu_s \sin(\theta)}{\Gamma_s^2 + \mu_s^2 - V_{z,s}^2}$ \\ [8pt]
    $\Delta_s = \dfrac{t^2 \, \Gamma_s}{\Gamma_s^2 + \mu_s^2 - V_{z,s}^2}$  & 
    $\Delta_p = \dfrac{t^2 \, \Gamma_s \sin(\theta)}{\Gamma_s^2 + \mu_s^2 - V_{z,s}^2}$ \\ [8pt]
    --- & 
    $\Delta_x = \dfrac{t^2 \, \Gamma_s \cos(\theta)}{\Gamma_s^2 + \mu_s^2 - V_{z,s}^2}$ \\ [-8pt]
    & \\ 
    \hline\hline
\end{tabular}
\caption{
{\bf Effective low-energy parameters definition:} Microscopic expressions for the effective low-energy parameters in Eqs.~\eqref{eq:chain_hamiltonian_0} and \eqref{eq:chain_hamiltonian_t} induced by the proximitized hybrid segments, governed by the cotunneling denominator $\Lambda_s = \Gamma_s^2 + \mu_s^2 - V_{z,s}^2$.
}
\label{tab:micro_parameters}
\end{table*}

The tunneling contribution between neighboring sites $h_T = h_t + h_t^{so}$ includes spin-conserving and spin-orbit-induced spin-flip terms parameterized by the hopping strength $t_i$ and the relative angle $\theta_i$, originating from spin-orbit coupling (SOC):
\begin{subequations} 
\bea
h_{t} &=& \sum_{i=1}^{L-1}\sum_\sigma \, t_i \, \cos (\theta_i/2)\, c_{i+1,\sigma}^\dag c_{i,\sigma}  + {\rm H.c.} \, ,   \quad \\
h^{so}_{t} &=& \sum_{i=1}^{L-1}\sum_\sigma \, t_i \, \sin(\theta_i/2) \, s_\sigma \, c_{i+1,\sigma}^\dag c_{i,\bar{\sigma}} + {\rm H.c.} \, , \quad
\eea
\end{subequations}
where $c_{i,\sigma}^\dagger$ ($c_{i,\sigma}$) are the electron creation (annihilation) operators on site $i$ with spin $\sigma$, where $\bar{\sigma}$ is the opposite spin.

In the hybrid region, the superconducting contribution $h_S = h_{s,0} + h_{s,T}$ describes the coupling of the even sites of the chain to grounded SC leads following:
\begin{subequations} \label{eq:micro_hs}
\bea
h_{s,0} &=& \sum_{i=2j}^{L-1}\sum_{{k}}\sum_\sigma \, \xi_{i,k} \,d^\dagger_{{k}\sigma} d_{{k}\sigma} + \Delta_i \, d^\dagger_{{k}\up}d^\dagger_{-{k}\dw} + {\rm H.c.} \, \qquad \\
h_{s,T} &=& \sum_{i=2j}^{L-1} \sum_{{k}} \sum_\sigma \, t_{s,i}\, c_{i,\sigma}^\dag d_{k,\sigma}  + {\rm H.c.} 
\eea
\end{subequations}  
Here, $h_{s,0}$ models each grounded SC lead as an effective quasi-1D tight-binding reservoir with kinetic dispersion $\xi_{i,k}$; electron creation (annihilation) operators $d_{k\sigma}^\dagger$ ($d_{k\sigma}$), and intrinsic pairing amplitude $\Delta_i$ (which may include intrinsic SC phases), while $h_{s,T}$ accounts for the tunneling coupling $t_{s,i}$ between each lead and the corresponding even site of the chain. Integrating out the leads generates an effective hybridization rate $\Gamma_{s,i} = t_{s,i}^2/D_{s,i}$ (with $D_{s,i}$ being half the lead bandwidth), which also renormalizes the local effective $g$-factor and, therefore, the local spin-splitting. The Zeeman field is not considered in the SC lead due to screening and Coulomb repulsion is neglected throughout this work~\cite{Souto2022, GomezLeon2025, Buonemani2026}.

To extract the coherent low-energy dynamics of the outer-dots, we integrate out the middle hybrid region employing the boundary Green’s function (bGF) formalism~\cite{Cuevas1996, Zazunov2016, Alvarado2018, Alvarado2020, Alvarado2022, Alvarado2025}. By mapping the local and non-local correlations induced by the proximitized region up to second-order in perturbation theory $\mathcal{O}(t^2)$, we obtain a minimal effective model for the mesoscopic chain, cf. Ref.~\cite{Alvarado2026} and the SM for details.

The resulting low-energy Hamiltonian for the $N$ effective QDs (obtained from a chain of $L = 2N - 1$ microscopic sites) of the chain reads:
\bea \label{eq:chain_hamiltonian_0}
H_{0}&=& \sum_{j=1}^N \sum_{\sigma} \epsilon_{j,\sigma} \, \hat{n}_{j,\sigma} + \zeta_j \, V_{y,j} \, c_{j,\up}^{\dagger} c_{j,\dw}  \nonumber \\
&&  + \eta_j \, \Delta_{s,j} \, c_{j,\up}^{\dagger} c_{j,\dw}^{\dagger} + \mathrm{H.c.} 
\eea 
Here, the effective on-site energy is $\epsilon_{j,\sigma}=\mu_j +s_{\sigma} V_{z,j} + \eta_j \delta \epsilon_{j,\sigma}$,  where $\eta_j$ is the coordination factor that accounts for the number of adjacent hybrid segments renormalizing each QD: $\eta_j = 1$ at the chain boundaries ($j=1, N$), and $\eta_j = 2$ in the bulk ($1 < j < N$). 
The SOC-induced transverse field, $V_y$, cancels out in the chain's bulk and only has a contribution at the boundaries, 
$\zeta_j = \delta_{j,1} - \delta_{j,N}$, where $\delta_{jk}$ is the Kronecker delta function. Physically, this transverse field at the boundary is responsible for the spin canting of the MZMs at the two ends of the chain.

The effective coupling between sites mediated by the proximitized regions takes the form
\bea \label{eq:chain_hamiltonian_t}
&H_T& =
\sum_{j=1}^{N-1} \sum_{\sigma} t_{j,\sigma} \, c_{j,\sigma}^{\dagger} c_{j+1,\sigma} +  \alpha_j \, s_\sigma \, c_{j,\sigma}^{\dagger} c_{j+1,\bar{\sigma}} \nonumber \\
&& + \Delta_{p,j} \, c_{j,\sigma}^{\dagger} c_{j+1,\sigma}^{\dagger} + \Delta_{x,j}  \, s_\sigma \, c_{j,\sigma}^{\dagger} c_{j+1,\bar{\sigma}}^{\dagger} + \mathrm{H.c.} \, , \quad
\eea   
where $t_{j,\up/\dw}$ ($\alpha_j$) are the effective spin-conserving (spin-flipping) hopping amplitudes. Besides, proximitized regions induce different non-local pairing correlations between sites through the $p$-wave amplitude $\Delta_{p,j}$ and the extended $s$-wave amplitude $\Delta_{x,j}$.
The low-energy parameters in Eqs.~\eqref{eq:chain_hamiltonian_0} and \eqref{eq:chain_hamiltonian_t} are intrinsically governed by the subgap physics of each hybrid segment through the characteristic cotunneling denominator $\Lambda_{s,j} = \mu_{s,j}^2+\Gamma_{s,j}^2 - V_{z,s,j}^2$, 
cf. Table~\ref{tab:micro_parameters} and the SM for the full microscopic derivation.

We obtain analytic expressions for 2-site chains in a spatially uniform configuration in which all the normal QDs, and all the hybrid segments share the same microscopic parameters, {\it i.e.} $\mu_i=\mu$, $V_{z,i}=V_z$ for the QDs; and $\mu_{s,i}=\mu_s$, $V_{z,s,i}=V_{z,s}$, $\Gamma_{s,i}=\Gamma_s$, for the hybrids; with distinct Zeeman energies $V_z > V_{z,s} > 0$ (accounting for the reduced $g$-factor in the proximitized segments, so spin-down forms the low-energy sector), and uniform coupling strength $t_i=t$ and SOC angle $\theta_i=\theta$ across the chain. To tune the chain into a sweet-spot while considering renormalization effects, we impose that the effective sites are on resonance~\cite{Wimmer2025, Zhang2026, Alvarado2026} ($\epsilon_\dw=0$), while satisfying equal ECT and CAR amplitudes mediated by the hybrid ($|t_\dw|=|\Delta_p|$). Thus, the critical condition required for the sweet-spot satisfies:
\begin{subequations} \label{eq:sweet_spot_condition}
\bea 
\bar{\mu}^\pm &=& V_z \pm \frac{t^2 \sin(2\theta)}{2 [\Gamma_s \mp V_{z,s}\sin(\theta)]} \, , \\
\bar{\mu}^\pm_s &=& \pm \Gamma_s \tan(\theta) - V_{z,s}\sec(\theta) \, .  \label{eq:sweet_spot_mu}
\eea
\end{subequations}
Without loss of generality we use the positive solution branch $\mu=\bar{\mu}^+$ ($\mu_s=\bar{\mu}_s^+$) to define the Majorana sweet-spot in terms of the gap to excited states and Majorana localization. For an in-depth discussion of the sweet-spot definition and characterization cf. Ref.~\cite{Alvarado2026}. It should be noted that this configuration rigorously recovers the ideal KC model in the perturbative Kitaev limit ({\it i.e.}, $\Gamma_s, V_{z} > \Delta \gg t$). 

This mesoscopic sweet-spot condition departs from idealized models that typically treat ECT and CAR amplitudes as independent phenomenological constants while neglecting local renormalizations on adjacent QDs. By retaining all microscopic degrees of freedom, our framework treats non-local correlations and local renormalizations on an equal footing. Consequently, rather than introducing effective bond noise $\delta(t-\Delta)$ and on-site noise $\delta\mu$ as independent channels~\cite{Theory2609,Theory2610}, fluctuations of both the couplings and chemical potentials --- together with their intrinsic correlations --- emerge directly from the underlying hybrid parameters.
Moreover, rather than assuming independent quasi-static Gaussian fluctuations, we model these parameter fluctuations with a $1/f$ spectrum, capturing the frequency-dependent noise response of the qubit. Finally, at realistic couplings ($t \sim 0.5\Delta$), higher-order tunneling and direct hybridization with intra-chain ABSs shift the sweet-spot away from Eq.~\eqref{eq:sweet_spot_condition}. We capture these effects numerically with the explicit-hybrid BdG model introduced in Sec.~\ref{sec:discussion} and the SM.

\section{Parity qubit Hamiltonian \label{sec:qubit}}

\subsection{Direct Coupling}\label{sec:qubit.direct-coupling}

As a stepping stone toward more complex junction architectures, we first consider the simplest direct coupling scheme. This approach illustrates the main concepts of the parity qubit and the essential corrections introduced by the microscopic physics of the chains. We consider the full Hamiltonian of the junction, $H_{\mathrm{tot}} = H_L + H_R + H_T^c(\phi)$, where $H_{L/R}$ describes the Hamiltonian associated with the isolated minimal chains given by Eqs.~\eqref{eq:chain_hamiltonian_0} and \eqref{eq:chain_hamiltonian_t}, while $H_T^c(\phi)$ is a direct inter-chain Josephson coupling between the adjacent inner-dots in the junction, 
\be \label{eq:Hamiltonian_direct_soupling}
H_T^c(\phi) = \sum_{\sigma} t_c \, e^{i\phi/2} c_{L,\sigma}^{\dagger} c_{R,\sigma} + \mathrm{H.c.}  \, ,
\ee 
where $L$ refers to the last site of the left chain ($j=N$), while $R$ refers to the first site of the right chain ($j=1$). Here, $t_c$ is the Josephson coupling strength, and $\phi$ is the macroscopic superconducting phase difference across the Josephson junction. 

To analytically capture the low-energy dynamics, we employ a Schrieffer-Wolff (SW) projection to integrate out high-energy spin excitations and local double occupancies, reducing the Fock space of each chain into decoupled $2\times 2$ fermion-parity sectors, cf. App.~\ref{app:low_energy_projection}. Diagonalizing these isolated effective subspaces yields the dressed even/odd parity eigenstates $\ket{\Psi_{e/o}}$ and their corresponding energies approximated to second-order in the SW projection as:
\begin{subequations} \label{eq:chain_energies}
\bea
&\mathcal{E}_{e}^{(2)} \approx - \frac{\Delta_{p}^{2}(\epsilon_{\dw}+\epsilon_{\up})}{2\epsilon_{\dw}\epsilon_{\up}} - \frac{2(\Delta_{s}^{2}+\Delta_{x}^{2})}{\epsilon_{\dw}+\epsilon_{\up}} \, ,& \\
&\mathcal{E}_{o}^{(2)} \approx \epsilon_{\dw} + t_{\dw} - \frac{\Delta_{p}^{2}}{2\epsilon_{\up}} - \frac{(\Delta_{s}-\Delta_{x})^{2}}{\epsilon_{\dw}+\epsilon_{\up}} + \frac{(\alpha+V_{y})^{2}}{\epsilon_{\dw}-\epsilon_{\up}} \, . \qquad &
\eea
\end{subequations}

The total Hamiltonian projected onto the lowest-energy Fock states with well-defined global parity maps rigorously to a two-level spin-$1/2$ model~\cite{Ithier2005}. 
The minimal global even-parity qubit subspace is defined by the isolated chain eigenstates as $\left\{ \ket{ee},\ket{oo} \right\}$, with $\ket{ee} = \ket{\Psi_e^L} \otimes \ket{\Psi_e^R}$ and $\ket{oo} = \ket{\Psi_o^L} \otimes \ket{\Psi_o^R}$.  The uncoupled chains $H_L + H_R$ define the diagonal energies, 
while the Josephson coupling term $H_T^c(\phi)$ drives the inter-parity transitions necessary for coherent qubit rotations. 
By projecting the Josephson coupling using the 
obtained eigen-functions after the SW projection in the global Fock space, we obtain the Josephson potential $\mathcal{V}_{e}(\phi)=\bra{ee} H_T^c(\phi)\ket{oo}$, describing the phase-dependent single-electron tunneling across the junction, cf. App.~\ref{app:low_energy_projection} for the wavefunctions, and the SM for the full derivation.

By shifting the energy reference to the mid-point of the unperturbed diagonal states, we obtain
\be
V^{JJ}_{\mathrm{even}} = 
\begin{pmatrix} -\mathcal{E} & \mathcal{V}_{e}(\phi) \\[2mm] \mathcal{V}^*_{e}(\phi) & \mathcal{E} 
\end{pmatrix} \, .
\ee
Here, the unperturbed chain energy splitting is given by the energy difference between isolated parity sectors, $\mathcal{E} = (\mathcal{E}_{oo}-\mathcal{E}_{ee})/2$, for a symmetric configuration between the chains with left-right symmetry $\mathcal{E}=(\mathcal{E}_o - \mathcal{E}_e)$.   

Evaluating the Josephson potential in the leading-order spin-down projection yields the compact analytical form
\be \label{eq:josephson_pot_even}
\mathcal{V}_{e}(\phi) \approx -\frac{t_c}{2} \, \frac{\Delta_p}{\sqrt{\Delta_p^2+\epsilon_\dw^2}} \cos\left(\frac{\phi}{2}\right) \, ,
\ee 
which smoothly interpolates from the off-resonant regime ($\epsilon_\dw \gg \Delta_p$, where $\Delta_p/\sqrt{\Delta_p^2+\epsilon_\dw^2} \simeq \Delta_p/\epsilon_\dw$) to the Majorana sweet-spot ($\epsilon_\dw = 0$), where the prefactor saturates to unity.

Note the characteristic $4\pi$ periodicity~\cite{Kitaev2001, Fu2009, Sanjose2012, Nazarov2012}, one of the hallmarks of MZM-mediated tunneling showing zero-energy crossing at phase $\phi=\pi$. 
Because this fractional single-electron transport between the chains is enabled by the MZMs at the junction, its amplitude has to reflect their degree of localization.

This yields a general qubit transition frequency $ \Omega_q = 2\sqrt{\mathcal{E}^2 + |\mathcal{V}_{e}(\phi)|^2}$. For driving schemes and Rabi oscillations at the exact sweet-spot for the chains ($\mathcal{E} = 0$), the Hamiltonian reduces to a purely off-diagonal structure where the qubit frequency simplifies to $ \Omega_q = 2\left|\mathcal{V}_{e}(\phi)\right|$. 

The global odd-parity qubit subspace $\left\{ \ket{eo},\ket{oe} \right\}$ is defined by the hybridized cross-parity states, $\ket{eo} = \ket{\Psi_e^L} \otimes \ket{\Psi_o^R}$ and $\ket{oe} = \ket{\Psi_o^L} \otimes \ket{\Psi_e^R}$. Because the isolated chains in the symmetric configuration are identical, the unperturbed energy splitting is strictly zero [$\mathcal{E}^{\mathrm{odd}} = (\mathcal{E}_{oe}-\mathcal{E}_{eo})/2=0$]. By projecting the full Hamiltonian onto this minimal basis, the resulting effective qubit Hamiltonian is purely off-diagonal:
\be
V^{JJ}_{\mathrm{odd}} = \begin{pmatrix} 0 & \mathcal{V}_{o}(\phi) \\[2mm] \mathcal{V}^*_{o}(\phi) & 0 \end{pmatrix} .
\ee
Here, the transition frequency is governed exclusively by the single-quasiparticle hybridization, $\Omega_{\mathrm{odd}} = 2\left|\mathcal{V}_{o}(\phi)\right|$. 

Following the same leading-order projection procedure as before, the single-quasiparticle tunneling potential reads (for $\epsilon_\dw > 0$):
\be \label{eq:josephson_pot_odd}
\mathcal{V}_o(\phi) \approx \frac{t_c}{2}\cos\left(\frac{\phi}{2}\right) -  i\,\frac{t_c}{2} \sqrt{1-\frac{\Delta_p^2}{\Delta_p^2+\epsilon_\dw^2} } \,  \sin\left(\frac{\phi}{2}\right) .
\ee
In contrast to the even case, $\mathcal{V}_o(\phi)$ retains a finite one-electron amplitude away from resonance and acquires an imaginary $\sin(\phi/2)$ component proportional to $\epsilon_\dw/\sqrt{\epsilon_\dw^2+\Delta_p^2}$ that opens a gap at $\phi = \pi$; this component vanishes identically at the Majorana sweet-spot ($\epsilon_\dw = 0$), restoring parity degeneracy with $2|\mathcal{V}_{e/o}(\phi)| = t_c |\cos(\phi/2)|$. Higher-order virtual spin-up and pairing terms ($\Delta_s, \Delta_x, \alpha, V_y$), omitted here for simplicity, renormalize the amplitude and introduce small splittings between parity sectors at finite Zeeman field, cf. the SM for the full expressions.

At leading order, the junction dynamics is controlled by the factor $\Delta_p/\sqrt{\epsilon_\dw^2 + \Delta_p^2}$, directly matching the idealized Kitaev chain in Ref.~\cite{Pino-Kitmon24} when substituting the ``toy'' model parameters $\{\mu, t, \Delta\}$ with their effective microscopic counterparts $\{\epsilon_\dw, t_\dw, \Delta_p\}$ in Table~\ref{tab:micro_parameters}, cf. App.~\ref{app:effective-josephson-pot} for details. As shown in Sec.~\ref{sec:discussion} and App.~\ref{app:MP}, this factor coincides with the bare Majorana Polarization (MP) of the isolated chains~\cite{Bena2015, Bena2016, Glodzik2020, Aksenov2020, Souto2022, Leijnse2024, Ola2024, Samuelson2025}. Thus, the effective Josephson potentials depend just on local observables, {\it i.e.}, the local Majorana character and the degree of localization on the inner QD, cf. the SM.

The full set of microscopic corrections encodes both the physics associated with the MP and the high-energy corrections to the potential amplitude. Away from perfect parity degeneracy, idealized phenomenological descriptions cannot capture the asymmetric transport processes and local renormalizations that distinguish the even and odd parity sectors. Retaining this microscopic structure is therefore essential for reliably evaluating the dynamics and noise susceptibilities of the qubit, as we discuss in what follows.

\subsection{Normal QD and Hybrid Couplers}

Recent realizations of the Majorana parity qubit~\cite{Exp2607} rely on a normal QD coupler, which becomes the dominant decoherence bottleneck as chain length and topological protection increase~\cite{PRB111075416, Theory2610, Theory2609}. To overcome this limitation, we propose replacing the central dot with a proximitized hybrid segment hosting ABSs, modeled as a QD coupled to a grounded SC lead~\cite{Liu2022,Souto2022}, see Fig.~\ref{fig:schematics}~(b). Compared with a normal QD, such a hybrid coupler is far less susceptible to charge noise, retains {\it in situ} tunability, scales naturally with longer chains, and provides a built-in transport~\cite{Alvarado2026} or quantum-capacitance~\cite{vanloo2026} probe of the adjacent chains.

Microscopically, the hybrid coupler is characterized by its chemical potential $\mu_c$, Zeeman energy $V_{z,c}$, tunneling $t_c$ to the adjacent inner-dots (sharing the SOC angle $\theta$), and SC hybridization $\Gamma_c$, which recovers the normal QD coupler in the limit $\Gamma_c \to 0$. As in the intra-chain links, increasing the SC hybridization $\Gamma_c$ renormalizes its effective $g$-factor and reduces $V_{z,c}$ relative to a bare QD. This geometry forms two SC loops threaded by fluxes $2\pi\Phi_L/\Phi_0 = \phi_L - \chi$ and $2\pi\Phi_R/\Phi_0 = \chi - \phi_R$, see Fig.~\ref{fig:schematics}~(b). Choosing a symmetric gauge, $\phi_L = -\phi_R = -\phi/2$, gives $-\phi/2 = \pi(\Phi_L + \Phi_R)/\Phi_0$ and $\chi = \pi(\Phi_R - \Phi_L)/\Phi_0$ for the central coupler phase (with $\chi \to 0$ for symmetric loops). 

Integrating out the non-interacting coupler in the static bGF limit~\cite{Alvarado2026}---analogously to Eqs.~\eqref{eq:chain_hamiltonian_0} and~\eqref{eq:chain_hamiltonian_t}---yields an effective Hamiltonian for the inner-dots that mediates both ECT and CAR while capturing local boundary renormalizations.
First, the local Hamiltonian for the inner-dots now includes the hybrid coupler renormalization term:
\bea \label{eq:H_cJ_renorm_0}
&H^c_{0}(\phi,\chi)& = \sum_{j=L,R}  \sum_{\sigma} \delta \epsilon^c_{\sigma} \, \hat{n}_{j\sigma} + s_j \, V^c_{y} \, c_{j\up}^{\dagger} c_{j\dw}  \nonumber \\ 
&& + \, \Delta^c_{s} e^{i(\chi+s_j\phi/2)}  \, c_{j\up}^{\dagger} c_{j\dw}^{\dagger}   + \mathrm{H.c.} \, ,
\eea
where $s_{L/R}=\pm1$. Notice that the renormalizations induced by the coupler shift the inner-dots out of resonance, pulling the isolated chains away from their Majorana sweet-spots. 

Second, the effective coupling Hamiltonian mediates both normal ECT (depending on the SC phase bias $\phi$) and CAR (depending on the coupler phase $\chi$) between the adjacent inner-dots:
\bea\label{eq:H_cJ_renorm_T}
&H_T^c(\phi,\chi)& = \sum_{\sigma}  t^c_{\sigma} e^{i\phi/2} \, c_{L\sigma}^{\dagger} c_{R\sigma}  + s_\sigma \alpha^c e^{i\phi/2} \, c_{L\sigma}^{\dagger} c_{R\bar{\sigma}}  \nonumber \\
&& + \Delta^c_{p} e^{i\chi} \, c_{L\sigma}^\dagger c_{R\sigma}^\dagger + s_\sigma \Delta^c_{x} e^{i\chi} \, c_{L\sigma}^\dagger c_{R\bar{\sigma}}^\dagger + \mathrm{H.c.}  \qquad
\eea

Following the same leading-order projection (for weak inner-dot asymmetry $|\delta\epsilon_\dw^c| \ll |t_\dw|$, cf. the SM), the effective Josephson potential for the joint-parity sectors approximate to (for $\epsilon_\dw > 0$):

\begin{widetext}
\begin{subequations}\label{eq:V_cJ_renorm}
\bea
\mathcal{V}_{e}(\phi,\chi) &\approx& \frac{\Delta^c_{p}}{2}\left[\cos(\chi) - i\sqrt{1-\frac{\Delta_p^2}{\Delta_p^2+\varepsilon_\dw^2} } \, \sin(\chi)\right] -  \frac{t^c_{\dw}}{2} \frac{\Delta_p}{\sqrt{\Delta_p^2+\varepsilon_\dw^2}} \, \cos\left(\frac{\phi}{2}\right) \, , \\
\mathcal{V}_{o}(\phi,\chi) &\approx& \frac{t_{\dw}^c}{2} \left[\cos\left(\frac{\phi}{2}\right) - i\sqrt{1-\frac{\Delta_p^2}{\Delta_p^2+\varepsilon_\dw^2} } \, \sin\left(\frac{\phi}{2}\right)\right] -  \frac{\Delta^c_{p}}{2} \frac{\Delta_p}{\sqrt{\Delta_p^2+\varepsilon_\dw^2}} \,  \cos(\chi) \, .
\eea
\end{subequations}
\end{widetext}
In Eqs.~\eqref{eq:H_cJ_renorm_0}, \eqref{eq:H_cJ_renorm_T}, and \eqref{eq:V_cJ_renorm}, all the effective parameters have the same analytical dependencies summarized in Table~\ref{tab:micro_parameters}, by just substituting the microscopic degrees of freedom of the hybrid coupler, $\{t_c, \mu_c, V_{z,c}, \Gamma_c\}$. Specifically, the Josephson terms in Eq.~\eqref{eq:V_cJ_renorm} are governed by the normal effective coupling $t^c_{\dw} = -t_c^2 \, (\mu_c\cos(\theta) + V_{z,c})/\Lambda_c$, and the anomalous $p$-wave amplitude $\Delta^c_p = t_c^2 \, \Gamma_c \sin(\theta)/\Lambda_c$. Furthermore, the average QD level $\varepsilon_\dw=\epsilon_\dw+\delta\epsilon_\dw^c/2$ explicitly incorporates the local coupler renormalization of the inner-dots $\delta\epsilon^c_{\dw} = - t_c^2 \, [\mu_c + V_{z,c}\cos(\theta)]/\Lambda_c$. Here the hybrid cotunneling denominator takes the form $\Lambda_c=\Gamma_c^2 + \mu_c^2 - V_{z,c}^2$, and it is associated with the dispersion of the ABS in the hybrid coupler $\varepsilon_{A,c}^\pm\approx\sqrt{\mu_c^2+\Gamma_c^2}\pm V_{z,c}$, see Fig.~\ref{fig:schematics}~(b).

At leading order, the two transport channels decouple: spin-conserving ECT mediates the $\phi$-dependent fractional coupling, whereas CAR generates the $\chi$-dependent shift. Their interference yields a highly tunable effective coupling beyond the direct-coupling model [Eqs.~\eqref{eq:josephson_pot_even} and~\eqref{eq:josephson_pot_odd}]. Because the qubit frequency $\Omega_q$ inherits the nonlinear dependence of these microscopic parameters, local fluctuations in the experimental control bias (such as charge noise acting on the gate voltages) propagate non-trivially across the junction, producing a correlated decoherence landscape that phenomenological Kitaev models ---which neglect coupler-induced renormalizations and transport mechanisms--- cannot capture.

\begin{figure*}[t!]
  \centering
  \includegraphics[width=0.85\textwidth]{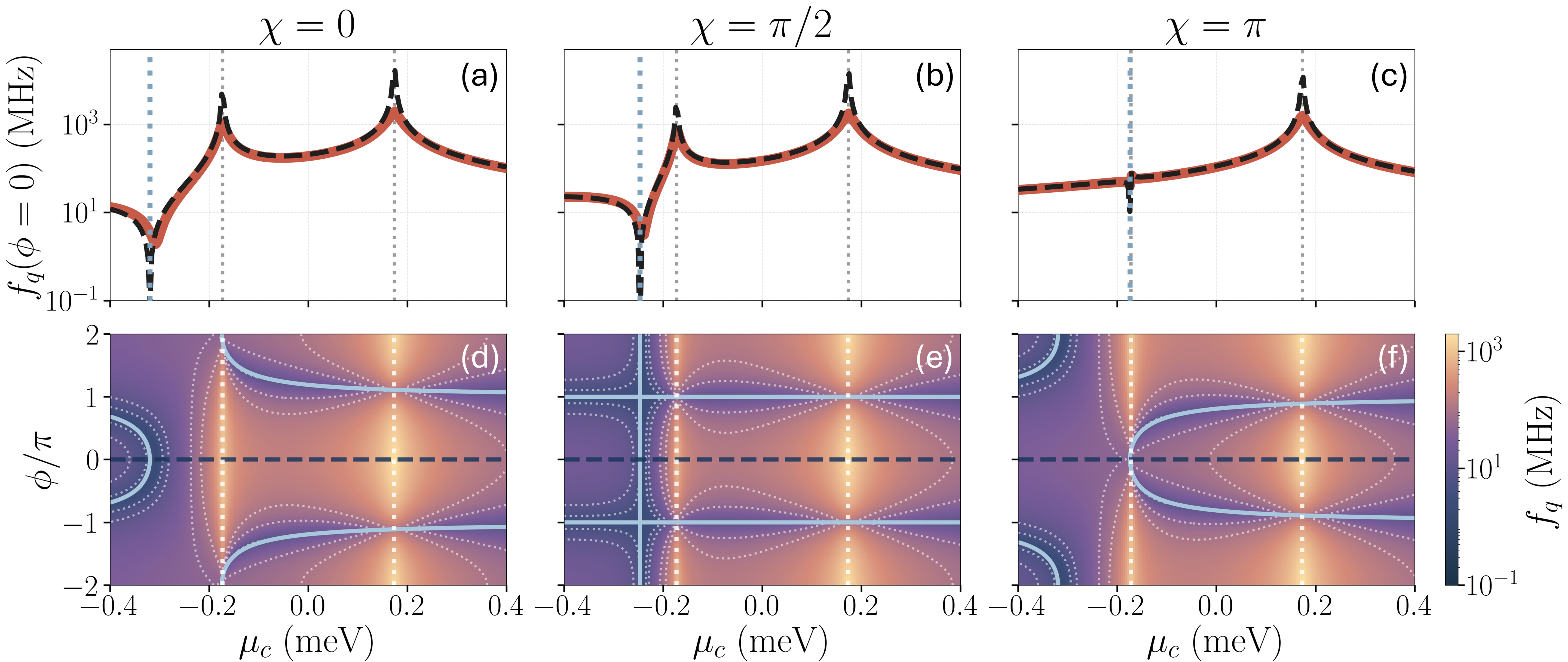}
  \caption{
{\bf Parity qubit frequency for a hybrid coupler configuration.} Parity qubit frequency $f_q=\Omega_q/(2\pi\hbar)$ for a minimal Kitaev chain coupled via a hybrid coupler, shown as a function of the coupler chemical potential $\mu_c$ and the SC phase difference $\phi$ for three different coupler phase biases: $\chi = 0$ (left column), $\chi = \pi/2$ (middle column), and $\chi = \pi$ (right column).
(a-c)~Cross-sections of the qubit frequency at $\phi = 0$ on a logarithmic scale. The vertical blue dotted lines mark the analytical lower bound $\bar{\mu}_c^-$ in Eq.~\eqref{eq:0-2pi_phase} where the zero-energy crossing occurs at $\phi = 0$, while the vertical grey dotted lines indicate the resonant cotunneling poles $\mu_c^\pm\approx \pm0.17$~meV. The black dashed line represents the leading-order analytical approximation at the Majorana sweet-spot $\Omega_q^{(0)}$ in Eq.~\eqref{eq:omega_0_q}.
(d-f)~Colorplots of $f_q$ in the $(\mu_c, \phi)$ plane. The solid light-blue curves depict the analytical zero-frequency condition $\Omega_q^{(0)}(\phi, \chi) = 0$ in Eq.~\eqref{eq:zeros_qubitfreq}, while the horizontal dashed lines indicate the $\phi = 0$ cuts shown in panels (a-c) and the vertical white dotted lines mark the resonant poles $\mu_c^\pm$. We use $V_z=0.3$~meV, $V_{z,s}=0.1$~meV, $\Gamma_s=0.2$~meV, $t=50\,\mu$eV, $V_{z,c}=0.2$~meV, $\Gamma_c=0.1$~meV, $t_c=10\,\mu$eV, and $\theta=\pi/5$ (parent gap $\Delta = 0.1$~meV).
}
  \label{fig:qubit_freq}
\end{figure*}

\section{Qubit dynamics and decoherence \label{sec:dynamics}}

\subsection{Qubit frequency}

We now analyze the parity-qubit dynamics for the hybrid coupler architecture, using our low-energy effective model to obtain compact analytical expressions for the qubit frequency and its noise susceptibility near the Majorana sweet-spot.

At the Majorana sweet-spot, $|\mathcal{V}_e| = |\mathcal{V}_o| \equiv |\mathcal{V}|$, and $\Omega_q(\phi,\chi) = 2|\mathcal{V}(\phi,\chi)|$. Substituting the microscopic expressions from Table~\ref{tab:micro_parameters} into Eqs.~\eqref{eq:V_cJ_renorm} yields
\be \label{eq:omega_0_q}
\frac{ \Omega_q^{(0)}}{t_c^2} = \left|\frac{[\mu_c \cos(\theta) + V_{z,c}]\cos(\phi/2) + \Gamma_c \sin(\theta) \cos(\chi)}{\mu_c^2 + \Gamma_c^2 - V_{z,c}^2} \right|,
\ee
where the superscript denotes the leading-order frequency for isolated chains tuned to their Majorana sweet-spot.
Due to the cotunneling denominator ($\Lambda_c$) the qubit frequency exhibits resonant divergences whenever $\mu_c^\pm = \pm \sqrt{V_{z,c}^2-\Gamma_c^2}$. Physically, these poles emerge when the subgap states of the hybrid coupler enter into resonance with the chains for $\varepsilon_{A,c} \rightarrow 0$, thus, revealing the regions of maximal hybridization and marking the breakdown of the perturbative approximation~\cite{Alvarado2026}. 

Figure~\ref{fig:qubit_freq}~(a-c) compares the leading-order analytical approximation (dashed lines) in Eq.~\eqref{eq:omega_0_q} with the full numerical evaluation of the qubit frequency (solid lines) as a function of $\mu_c$ at $\phi=0$ for different values of $\chi$. 
To obtain the numerical spectrum we diagonalize the explicit-hybrid BdG Hamiltonian of the full junction and extract the parity-qubit transition energy $\Omega_q$ from its lowest excitations, cf. Sec.~\ref{sec:discussion} and the SM.
While the numerical results closely follow the analytical model in the off-resonant regime, they deviate significantly near the resonant poles $\mu_c^\pm$. Instead of divergences, the numerical spectrum exhibits broad, finite peaks. This regularization stems from the strong local renormalizations induced by the coupler on the inner-dots ($\delta\epsilon_\dw^c$) together with direct hybridization with the resonant coupler ABS as $\Lambda_c \to 0$, which disrupt the Majorana sweet-spot condition of the isolated chains. As captured by Eq.~\eqref{eq:V_cJ_renorm}, the Josephson potential is sensitive to the loss of Majorana degree of localization, effectively bounding the maximum frequency of the qubit, cf. App.~\ref{app:effective-josephson-pot}.

Away from these resonant poles, sweeping $\mu_c$ tunes the relative weight of the $\phi$-dependent ECT and $\chi$-dependent CAR channels in the hybrid coupler. The interplay between the normal and anomalous transport channels can lead to destructive interference suppressing the qubit frequency, yielding exact cancellations, $\Omega_q^{(0)}(\phi,\chi)=0$ [solid curves in Fig.~\ref{fig:qubit_freq}~(d-f)], whenever
\be\label{eq:zeros_qubitfreq}
\cos \left(\frac{\phi}{2}\right) = \frac{-\Gamma_c \sin(\theta) }{\mu_c \cos(\theta) + V_{z,c}} \cos(\chi) \, .
\ee 
In contrast to the direct coupling junction in Eqs.~\eqref{eq:josephson_pot_even} and \eqref{eq:josephson_pot_odd}, Fig.~\ref{fig:qubit_freq}~(d,f) shows that for a hybrid coupler, the interference-induced zero-energy crossings are no longer fixed at $\phi=\pi$ [cf. Eq.~\eqref{eq:josephson_pot_even}], but can be continuously moved across phase space ({\it e.g.}, going from $\phi=0$ to $\phi=2\pi$ continuously by tuning $\mu_c$\footnote{This interference-driven transition is reminiscent of the behavior observed for hybrid multi-terminal topological junctions~\cite{Zazunov2017}.}).
Due to the $\cos(\phi/2)$ term in Eq.~\eqref{eq:zeros_qubitfreq}, perfect interference cancellations can only occur within a finite window. The limits of this window ($\bar{\mu}^\pm_c$), correspond to configurations where the zero-energy crossing is pushed to $\phi=0$ for the lower bound $\bar{\mu}^-_c$, while the upper bound $\bar{\mu}^+_c$ shifts this zero to $\phi=2\pi$ following:
\be \label{eq:0-2pi_phase}
\bar{\mu}^\pm_c(\chi) = \pm \Gamma_c \tan(\theta) \cos(\chi) - V_{z,c}\sec(\theta) \, .
\ee
This expression generalizes the condition in Eq.~\eqref{eq:sweet_spot_mu} to have equal ECT and CAR amplitudes across the junction while accounting for the SC phase $\chi$. Tuning the SC phase $\chi$ acts as an \textit{in situ} switch to completely decouple the qubits on demand for any given phase bias, bypassing the limitations of a simplified $4\pi$ junction. By contrast, for $\chi=\pi/2$ the anomalous CAR channel in Eq.~\eqref{eq:omega_0_q} is completely suppressed, recovering the normal QD coupler phenomenology, where the zero-energy crossing remains pinned at $\phi=\pi$ regardless of $\mu_c$, see Fig.~\ref{fig:qubit_freq}~(e). 
Furthermore, at $\bar{\mu}^\pm_c(\pi/2) = - V_{z,c}\sec(\theta)$, the normal ECT amplitude in Eq.~\eqref{eq:omega_0_q} also vanishes, thereby fully decoupling the qubits for any arbitrary SC phase $\phi$.

Equation~\eqref{eq:omega_0_q} is a central result of this work. Unlike phenomenological models that reduce the coupler to a bare cotunneling amplitude $t_c^{(0)} \approx t_c^2/\mu_c$ at large detuning ($|\mu_c| \gg t_c$), it retains the full microscopic dependence on the coupler parameters. Even in the normal QD limit ($\Gamma_c \to 0$), it captures spin-dependent cotunneling and local renormalizations that ``toy'' models miss entirely, while for $\Gamma_c \neq 0$ it directly links the phase-tunable ECT-CAR interference to experimental gate and flux controls. Crucially, preserving this microscopic structure is not merely a spectral refinement; it directly determines how local gate fluctuations propagate into the qubit frequency, governing the decoherence landscape.

\subsection{Coupler decoherence}\label{sec:dynamics.decoherence}

The qubit frequency in Eq.~\eqref{eq:omega_0_q} is set by the gate voltages and fluxes that define the device, so any slow fluctuation of these control parameters translates into a fluctuation of $\Omega_q$. Here we focus on electrostatic charge noise, which we describe as fluctuations of the microscopic chemical potentials of the QDs, hybrid segments and coupler, $\lambda_i(t) = \lambda_i^0 + \delta\lambda_i(t)$, with $\lambda_i\in\{\mu_j,\mu_{s,j},\mu_c\}$ [Eq.~\eqref{eq:micro_h0} and Sec. \ref{sec:qubit}], expressed in energy units so that the gate lever arms are absorbed into the noise amplitudes. All other microscopic parameters are kept fixed. In particular, fluctuations of the direct tunnel barriers ($\delta t_c$) are typically weaker~\cite{Exp2607, Theory2610} and largely featureless ({\it i.e.}, lacking resonant poles or sweet-spots) compared to plunger-gate charge noise, while $1/f$ flux noise is likewise subdominant~\cite{Ithier2005, RevModPhys.86.361, Krantz2019} in compact devices and enters only at second order at the symmetric working point $\phi = \chi = 0$.

Following the standard treatment of low-frequency noise in solid-state qubits \cite{Ithier2005, Krantz2019}, each $\delta\lambda_i(t)$ is modeled as an independent, classical Gaussian process with a $1/f$ spectral density $S_{\lambda_i}(\omega)=2\pi A_i^2/|\omega|$ above an infrared cutoff $\omega_{ir}$, where the noise amplitude $A_i$ of each source, directly accessible in noise measurements, is listed in Table~\ref{tab:noise_parameters}. Because the $\lambda_i$ are bare microscopic parameters, a single fluctuation propagates through all the effective couplings of Table~\ref{tab:micro_parameters} ({\it i.e.}, non-linear noise propagation) so that correlated on-site and bond noise emerge without additional assumptions (Sec. \ref{sec:model}). These fluctuations cause two distinct decoherence mechanisms: energy relaxation, at a rate $\Gamma_1$, and pure dephasing, at a rate $\Gamma_\varphi$.

Relaxation requires noise at the qubit frequency with a finite transverse matrix element between the qubit eigenstates, $\Gamma_1 \propto |M_{01}|^2 S_{\lambda_i}( \Omega_q/\hbar)$, with $M_{01} = \langle 0 | \partial_{\lambda_i} V^{JJ}_\mathrm{even/odd} | 1 \rangle$. At the Majorana sweet-spot ($\mathcal{E} \to 0$), these transverse matrix elements are strongly suppressed. In the odd-parity sector $M_{01}^{\mathrm{odd}}$ vanishes whenever the fluctuation rescales $\mathcal{V}_o$ without rotating its complex phase, as for a normal QD coupler or a hybrid coupler at $\phi=0$, and remains small otherwise. In the even-parity sector, coupler-induced relaxation arises only from weak high-order contributions associated with coupler-induced boundary renormalizations. Thus, $1/f$-induced relaxation remains subdominant to pure dephasing across the entire detuning range ($T_1 \gg T_\varphi$), cf. the SM for details. Furthermore, incoherent parity-switching events induced by quasiparticle poisoning in these hybrid architectures occur on time scales (milliseconds, cf. Ref. \cite{vanloo2026}) much longer than those of coherent qubit operations. We therefore neglect both relaxation and poisoning in the following, and refer to the SM for the full analysis of the relaxation rate $\Gamma_1$. 

\begin{table}[t!]
\centering
\renewcommand{\arraystretch}{1.5}
\begin{tabular}{@{\hspace{0.5cm}} lc @{\hspace{1cm}} lc @{\hspace{0.5cm}}}
    \hline
    \hline
    \textbf{Symbol} & \textbf{Value} & \textbf{Symbol} & \textbf{Value} \\
    \hline
    $A_{\mu}$   & $0.20\,\mu$eV & $\omega_{ir}/2\pi $ & $1$ Hz \\
    $A_{\mu_s}$ & $0.020\,\mu$eV & $t_{\text{exp}}$ & $50$ ns \\
    $A_{\mu_c}$ & $0.59\,\mu$eV &  \\
    \hline
    \hline
\end{tabular}
\caption{
{\bf Fundamental parameters of the $1/f$ charge noise model:} First column: noise amplitudes $A_i$, defined by $S_{\lambda_i}(\omega)=2\pi A_i^2/|\omega|$, of the local gates in the chains ($A_{\mu}, A_{\mu_s}$) and of the normal QD coupler ($A_{\mu_c}$) in Eq.~\eqref{eq:micro_h0}. The amplitudes are fixed by requiring that the total variance $\sigma_i^2 = 2 A_i^2 \ln(\omega_{uv}/\omega_{ir})$, with $\omega_{uv}/2\pi = 5000$ GHz, equals $\sigma_\mu=1.5$ $\mu$eV and $\sigma_{\mu_c}=4.5$ $\mu$eV, as estimated from Ref.~\cite{Exp2607}. For the hybrid segments, where electrostatic screening by the grounded superconductor reduces the gate lever arm, an order-of-magnitude reduction is assumed (cf. Sec.~\ref{sec:dynamics.decoherence}): $\sigma_{\mu_s}=0.15$ $\mu$eV for the intra-chain hybrids and $\sigma_{\mu_c}^{sc}=0.45$ $\mu$eV for the hybrid coupler. Second column: infrared cutoff and free-evolution time at which the pure dephasing rates are evaluated.}
\label{tab:noise_parameters}
\end{table}

\begin{figure*}[t!]
  \centering
  \includegraphics[width=0.85\textwidth]{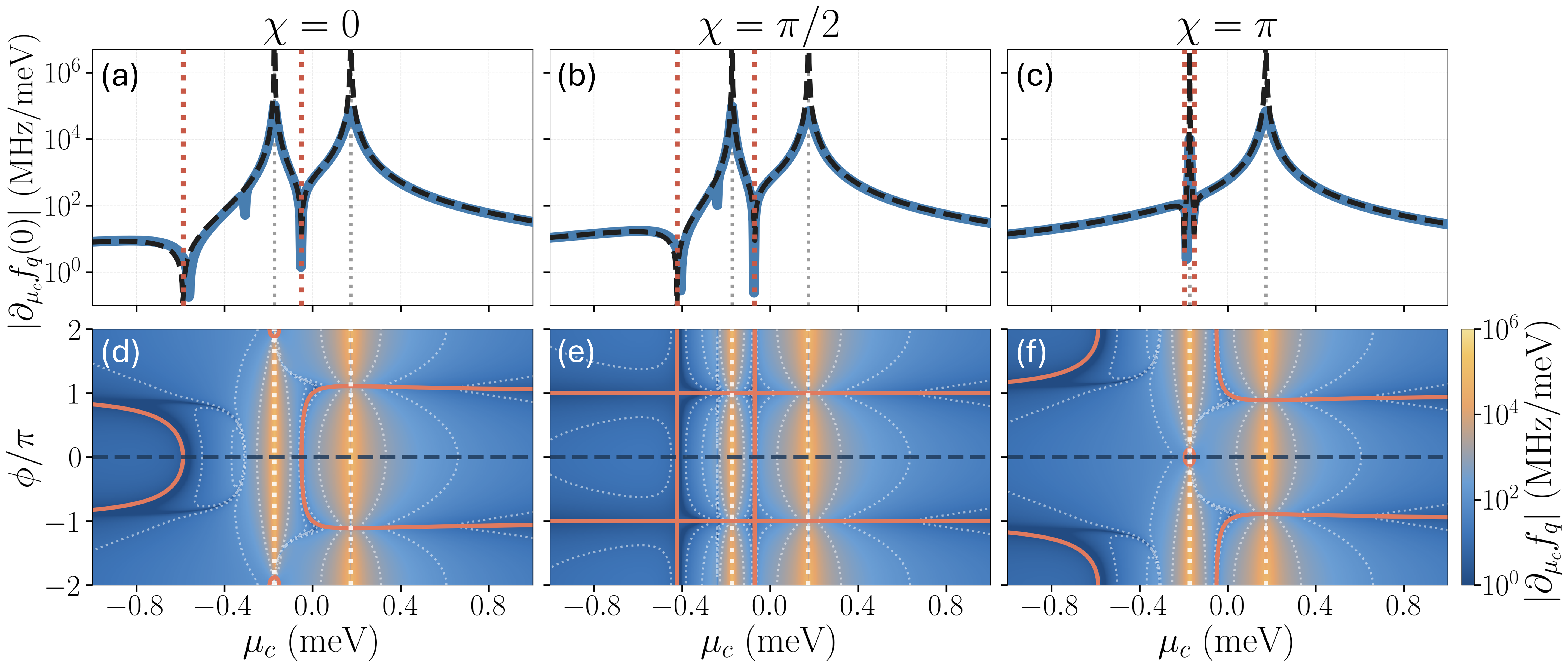}
  \caption{
{\bf Hybrid coupler susceptibility and noise sweet-spots.} Parity qubit susceptibility with the coupler level for a minimal Kitaev chain coupled via a hybrid coupler, as a function of the coupler chemical potential $\mu_c$ and the superconducting phase difference $\phi$ for three different coupler phase biases: $\chi = 0$ (left column), $\chi = \pi/2$ (middle column), and $\chi = \pi$ (right column).
(a-c)~Cross-sections of the qubit susceptibility at $\phi = 0$ on a logarithmic scale. The vertical orange dotted lines mark the analytical sweet-spots $\tilde{\mu}_c^\pm$ in Eq.~\eqref{eq:suscept_sweetspot_phi0} where the first-order noise sweet-spots occur at $\phi = 0$, while the vertical grey dotted lines indicate the resonant cotunneling poles $\mu_c^\pm \approx \pm 0.17$~meV. The black dashed line represents the leading-order analytical approximation at the Majorana sweet-spot $|\partial_{\mu_c}\,\Omega_q^{(0)}|$ in Eq.~\eqref{eq:susceptibility_muJ}.
(d-f)~Colorplots of $|\partial_{\mu_c}f_q|$ in the $(\mu_c, \phi)$ plane. The solid orange curves depict the analytical sweet-spot condition $|\partial_{\mu_c}\Omega_q^{(0)}(\phi, \chi)| = 0$ in Eq.~\eqref{eq:suscept_sweetspot}, while the horizontal dashed lines indicate the $\phi = 0$ cuts shown in panels (a-c) and the vertical white dotted lines mark the resonant poles $\mu_c^\pm$. We use $V_z=0.3$~meV, $V_{z,s}=0.1$~meV, $\Gamma_s=0.2$~meV, $t=50\,\mu$eV, $V_{z,c}=0.2$~meV, $\Gamma_c=0.1$~meV, $t_c=10\,\mu$eV, and $\theta=\pi/5$.}
  \label{fig:qubit_susceptibility}
\end{figure*}

Since $\Gamma_1 \ll \Gamma_\varphi$, qubit coherence is dominated by pure dephasing ($T_2 \approx T_\varphi$), which originates from the adiabatic modulation of the qubit frequency. Because the $1/f$ spectral weight lies far below $\Omega_q/\hbar$, the qubit follows the fluctuations without undergoing transitions, and its frequency shifts by $\delta\Omega_q(t)\simeq\sum_i(\partial\Omega_q/\partial\lambda_i)\delta\lambda_i(t)$, with the susceptibilities evaluated on the full microscopic dependence of $\Omega_q$. During a free evolution of duration $t$ (Ramsey experiment), a superposition of the qubit eigenstates thus accumulates the random phase $\hbar^{-1}\int_0^t\delta\Omega_q(t')dt'$, and averaging over noise realizations washes out its coherence. For Gaussian noise this average yields the envelope $\exp(-\Gamma_\varphi^2t^2)=\exp[-(t/T_\varphi)^2]$, which defines the dephasing time $T_\varphi=1/\Gamma_\varphi$. Only noise components slower than $1/t$ contribute efficiently. Integrating the $1/f$ spectrum to leading logarithm order in $\omega_\mathrm{ir}t\ll1$ \cite{Ithier2005, Krantz2019} and evaluating the result at the free-evolution time $t=t_\mathrm{exp}$\footnote{Because the logarithmic factor $\ln[1/(\omega_{ir} t_{\mathrm{exp}})]$ in Eq.~\eqref{eq:gamma_phi} decreases as the evolution time grows, evaluating the rates at such a short $t_{\mathrm{exp}} = 50$~ns yields an intentionally conservative lower bound on coherence.} yields the total squared dephasing rate
\bea \label{eq:gamma_phi}
\Gamma_\varphi^2 &=& \frac{1}{\hbar^2}\sum_i A_i^2 \left( \frac{\partial  \Omega_q}{\partial \lambda_i} \right)^2 \ln\left(\frac{1}{\omega_{ir} \, t_{\text{exp}}}\right) , 
\eea
which depends on the noise only through the amplitudes $A_i$ and the infrared cutoff. Equation~\eqref{eq:gamma_phi} is the first-order term of a single expansion that also contains the second-order contributions used in Sec. \ref{sec:discussion}; its derivation and range of validity are given in the SM.

Grouping the noise factors into the effective noise width $\tilde{\sigma}_{1,i}^2 = 2A_i^2\ln[1/(\omega_{ir}t_\mathrm{exp})]$, Eq.~\eqref{eq:gamma_phi} reads $\Gamma_\varphi^2=\hbar^{-2}\sum_i(\partial\Omega_q/\partial\lambda_i)^2\tilde{\sigma}_{1,i}^2/2$, where $\tilde{\sigma}_{1,i}^2$, obtained by integrating $S_{\lambda_i}(\omega)$ over $\omega_{ir}\leq|\omega|\leq1/t_\mathrm{exp}$, is the variance of the fluctuations of $\lambda_i$ slower than $1/t_\mathrm{exp}$, which acts as quasi-static disorder during each run of the experiment. Crucially, in realistic devices, the effective chemical potential fluctuations in the proximitized hybrid segments are typically an order of magnitude smaller than in bare QDs~\cite{Zatelli2024, tenHaaf2024, Exp2607}, as electrostatic screening from the grounded SC shell reduces the local gate lever arm, cf. Table~\ref{tab:noise_parameters}.

\subsubsection{First-order sweet-spots}

References~\cite{Exp2607, Theory2609, Theory2610} point out that the coupler-noise dominates the dephasing in the limit of small detunings from resonance, where qubit frequencies are highest. 
For this reason, here we turn our attention to the decoherence induced by the central coupler and its dependence on the gate level $\mu_c$. At the chain Majorana sweet-spot, the leading-order coupler susceptibility takes the exact analytical form:
\bea \label{eq:susceptibility_muJ}
\frac{\partial_{\mu_c}\Omega^{(0)}_q}{t_c^2} &=& \frac{\left(\mu_c^2 + V_{z,c}^2 - \Gamma_c^2\right)\cos(\theta) + 2\mu_c V_{z,c} }{\Lambda_c^2} \cos\left(\frac{\phi}{2}\right)  \nonumber \\
&+& \frac{2\mu_c \Gamma_c \sin(\theta)}{\Lambda_c^2} \cos(\chi) \, .
\eea 
Unlike the bare cotunneling approximation $t_c^{(0)} \approx t_c^2/\mu_c$---whose susceptibility $|\partial_{\mu_c}\Omega_q^{(0)}| = t_c^2|\cos(\phi/2)|/\mu_c^2$ diverges at $\mu_c \to 0$ and decays monotonically~\cite{Theory2610}---Eq.~\eqref{eq:susceptibility_muJ} captures the full microscopic response of the hybrid coupler. As shown in Fig.~\ref{fig:qubit_susceptibility}~(a-c), this structure produces pronounced susceptibility peaks near the resonant poles $\mu_c^\pm$, making coupler fluctuations the dominant dephasing source in the high-frequency regime, see Fig.~\ref{fig:qubit_freq}~(a-c). 

Importantly, the interference between the ECT and CAR channels in Eq.~\eqref{eq:susceptibility_muJ} also generates {\it coupler-noise sweet-spots} where the linear susceptibility vanishes ($\partial_{\mu_c}\Omega_q^{(0)} = 0$), providing first-order protection against local gate fluctuations. These noise sweet-spots satisfy 
\be \label{eq:suscept_sweetspot}
\cos\left(\frac{\phi}{2}\right) = \frac{-2 \mu_c \Gamma_c \sin(\theta) \cos(\chi)}{ (\mu_c^2 + V_{z,c}^2 - \Gamma_c^2) \cos(\theta) + 2 \mu_c V_{z,c}} \, .
\ee 
Figure~\ref{fig:qubit_susceptibility}~(d-f) maps these noise sweet-spots as contours (solid curves) across the entire $(\mu_c, \phi)$ phase space for different values of $\chi$, demonstrating their continuous tunability
by several experimental knobs. 
For the case of interest at $\phi=0$ assuming highly symmetric gauge choices ($\chi = 0$ and $\chi = \pi$, captured by a relative sign $s_\chi = \pm 1$) the expression simplifies to
\be \label{eq:suscept_sweetspot_phi0}
\tilde{\mu}_c^\pm = -(V_{z,c} \pm s_\chi \Gamma_c) [\sec (\theta) \pm  \tan (\theta)] \, .
\ee
For a normal QD coupler ($\Gamma_c = 0$), Eq.~\eqref{eq:suscept_sweetspot_phi0} reduces to $\tilde{\mu}_c^\pm = -V_{z,c}[\sec(\theta) \pm \tan(\theta)]$. Because topological setups require large Zeeman fields, these noise sweet-spots for a normal QD coupler lie far from resonance ($\varepsilon_c \sim -2V_{z,c}$), where the inter-chain coupling is strongly suppressed, yielding prohibitively slow qubit frequencies and limited practical utility.

By contrast, a hybrid coupler allows tuning these sweet-spots (\textit{e.g.}, by combining the two different SC phases $\phi$ and $\chi$) close to resonance, where fast qubit operations are possible. However, pulling a first-order sweet-spot into the resonant regime ($\Lambda_c \sim \Gamma_c^2$) amplifies the second-order curvature ($\partial^2\Omega_q/\partial\mu_c^2$), which then dominates dephasing and limits the achievable coherence time. This establishes an operational trade-off between fast qubit frequencies and the effectiveness of first-order sweet-spots. To systematically assess qubit performance beyond isolated sweet-spots, we next analyze how the different dephasing mechanisms scale with the coupler detuning.

\subsubsection{Asymptotics: Normal QD Coupler}

To better understand qubit performance across different operational regimes~\cite{Theory2609, Theory2610}, we characterize the pure dephasing time $T_\varphi$ and the quality factor $Q = f_q T_\varphi$, with $f_q = \Omega_q/(2\pi\hbar)$, as a function of the coupler detuning $\varepsilon_c = \mu_c - V_{z,c}$. Starting from the baseline limit of a normal QD coupler ($\Gamma_c \to 0$) before turning to the hybrid coupler ($\Gamma_c \neq 0$), our microscopic framework tracks how local gate fluctuations in the coupler, QDs, and intra-chain hybrids propagate across the junction, allowing us to identify the dominant dephasing mechanism in each regime.  

In the normal limit ($\Gamma_c \to 0$) anomalous CAR processes vanish ($\Delta_p^c = 0$) and inter-chain transport in Eq.~\eqref{eq:V_cJ_renorm} is mediated solely by the normal ECT amplitude $t_\dw^c$, with cotunneling denominator $\Lambda_c = \mu_c^2 - V_{z,c}^2$. 
By expressing the detuning from resonance as $\mu_c = V_{z,c} + \varepsilon_c$, the bare coupler amplitude in Eq.~\eqref{eq:omega_0_q} scales as $ \Omega_q^{(0)} \propto t^2_c/\varepsilon_c$, allowing for a direct comparison with simpler spinless models~\cite{Theory2610, Theory2609}.
Evaluating the dominant noise susceptibilities at the Majorana sweet-spot  ($\mathcal{E}\rightarrow0$) reveals three sequential power-law regimes in $T_\varphi$ and $Q$ as the effective coupling $t_c^{(0)}=t_c^2/\varepsilon_c$ weakens relative to the intra-chain energy scales, followed by an asymptotic plateau in the decoupled limit:

\textit{(i) Direct coupler-noise regime} ($T_\varphi \propto \varepsilon_c^2$, $Q \propto \varepsilon_c$)

At small detunings ($\varepsilon_c \rightarrow 0$, $t_c^{(0)} \rightarrow \infty$), dephasing is governed by direct gate fluctuations in the central coupler ($A_{\mu_c}$). In this regime, the leading-order qubit frequency at the Majorana sweet-spot scales as $ \Omega_q \approx t_c^2[1+\cos(\theta)]\,|\cos(\phi/2)|/(2\varepsilon_c)$. Therefore, its linear susceptibility with respect to $\mu_c$ in Eq.~\eqref{eq:susceptibility_muJ} diverges as $|\partial_{\mu_c} \Omega_q| \propto \varepsilon_c^{-2}$, yielding a quadratic growth in the coherence time ($\propto \varepsilon_c^{2}$) and a linear increase in the quality factor,   
\be \label{eq:coupler_noise_normal}
T_\varphi(\varepsilon_c) \approx \frac{2\sqrt{2}\,\hbar \, |\sec(\phi/2)|}{ t_c^2 \,[1+\cos(\theta)] \, \tilde{\sigma}_{1,\mu_c}} \, \varepsilon_c^2 \, , \quad
Q(\varepsilon_c)\approx \frac{\varepsilon_c}{\sqrt{2}\pi\,\tilde{\sigma}_{1,\mu_c}} \, . 
\ee
This scaling maps into the coupler-noise-dominated regime previously discussed in Refs.~\cite{Theory2609, Theory2610}, as it stems directly from the general properties of the effective cotunneling denominator.

\textit{(ii) Polarization-noise regime} ($T_\varphi \propto \varepsilon_c$, $Q \sim \mathrm{const}$)

As $\varepsilon_c$ increases, direct coupler fluctuations ($\propto \varepsilon_c^{-2}$) drop rapidly. In this intermediate window, both electrostatic noise in the coupler and intra-chain fluctuations in the QDs and hybrids ($A_\mu, A_{\mu_s}$) modulate the boundary MZM wavefunction on the inner-dots, while the parity splitting of the chains remains negligible ($t_c^{(0)} \gg {\cal E}$). In general, the qubit frequency scales as $\Omega_q \propto W \, {\cal P} \, t_c^{(0)}$, where ${\cal P}$ measures the local Majorana character (reducing to the leading-order prefactor ${\cal P}^{(0)} = \Delta_p/\sqrt{\Delta_p^2+\varepsilon_\dw^2}$ with $\varepsilon_\dw = \epsilon_\dw + \delta\epsilon_\dw^c/2$ in homogeneous $N=2$ chains, cf. Eq.~\eqref{eq:V_cJ_renorm}, Sec.~\ref{sec:discussion.MajoranaQuality}, and App.~\ref{app:MP}), and $W$ is the local spectral weight of the MZM on the inner-dot, cf. the SM for details. Consequently, the system enters a new asymptotic regime once the induced polarization-noise exceeds the bare coupler fluctuations,  $| \delta (W \, {\cal P}) | \, t_c^{(0)} > W \, {\cal P} |\delta t_c^{(0)}|$. Note that the explicit $\mu_c$-dependence entering through the local inner-dot renormalization $\delta\epsilon_\dw^c \propto \varepsilon_c^{-1}$ also contributes to the $\varepsilon_c^{-2}$ decay at small detunings; in poorly protected chains, resonant coupler-induced renormalizations can thus make inner-dot noise dominant in this low-detuning regime.

In the polarization-noise regime, both Majorana-character ($\delta{\cal P}$) and local spectral-weight ($\delta W$) fluctuations induced by $\mu_c$-independent chain noise ($\lambda \in \{\mu, \mu_s\}$) share the exact same scaling $|\partial_{\lambda} \Omega_q| \propto |\partial_{\lambda} (W \, {\cal P})| \, t_c^{(0)} \propto \varepsilon_c^{-1}$, yielding $T_\varphi \propto \varepsilon_c$ and a detuning-independent plateau in the quality factor $Q$. Crucially, this intermediate regime is a distinct prediction of our framework: it provides a microscopic description of a dephasing mechanism that was previously only suggested in Refs.~\cite{Theory2609, Theory2610} as a potential noise channel from Majorana weight fluctuations at the inner-dots. Moreover, this mechanism persists and continues to limit the quality factor even as the chain length $N$ increases as the degree of localization $W$ on the inner-dot lacks topological protection and continues to fluctuate at first order.

\textit{(iii) Splitting-noise regime} ($T_\varphi \propto \varepsilon_c^{-1}$, $Q \propto \varepsilon_c^{-2}$)
 
At larger detunings, fluctuations induced by the coupler fall below the fluctuations in the energy-splitting of the chains~\cite{Theory2610, Theory2609} ($A_\mu, A_{\mu_s}$). As long as the inter-chain coupling exceeds the residual chain splitting ($\Omega_q^{(0)} \propto t_c^{(0)} \gg |\mathcal{E}|$), one can expand the qubit frequency as $\Omega_q \propto  t_c^{(0)} +  \mathcal{E}^2/t_c^{(0)}$ showing that the longitudinal chain noise enters at second-order.
Thus, both the diagonal and cross second-order susceptibilities associated with $\mu_c$-independent fluctuations in the chain $\lambda_i \in \{\mu_j, \mu_{s,j}\}$ scale as $\partial_{\lambda_i}\partial_{\lambda_j}\Omega_q \propto (\partial_{\lambda_i}\mathcal{E})(\partial_{\lambda_j}\mathcal{E})/t_c^{(0)} \propto \varepsilon_c$, being inversely proportional to the bare qubit frequency.
Consequently, the coherence time in the weak-coupling regime decays as $T_\varphi \propto \varepsilon_c^{-1}$ and $Q \propto \varepsilon_c^{-2}$.

While this splitting-dominated scaling has been previously discussed in phenomenological models~\cite{Theory2609, Theory2610}, a key difference is that our microscopic framework explicitly distinguishes between QD ($\mu$) and hybrid ($\mu_s$) degrees of freedom, where fluctuations in the hybrid segment simultaneously induce correlated local on-site noise and effective bond noise.

\textit{(iv) Decoupled-noise regime} ($T_\varphi, \, Q \sim \mathrm{const}$)

Finally, the limit of large detunings ($\varepsilon_c\rightarrow\infty$) corresponds to the weak-coupling regime ($t_c^{(0)} \ll {\cal E}$). In this limit, the transition energy reduces to the isolated chain parity splitting $\Omega_q\approx 2|\mathcal{E}|$. Thus, the qubit frequency and the spectral susceptibilities become independent of $\varepsilon_c$, causing the dephasing time to saturate at a constant minimum plateau $T_{\varphi} (\varepsilon_c \rightarrow \infty)\sim \mathrm{const.}$ that reflects the intrinsic lifetime of the decoupled Kitaev chains\footnote{Notice that this saturation remains distinct from time-domain parity-oscillation protocols initialized in a local parity state~\cite{Theory2610}: once the inter-chain coupling drops below the chain-splitting, the eigenstates align with the local parity basis, freezing most noise realizations while only a narrow resonant fraction continues to oscillate, yielding a linearly growing decay time ($T_\varphi \propto \varepsilon_c$) accompanied by vanishing oscillation visibility.}.

As the sequence of power laws shows, retaining the full microscopic degrees of freedom is essential to identify, in each parameter regime, which noise source dominates, coupler or intra-chain noise, and through which mechanism. Whereas effective spinless models absorb these effects into generic phenomenological fluctuations, our framework explicitly tracks how local gate variations in the coupler, the QDs, and the hybrid segments of the chains propagate through the coupler-mediated tunneling (i), the boundary Majorana degree of localization (ii), and the residual chain splitting (iii). Moreover, it naturally incorporates cross-couplings and higher-order susceptibilities, which become essential at noise sweet-spots where linear dephasing contributions vanish.

\subsubsection{Asymptotics: Hybrid Coupler}

Replacing the normal QD with a hybrid coupler ($\Gamma_c \neq 0$) qualitatively modifies the strong-coupling regime by regularizing the resonant cotunneling divergence at $\varepsilon_c \to 0$. Expanding the cotunneling denominator as $\Lambda_c(\varepsilon_c) = \Gamma_c^2 + 2V_{z,c}\varepsilon_c + \varepsilon_c^2$ identifies a characteristic SC crossover scale, $\varepsilon_{sc} = \Gamma_c^2/(2V_{z,c})$, separating two ABS dispersion regimes [Fig.~\ref{fig:schematics}~(b)]. For large detunings ($|\varepsilon_c| \gg \varepsilon_{sc}$), the ABS disperses linearly ($\varepsilon_{A,c} \approx |\mu_c| - V_{z,c} = \varepsilon_c$) with a well-defined charge character ($|u| \gg |v|$ or $|v| \gg |u|$), rendering the junction as sensitive to charge noise as a normal coupler. Close to resonance ($|\varepsilon_c| \lesssim \varepsilon_{sc}$), however, the electron and hole components hybridize ($u \sim v$) and the dispersion becomes nonlinear ($\varepsilon_{A,c} \approx \sqrt{\mu_c^2 + \Gamma_c^2} - V_{z,c}$), flattening $\partial_{\mu_c}\varepsilon_{A,c}$ and suppressing sensitivity to local charge fluctuations. In realistic hybrid devices, this intrinsic protection from the ABS spectral curvature compounds with the electrostatic screening of the proximitized segment.

In the Zeeman-dominated limit ($V_{z,c} \gg \Gamma_c$), Eq.~\eqref{eq:susceptibility_muJ} yields the asymptotic scaling
\be \label{eq:asymptotic_hybrid}
T_\varphi(\varepsilon_c) \approx T_\varphi(0) \left[ 1 + 
\frac{\varepsilon_c}{\varepsilon_{sc}} \right]^2 , \quad
Q(\varepsilon_c) \approx Q(0) \left[ 1 + 
\frac{\varepsilon_c}{\varepsilon_{sc}} \right] .
\ee
This expression smoothly recovers the normal QD power-law scaling of Eq.~\eqref{eq:coupler_noise_normal} for $\varepsilon_c \gtrsim \varepsilon_{sc}$. As $\varepsilon_c \to 0$, however, the coherence time no longer collapses quadratically, but instead saturates at a finite zero-detuning plateau,
\be\label{eq:plateau_hybridcoupler}
T_\varphi(0) \approx \frac{2\sqrt{2}\,\hbar \, |\sec(\phi/2)|}{ t_c^2 \, [1+\cos(\theta)] \, \tilde{\sigma}_{1,\mu_c}^{sc}} \, \varepsilon_{sc}^2 \, , \quad
Q(0)\approx \frac{\varepsilon_{sc}}{\sqrt{2}\pi\,\tilde{\sigma}_{1,\mu_c}^{sc}} \, . 
\ee
Note that these zero-detuning values follow directly from Eq.~\eqref{eq:coupler_noise_normal} upon substituting $\varepsilon_c \to \varepsilon_{sc}$ together with the order-of-magnitude suppression of $\tilde{\sigma}_{1,\mu_c}^{sc}$ due to superconducting electrostatic screening, cf. Table~\ref{tab:noise_parameters}. Thus, maximizing $\varepsilon_{sc}$ via strong proximity hybridization $\Gamma_c$ provides a direct pathway to operate Majorana parity qubits at high frequencies without compromising coherence.

\section{Optimizing dephasing and quality factors \label{sec:discussion}}

To achieve a robust parity qubit, we propose a comprehensive optimization strategy along three main paths: (i) actively controlling the degree of Majorana localization by electrostatically compensating for the coupler-induced renormalization effects in the inner-dots; (ii) scaling the system to longer chains to systematically reduce the noise associated with both the Majorana degree of localization and the residual chain splitting; and (iii) leveraging the hybrid coupler architecture to improve the primary dephasing bottleneck of the junction close to resonance, thereby enabling Majorana operations at high frequencies. 

To validate these strategies, our full numerical calculations of the dephasing rate incorporate the various independent local $1/f$ noise sources $\lambda_i \in\{\mu_j, \mu_{s,j}, \mu_c\}$ ---each fluctuating independently when evaluating the susceptibilities---up to second-order in the gate susceptibilities, extending Eq.~\eqref{eq:gamma_phi} with the full quadratic contribution
$\Gamma_{\varphi,2}^2=\hbar^{-2}\sum_{i,j} A_i^2 A_j^2 (\partial_{\lambda_i}\partial_{\lambda_j} \Omega_q)^2 \ln^2[1/(\omega_{ir} t_{\text{exp}})]$, cf. the SM for details.

To capture strong coupling beyond second-order perturbation theory and handle arbitrary chain lengths ($N \ge 2$), we use the full single-particle BdG Hamiltonian with all intra-chain hybrids and the central coupler treated explicitly. In the absence of Coulomb interactions, the parity-qubit frequencies follow directly from the two lowest positive BdG eigenvalues ($0 \le E_0 \le E_1$) as $\Omega_q^{\mathrm{even/odd}} = E_1 \pm P_{\mathrm{GS}} E_0$, where $P_{\mathrm{GS}} = \pm 1$ is the ground-state fermion parity. This avoids many-body diagonalization and lets us evaluate first- and second-order gate susceptibilities efficiently, cf. the SM for details.

For $N \ge 3$, coordination asymmetry~\cite{Wimmer2025} distinguishes outer-dots ($\eta_j = 1$), bulk-dots ($\eta_j = 2$), and inner-dots (coupled to one intra-chain hybrid plus the central coupler). Because strong hybridization breaks the simple perturbative rule $\mu_j = V_z + \eta_j \delta\mu$, we treat $\mu_{\mathrm{edge}}$, $\mu_{bulk}$, and $\mu_s$ as independent parameters. For isolated chains, we obtain the Majorana sweet spot using a Covariance Matrix Adaptation Evolution Strategy (CMA-ES)~\cite{Deb2000,Hansen2016} that maximizes the MP, inner-dot localization, and excitation gap ($\mathcal{E}_1 - \mathcal{E}_0$) while keeping the zero-mode splitting negligible ($\mathcal{E}_0 \to 0$).

\subsection{Junction Majorana Quality\label{sec:discussion.MajoranaQuality}}

As introduced in Sec.~\ref{sec:qubit}, the Josephson potentials in Eq.~\eqref{eq:V_cJ_renorm} are governed by the prefactor ${\cal P}^{(0)} = \Delta_p/\sqrt{\Delta_p^2+\varepsilon_\dw^2}$ (with $\varepsilon_\dw = \epsilon_\dw$ for direct coupling). As we discuss in what follows, this prefactor coincides directly with the bare MP~\cite{Bena2015, Bena2016, Glodzik2020, Aksenov2020, Souto2022, Leijnse2024, Ola2024, Samuelson2025}, a quantity that physically  evaluates the Majorana character of the wavefunction and quantifies the local overlap between MZMs. The local MP projected onto the low-energy spin-down sector at a given site $j$ of the chains is defined from the parity transition elements $w_j = \bra{\psi_o} (c_{j,\dw} + c_{j,\dw}^\dagger) \ket{\psi_e}$ and $z_j = \bra{\psi_o} (c_{j,\dw} - c_{j,\dw}^\dagger) \ket{\psi_e}$ as
\be \label{eq:MP_definition}
{\cal P}_j = \frac{|w_j|^2-|z_j|^2}{|w_j|^2+|z_j|^2} \,.
\ee
For an isolated minimal chain formed by two QDs $j=\{1,2\}$, evaluating Eq.~\eqref{eq:MP_definition} with the bare low-energy states of App.~\ref{app:low_energy_projection} yields ${\cal P}_{1/2}^{(0)} = \mp \Delta_p/\sqrt{\Delta_p^2+\epsilon_\dw^2}$. Including high-energy virtual spin-up dressing up to $\mathcal{O}(t^4/\Lambda_s^2)$ in the off-resonant limit ($\epsilon_\dw \gg \Delta_p$, cf. App.~\ref{app:MP} and the SM) gives
\be \label{eq:MP_microscopic}
{\cal P}_{1/2} \approx \mp \frac{\Delta_p}{\epsilon_\dw} \pm \frac{2(\Delta_s-\Delta_x)(\alpha+V_y)}{\epsilon_\dw^2-\epsilon_{\up}^2}.
\ee

When the chains are coupled through a normal or a hybrid coupler, the local renormalization on the inner-dots in Eq.~\eqref{eq:H_cJ_renorm_0} shifts the average spin-down level to $\varepsilon_\dw = \epsilon_\dw + \delta\epsilon_\dw^c/2$ (cf. App.~\ref{app:MP} and the SM), yielding the renormalized prefactor ${\cal P}^{(0)} = \Delta_p/\sqrt{\varepsilon_\dw^2 + \Delta_p^2}$ in Eq.~\eqref{eq:V_cJ_renorm} for weak local asymmetry ($|\delta\epsilon_\dw^c| \ll |t_\dw|$). This shift detunes the inner-dots from resonance, degrading the MP and pushing the MZMs into the bulk. We quantify this via the global correlated MP, ${\cal P} = \prod_j \vert{}{\cal P}_j\vert{}$ (cf. App.~\ref{app:MP}).

\begin{figure}[t!]
  \centering
  \includegraphics[width=1.05\columnwidth]{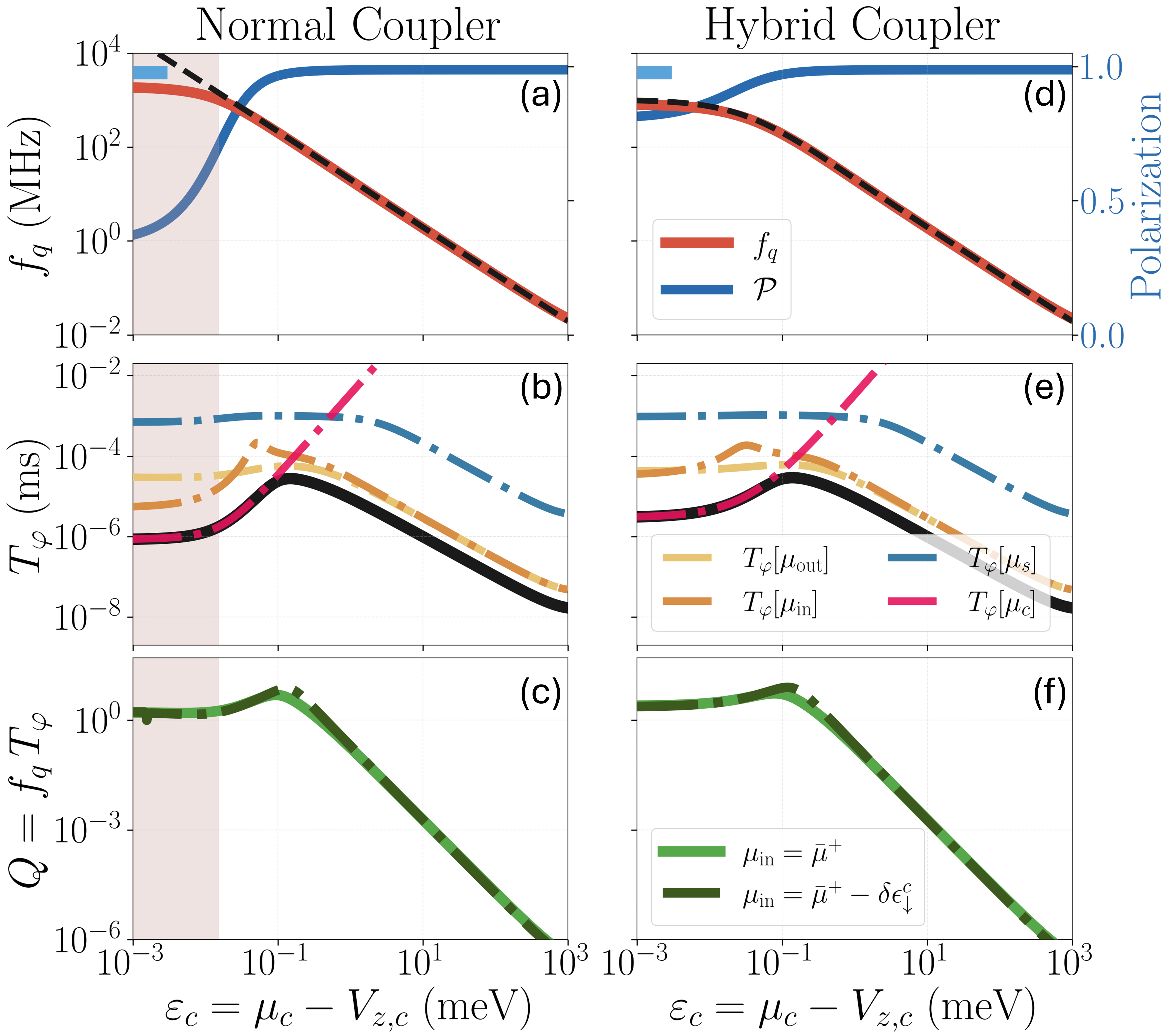}
  \caption{
{\bf Dephasing source analysis and local compensation for a minimal $N=2$ chain.} Columns compare the normal coupler ($\Gamma_c = 0$, $V_{z,c} = 0.3$~meV) and a hybrid coupler ($\Gamma_c = 0.1$~meV, $V_{z,c} = 0.2$~meV) as a function of detuning $\varepsilon_c$. Top panels: Uncompensated qubit frequency $f_q$ (solid red, left axis) and global MP ${\cal P}$ (solid blue, right axis). Marks on the vertical axis denote the characteristic excitation gap of the isolated short-chain ($\sim 3.9$~GHz, blue). The black dashed line represents the leading-order analytical approximation $\Omega_q^{(0)}$ in Eq.~\eqref{eq:omega_0_q}. The red shaded region highlights the strong-coupling regime ($\varepsilon_c \lesssim t_c$) where direct hybridization and strong renormalization of the inner-dots suppress the MP in the chains. Middle panels: Decomposition of the uncompensated pure dephasing time $T_\varphi$ (total in solid black), isolating local charge fluctuations from outer- $T_\varphi[\mu_{out}]$ and inner-dots $T_\varphi[\mu_{in}]$, intra-chain hybrid links $T_\varphi[\mu_{s}]$, and the central coupler $T_\varphi[\mu_{c}]$ (up to diagonal 2nd-order contributions; total $T_\varphi$ also includes all 2nd-order cross terms). Bottom: Quality factor $Q=f_q T_\varphi$ for uncompensated ($\mu_{in}=\bar{\mu}^+$) and locally compensated ($\mu_{in}=\bar{\mu}^+ - \delta\epsilon_\dw^c$) inner-dots. We use $A_{\mu_c}=0.59\,\mu$eV, $V_z=0.3$~meV, $V_{z,s}=0.1$~meV, $\Gamma_s=0.2$~meV, $t=50\,\mu$eV, $t_c=10\,\mu$eV, and $\theta=\pi/5$. 
}
  \label{fig:qubit_compensated}
\end{figure}

To illustrate this effect, Figure~\ref{fig:qubit_compensated}~(a-c) analyzes the properties of the parity qubit with a normal QD coupler ($\Gamma_c = 0$) considering minimal chains ($N=2$). As the coupler is tuned towards resonance ($\varepsilon_c\rightarrow0$), the strong local renormalizations and direct hybridization induced by the coupler push the inner-dots far from their sweet-spot configuration. Consequently, in Fig.~\ref{fig:qubit_compensated}~(a) the MP (blue curve) drops sharply near resonance, signaling a severe overlap of the MZMs in the chain and leakage into the coupler (red shaded region). This degraded Majorana quality manifests as a sub-linear flattening of the qubit frequency $f_q$ (red curve), which deviates from the bare qubit frequency at the Majorana sweet-spot, $\Omega_q^{(0)} \propto \varepsilon_c^{-1}$ (dashed line), and saturates on the scale of the bare coupler tunneling $t_c$ ($\sim 2\,$GHz) once $\varepsilon_c \lesssim t_c$ (shaded region). 

Figure~\ref{fig:qubit_compensated}~(b) shows that direct coupler fluctuations ($T_\varphi[\mu_c]$) dominate at low detuning, while outer- and inner-dot splitting-noise take over at large detuning; intra-chain hybrid noise ($T_\varphi[\mu_s]$) remains orders of magnitude weaker throughout. In the large-detuning tail, second-order cross-derivatives $\partial_{\mu_i}\partial_{\mu_j}\Omega_q$ ($i \neq j$)  reduce $T_\varphi$ and $Q$ by nearly a factor of two relative to the diagonal contributions alone, as can be seen in panels~(b, e), where the total dephasing time (solid black) lies below the individual outer- and inner-dot channels ($T_\varphi[\mu_{out}], T_\varphi[\mu_{in}]$). 
Near resonance ($\varepsilon_c \lesssim t_c$, shaded region), keeping the normal coupler explicitly avoids the perturbative collapse of Eq.~\eqref{eq:coupler_noise_normal}: as $f_q$ flattens, its gate susceptibility saturates, producing finite plateaus in $T_\varphi$ and $Q$. Moreover, additional high-frequency noise sources beyond $1/f$ charge noise may also induce appreciable relaxation~\cite{Exp2607}.

To mitigate these effects and restore the Majorana sweet-spot condition, the chemical potential of the inner-dots can be electrostatically compensated\footnote{We regularize on the scale $t_c$ near resonance for a normal coupler to avoid the unphysical divergence of the perturbative shift, thus $\varepsilon_c^{-1} \to \varepsilon_c/(\varepsilon_c^2+t_c^2)$.}, yielding $\mu_{in} \approx \bar{\mu}^+ - \delta \epsilon^c_\dw$. Restoring the local resonance condition recovers both Majorana localization and the expected linear $\varepsilon_c^{-1}$ scaling of $f_q$ (not shown), which in turn suppresses intra-chain noise and modestly raises the peak quality factor, see dash-dotted line in Figs.~\ref{fig:qubit_compensated}~(c, f). In minimal chains, however,  the gain is limited because coupler and splitting-noise still compete near the peak. For the normal coupler, compensation also drives a level crossing near $f_q \approx 2$~GHz, producing a sharp dip in $Q$ [Fig.~\ref{fig:qubit_compensated}~(c)].

Nevertheless, inner-dot compensation is essential to isolate the central coupler as the primary dephasing bottleneck --- a crossover that becomes fully realized in longer chains, where intra-chain noise is suppressed. This requirement is equally critical for time-dependent pulsed protocols such as Ramsey interferometry~\cite{PRB111075416, Theory2610} as rapidly pulsing a coupler into the strong-coupling regime to execute fast $\pi/2$ rotations without synchronized inner-dot compensation transiently degrades the MP and introduces pulse errors.

Once the coupler emerges as the primary limiting factor, upgrading to a hybrid coupler architecture ($\Gamma_c \neq 0$) directly mitigates these near-resonance limitations even in minimal chains, see Figs.~\ref{fig:qubit_compensated}~(d-f). 
By regularizing the cotunneling denominator at zero detuning ($\Lambda_c \to \Gamma_c^2$), the hybrid coupler limits the bare qubit frequency $\Omega_q^{(0)}(0)$ below the bulk excitation gap of the isolated chains, eliminating the level-crossing dip and preventing the low-detuning collapse of the compensated $Q$, while keeping $\delta\epsilon_\downarrow^c$ bounded so that Majorana localization is largely preserved even without compensation, see panel~(d). Simultaneously, the ABS spectral curvature flattens the coupler susceptibility near resonance, raising $T_\varphi[\mu_c]$ at low detuning compared to the normal coupler even at the same noise amplitude $A_{\mu_c}$, see Figs.~\ref{fig:qubit_compensated}~(b, e).

Despite these improvements, minimal $N=2$ chains remain constrained by the early onset of longitudinal splitting-noise at moderate detunings ($\varepsilon_c \gtrsim 0.1$~meV), which truncates both $T_\varphi$ and $Q$ before reaching high quality factors. Because intrinsic trade-offs between the excitation gap and MP~\cite{Alvarado2026} constrain sweet-spot tuning, optimizing $N=2$ chains alone cannot overcome this bottleneck. Achieving substantial further improvements in the qubit quality factor therefore requires scaling the system to longer chains, which exponentially suppresses intra-chain splitting- and polarization-noise.

\subsection{Longer Chains\label{sec:discussion_longerchains}}

\begin{figure}[t!]
  \centering
  \includegraphics[width=1\columnwidth]{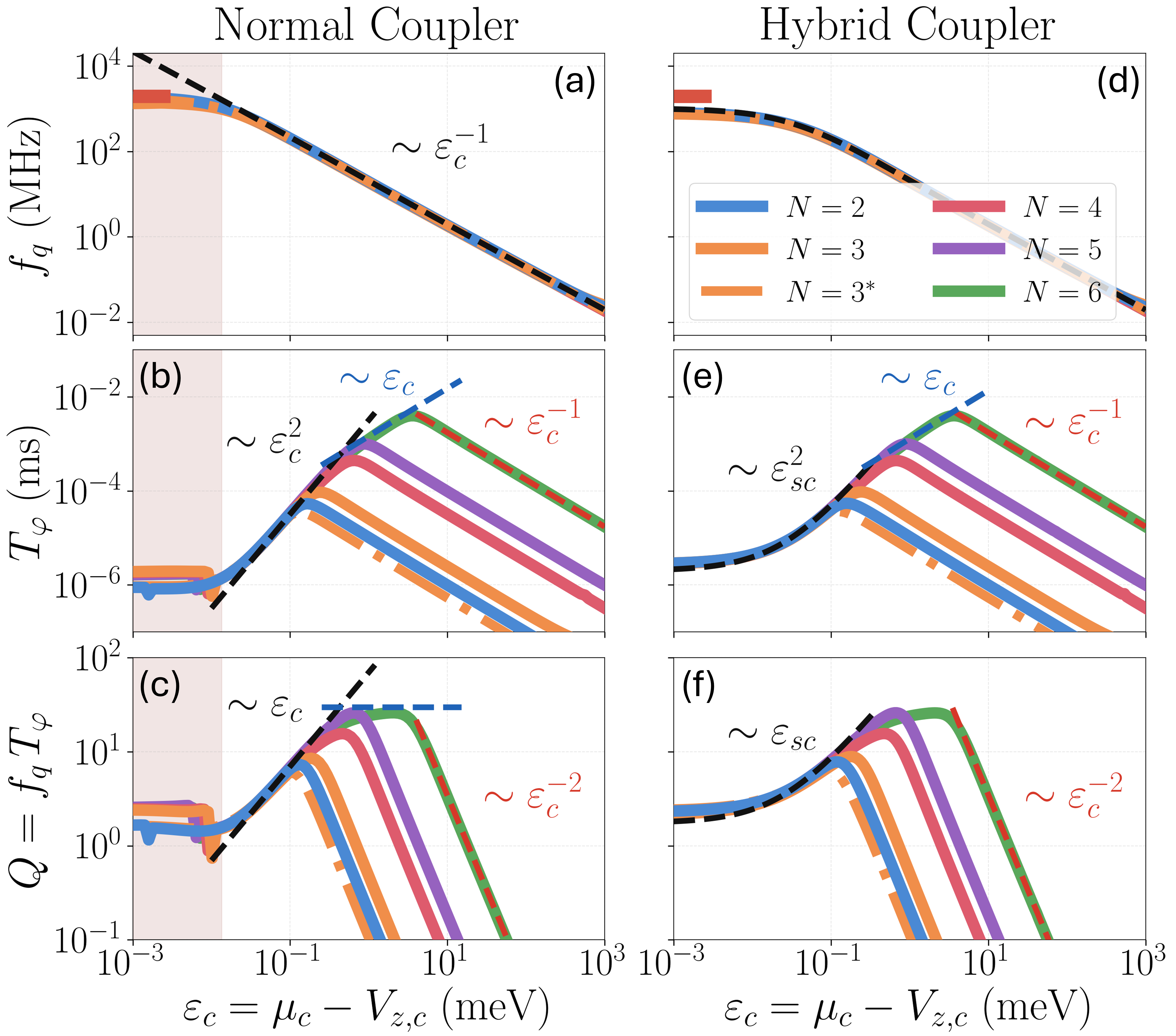}
  \caption{
{\bf Asymptotic noise regimes for a normal and hybrid coupler and scaling with chain length.} Columns compare the normal coupler ($\Gamma_c = 0.0$, $V_{z,c} = 0.3$~meV) and a hybrid coupler ($\Gamma_c = 0.1$~meV, $V_{z,c} = 0.2$~meV). For $N=3$, two different Majorana sweet-spot configurations are identified: $N=3$ maximizing MP (solid line), and $N=3^*$ maximizing the excitation gap (dash-dotted line). The red shaded region across the left column highlights the strong-coupling regime ($\varepsilon_c \lesssim t_c$) where direct hybridization with the resonant normal coupler suppresses the MP and produces the low-detuning plateaus. Top panels: Uncompensated qubit frequency $f_q$. Marks on the vertical axis denote the characteristic excitation gaps of the isolated extended chains ($\sim 3$~GHz, red). The black dashed line represents the leading-order analytical approximation $\Omega_q^{(0)}$ in Eq.~\eqref{eq:omega_0_q}. Middle and Bottom panels: Compensated pure dephasing time $T_\varphi$ (up to 2nd-order contributions including all 2nd-order cross terms) and quality factor $Q=f_q T_\varphi$. Dashed lines highlight the analytically derived asymptotic power laws for the dominant noise mechanisms. At low detunings, normal coupler metrics scale following Eq.~\eqref{eq:coupler_noise_normal}, whereas the hybrid coupler is governed by Eqs.~\eqref{eq:plateau_hybridcoupler} and \eqref{eq:asymptotic_hybrid}. We use the same coupler-noise amplitude $A_{\mu_c}=0.59\,\mu$eV in both columns, $V_z=0.3$~meV, $V_{z,s}=0.1$~meV, $\Gamma_s=0.2$~meV, $t=50\,\mu$eV, $t_c=10\,\mu$eV, and $\theta=\pi/5$. 
}
  \label{fig:qubit_asymptotics}
\end{figure}

To elucidate the transition from finite-size effects to robust topological protection, Figure~\ref{fig:qubit_asymptotics} illustrates the qubit frequency $f_q$, dephasing times $T_\varphi$, and quality factors $Q$ for chain lengths ranging from $N=2$ to $N=6$, comparing the performance of normal ($\Gamma_c = 0$) and hybrid ($\Gamma_c \neq 0$) couplers. In general, the global scaling across the detuning axis is governed by the competition between local coupler fluctuations, which are independent of chain length $N$, and intra-chain noise channels, which are progressively suppressed as the array of QDs grows. 
Across the detuning range, long chains clearly display the three sequential dephasing regimes derived in Sec.~\ref{sec:dynamics.decoherence} [dashed power-law lines in Fig.~\ref{fig:qubit_asymptotics}~(b,e)]: (i) direct coupler-noise at small detunings ($T_\varphi \propto \varepsilon_c^2, \; Q \propto \varepsilon_c$ for the normal coupler, regularized to finite $\varepsilon_{sc}$-plateaus for the hybrid coupler), (ii) an intermediate polarization-noise regime ($T_\varphi \propto \varepsilon_c, \; Q \sim \mathrm{const}$), and (iii) the longitudinal splitting-noise tail at large detunings ($T_\varphi \propto \varepsilon_c^{-1}, \; Q \propto \varepsilon_c^{-2}$). The intermediate polarization-noise window does not appear in all regimes: in shorter chains ($N \le 4$), or at weak coupling where polarization fluctuations stay small, the qubit crosses directly from coupler noise ($\propto \varepsilon_c^2$) to splitting-noise ($\propto \varepsilon_c^{-1}$).

As the chain length increases, the spatial delocalization of the MZMs across the array stabilizes the boundary MP against local gate fluctuations; consequently, direct coupler-noise remains the dominant bottleneck over a wider detuning window, pushing the onset of the intermediate linear regime to larger detunings $\varepsilon_c$, see Fig.~\ref{fig:qubit_asymptotics}~(b, e). This intermediate linear regime in the dephasing time is driven by polarization-noise and defines the best operational regime at the transition into the splitting-noise tail ($\propto \varepsilon_c^{-1}$). Furthermore, as longitudinal splitting fluctuations require hybridizing the boundary MZMs across the entire array, the high-detuning decay tail is exponentially suppressed with increasing $N$, see Figs.~\ref{fig:qubit_asymptotics}~(b, e) and (c, f).

Across all chain lengths, second-order cross-terms ($\partial_{\mu_i}\partial_{\mu_j}\Omega_q$, $i \neq j$) dominate the splitting-noise tail, without changing its asymptotic scaling ($T_\varphi \propto \varepsilon_c^{-1}$, $Q \propto \varepsilon_c^{-2}$). 
For the normal coupler near resonance ($\varepsilon_c \lesssim t_c$, left shaded region), direct hybridization flattens $f_q$ ($\sim 2$~GHz) and pins $T_\varphi$ and $Q$ to a length-independent plateau with degraded MP. By contrast, the hybrid coupler follows the analytical $\varepsilon_{sc}$ scaling down to zero detuning.

Deviations from monotonic scaling with length in shorter arrays ($N \le 4$) are directly tied to the microscopic properties of the accessible Majorana sweet-spots and clearly distinguish short-, intermediate-, and long-chain regimes. In particular, the $3$-site chain represents a critical transitional regime between minimal and extended chains, as it possesses exactly one bulk-QD sandwiched between the boundaries. This forces a severe trade-off during sweet-spot optimization: maximizing MP lowers the excitation gap (${\cal P} \approx 0.99$, gap $\sim 2$~GHz; $N=3$), while maximizing the gap reduces MP and pushes the hybrids closer to resonance (${\cal P} \approx 0.96$, gap $\sim 4$~GHz; $N=3^*$). Because $N=3^*$ retains a larger residual splitting susceptibility ($\delta\mathcal{E} \neq 0$), its splitting-noise tail appears earlier and falls slightly below the symmetric $N=2$ chain---consistent with the sensitivity to imperfect sweet-spots in idealized Kitaev chains~\cite{Theory2609}.

\begin{figure*}[t!]
  \centering
  \includegraphics[width=\textwidth]{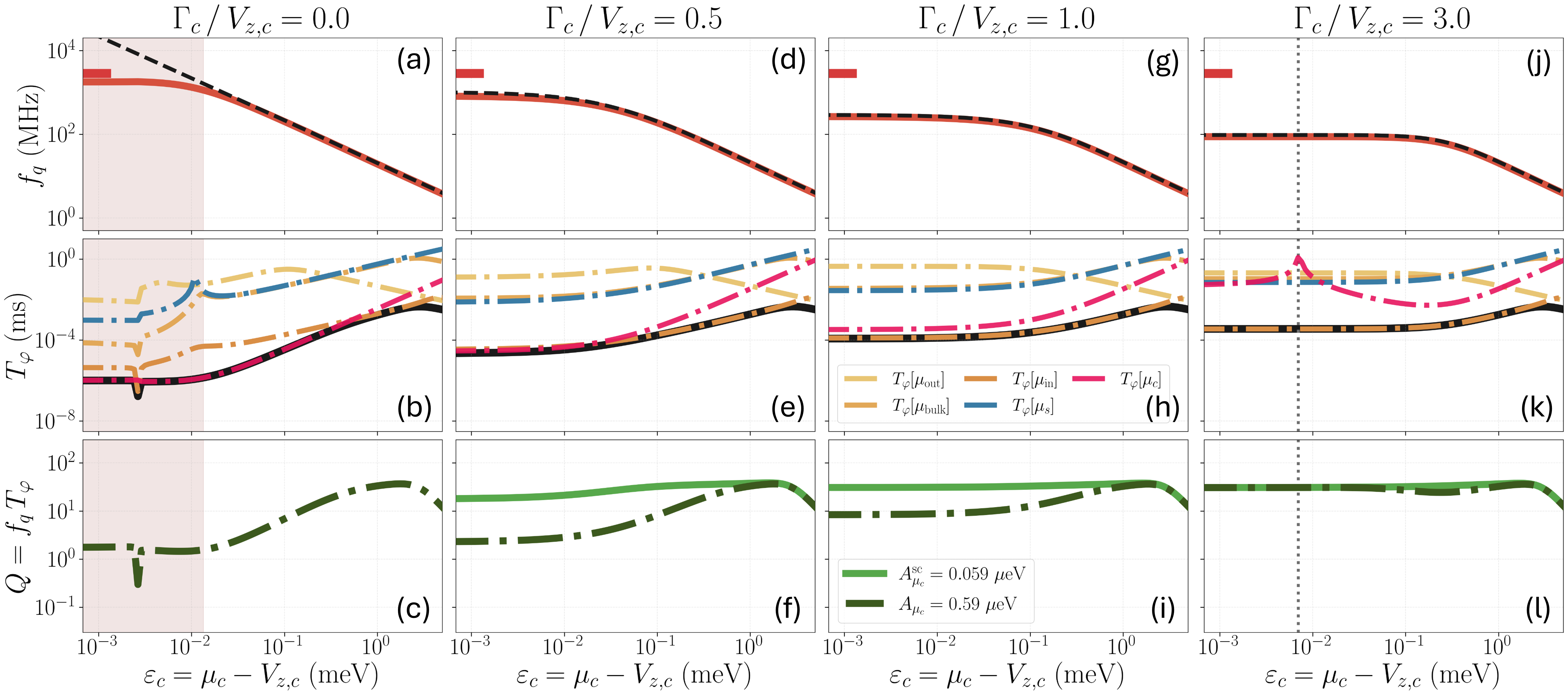}
  \caption{
{\bf Hybrid coupler optimization for an $N=6$ chain.} Columns show increasingly hybridized coupler regimes, from a normal ($\Gamma_c = 0.0$~meV, $V_{z,c} = 0.3$~meV) to a strongly hybridized ($\Gamma_c = 0.3$~meV, $V_{z,c} = 0.1$~meV) coupler as a function of detuning $\varepsilon_c$ (intermediate columns: $\Gamma_c = 0.1$~meV, $V_{z,c} = 0.2$~meV and $\Gamma_c = 0.2$~meV, $V_{z,c} = 0.2$~meV). We include compensation of inner-dots, a favorable lever-arm for the hybrid coupler case and a realistic detuning window. The red shaded region across the left column highlights the strong-coupling regime ($\varepsilon_c \lesssim t_c$) where direct hybridization with the resonant normal coupler suppresses the MP and produces the low-detuning plateaus. Top panels: Qubit frequency $f_q$ (solid red) and leading-order analytical approximation at the sweet-spot $\Omega_q^{(0)}$ in Eq.~\eqref{eq:omega_0_q} (black dashed-line). Marks on the vertical axis denote the characteristic excitation gap of the isolated long-chain ($\sim 3$~GHz, red). Middle panels: Decomposition of the pure dephasing time $T_\varphi$ [using $A_{\mu_c}=0.59\,\mu$eV for the normal coupler in (b) and $A_{\mu_c}^{sc}=0.059\,\mu$eV for the hybrid coupler in (e, h, k)], isolating local charge fluctuations from outer $T_\varphi[\mu_{out}]$, bulk $T_\varphi[\mu_{bulk}]$, inner-dots $T_\varphi[\mu_{in}]$, hybrid links in the chains $T_\varphi[\mu_{s}]$, and the central coupler $T_\varphi[\mu_{c}]$ (up to diagonal 2nd-order contributions; total $T_\varphi$ also includes all 2nd-order cross terms). Bottom: Quality factor $Q=f_q T_\varphi$ evaluated for two different coupler-noise amplitudes: for the normal case we always use $A_{\mu_c}=0.59\,\mu$eV, and for the hybrid coupler we compare a favorable lever-arm amplitude $A_{\mu_c}^{sc} = 0.059\,\mu$eV (solid green) with an unfavorable lever-arm equal to the normal coupler case $A_{\mu_c} = 0.59\,\mu$eV (dash-dotted dark green). The vertical dotted line in the rightmost column marks the first-order coupler-noise sweet-spot at $\varepsilon_c = 7.0\,\mu$eV. We use $V_z=0.3$~meV, $V_{z,s}=0.1$~meV, $\Gamma_s=0.2$~meV, $t=50\,\mu$eV, $t_c=10\,\mu$eV, and $\theta=\pi/5$. 
}
  \label{fig:qubit_noise_optimization}
\end{figure*}

The scaling analysis reveals a fundamental saturation in qubit performance for extended chains ($N \ge 6$). In the reference regime ($\Gamma_s = 0.2$~meV $> V_{z,s} = 0.1$~meV), the intra-chain hybrid segments remain far from any subgap ABS resonance ($\varepsilon_{A,s} = \sqrt{\mu_s^2 + \Gamma_s^2} - V_{z,s}  \approx 24$~GHz), keeping their collective charge-noise contribution negligible. Once the bulk is fully developed, however, inner-dot dephasing $T_\varphi[\mu_{in}]$ levels off into an intrinsic, $N$-independent ceiling: although longitudinal splitting-noise vanishes exponentially and the boundary polarization saturates to ${\cal P} \to 1$, the local spectral weight $W$ of the inner MZM on the junction QD lacks topological protection and remains sensitive to $\delta\mu_{in}$ at first order, cf. Sec.~\ref{sec:dynamics.decoherence} and the SM.

Overcoming this ceiling requires larger Zeeman splitting and intra-chain tunneling to widen the excitation gap and confine the MZMs more tightly at the edge QDs. Driving the intra-chain hybrids closer to their subgap parity crossing ($V_{z,s} \to \Gamma_s$), however, enhances hybrid-mediated long-range couplings~\cite{Miles2023, Alvarado2026} and gate susceptibilities. This creates competing sweet-spot branches that trade a larger excitation gap against stronger edge localization and lower noise sensitivity. Together with the $N=3$ vs. $N=3^*$ trade-off, these results show that maximizing static isolated-chain metrics is insufficient: robust parity qubits demand a holistic sweet-spot analysis that integrates junction-induced renormalizations and noise-susceptibility propagation.

Once intra-chain splitting-noise is suppressed in the optimal chain-length window ($N \approx 5-6$), qubit performance is instead limited by the operational constraints of the inter-chain coupler. As depicted in Fig.~\ref{fig:qubit_asymptotics}~(c), the peak quality factor ($Q\sim40$) for a normal coupler occurs at large detunings, where the qubit operates at prohibitively slow frequencies ($f_q \sim 10$~MHz) that hinder experimental control and readout, whereas tuning toward higher frequencies causes $T_\varphi$ and $Q$ to collapse toward the low-detuning plateau. By contrast, comparing Figs.~\ref{fig:qubit_asymptotics}~(c) and (f) highlights the key operational advantage of the hybrid coupler, even under the conservative assumption of an identical noise amplitude $A_{\mu_c}$, it replaces the low-detuning degradation with finite coherence plateaus at experimentally accessible higher frequencies.

\subsection{Coupler optimization}

We now optimize the hybrid coupler under experimentally relevant conditions by tuning its superconducting hybridization $\Gamma_c$, incorporating electrostatic screening, and compensating coupler-induced inner-dot renormalizations. To this end, Figure~\ref{fig:qubit_noise_optimization} tracks the evolution of the dominant noise channels for an $N=6$ chain as $\Gamma_c/V_{z,c}$ is progressively increased.

For a normal QD coupler ($\Gamma_c/V_{z,c} = 0$) in Fig.~\ref{fig:qubit_noise_optimization}~(a-c), assuming realistic lever arm values~\cite{Exp2607}, the quality factor peaks at $Q \approx 40$ at a large optimal detuning $\varepsilon^*_c \approx 1.8$~meV, restricting the optimal operational point to a rather slow qubit frequency of $f_q \approx 10$~MHz. In contrast, operating closer to resonance ($\varepsilon_c \to 0$) to gain qubit speed severely degrades coherence. In particular, tuning the coupler to $\varepsilon_c \approx 0.2$~meV to reach a typical experimental operating frequency of $f_q \approx 100$~MHz yields $T_\varphi \approx 0.1\,\mu$s and $Q \approx 10$. 

Upgrading to a hybrid coupler ($\Gamma_c > 0$) unlocks a twofold advantage. First, the intrinsic proximity effect strongly hybridizes the ABS, flattening the spectral dispersion and heavily suppressing the noise susceptibility to local gate fluctuations close to resonance ($\varepsilon_c\rightarrow0$). Consequently, the hybrid architecture develops robust operational plateaus at low detunings, improving both the coherence time and quality factor compared to the normal coupler case, even under the conservative assumption of maintaining the same lever arm as the normal QD, see dash-dotted lines in Fig.~\ref{fig:qubit_noise_optimization}~(f,i,l). Second, strongly proximitized hybrid segments naturally benefit from a reduced, favorable lever arm due to the screening of the parent SC. Fig.~\ref{fig:qubit_noise_optimization}~(f,i,l) shows that accounting for this suppressed noise amplitude ($A_{\mu_c}^{sc} = 0.059\,\mu$eV, solid lines) further elevates the quality factor across the entire detuning window. Specifically, at moderate hybridization ($\Gamma_c/V_{z,c} = 0.5$), the low-detuning quality factor increases by nearly an order of magnitude to $Q \approx 20-35$ at fast operating frequencies ($f_q \sim 300-800$~MHz); in particular, at $f_q \approx 100$~MHz ($\varepsilon_c \approx 0.2$~meV), the hybrid coupler boosts the dephasing time to $T_\varphi \approx 0.35\,\mu$s and $Q \approx 35$.

As $\Gamma_c/V_{z,c}$ increases, this combined suppression becomes so effective that direct coupler-noise ceases to be the primary dephasing bottleneck near resonance, see Fig.~\ref{fig:qubit_noise_optimization}~(e,h,k). 
Beyond suppressing its own local fluctuations, the hybrid coupler regularizes the cotunneling divergence at $\varepsilon_c \to 0$, limiting the bare qubit frequency $\Omega_q^{(0)}(0)$. Because polarization-noise scales directly with this frequency ($\partial_\lambda \Omega_q \propto \Omega_q^{(0)}\partial_\lambda \mathcal{P}$), the dephasing times of internal chain degrees of freedom ($\mu_s$ and $\mu_{bulk}$) increase inversely with $f_q(0)$, improving by more than an order of magnitude [cf. panels~(b) and~(e)].
By $\Gamma_c/V_{z,c} = 1.0$, direct coupler-noise drops below inner-dot fluctuations, and dephasing near resonance crosses over to a regime solely dominated by inner-dot polarization-noise ($T_\varphi[\mu_{in}]$), while intra-chain hybrid fluctuations ($T_\varphi[\mu_s]$) remain more than two orders of magnitude weaker owing to their off-resonant strongly hybridized regime ($\Gamma_s > V_{z,s}$), see Fig.~\ref{fig:qubit_noise_optimization}~(h). At this stage, because the increase in $T_\varphi[\mu_{in}]$ is offset by the progressive reduction of the bare resonant frequency $f_q(0)$, the system flattens onto an intrinsic chain-limited performance plateau ($Q \approx 30-40$ across the low-detuning window), see panels~(g-i).

Pushing the coupler proximity effect even further ($\Gamma_c/V_{z,c} = 3.0$) brings the first-order coupler-noise sweet-spot of Eq.~\eqref{eq:suscept_sweetspot_phi0} directly into the positive low-detuning plateau at $\varepsilon_c = 7.0\,\mu$eV (vertical dotted line), driving $T_\varphi[\mu_c]$ above $1$~ms while preserving fast qubit operation ($f_q \approx 88$~MHz), see Fig.~\ref{fig:qubit_noise_optimization}~(j-l). Although direct coupler fluctuations drop more than three orders of magnitude below inner-dot noise ($T_\varphi[\mu_{in}] \approx 0.4\,\mu$s), the low-detuning quality factor remains pinned at $Q \approx 30$. The reason is that linear gate compensation cancels only the normal shift ($\propto \Gamma_c^{-2}$), leaving uncompensated pairing terms ($\Delta_p^c, \Delta_s^c \propto \Gamma_c^{-1}$, Table~\ref{tab:micro_parameters}) whose relative weight grows with $\Gamma_c/V_{z,c}$. As a result, $T_\varphi[\mu_{in}](0)$ rises only slowly enough to offset the lower $f_q(0)$.

Since the coupler no longer limits coherence, its gate lever arm becomes irrelevant---as shown in panel~(l), where the quality factor for favorable and unfavorable coupler-noise amplitudes collapse onto a plateau across low detunings. Eliminating coupler noise at fast frequencies thus shifts the bottleneck from an $N$-independent coupler bound~\cite{Theory2610} onto inner-dot noise, enabling further chain optimization and scaling beyond $N = 6$.

\begin{figure}[t!]
  \centering
  \includegraphics[width=\columnwidth]{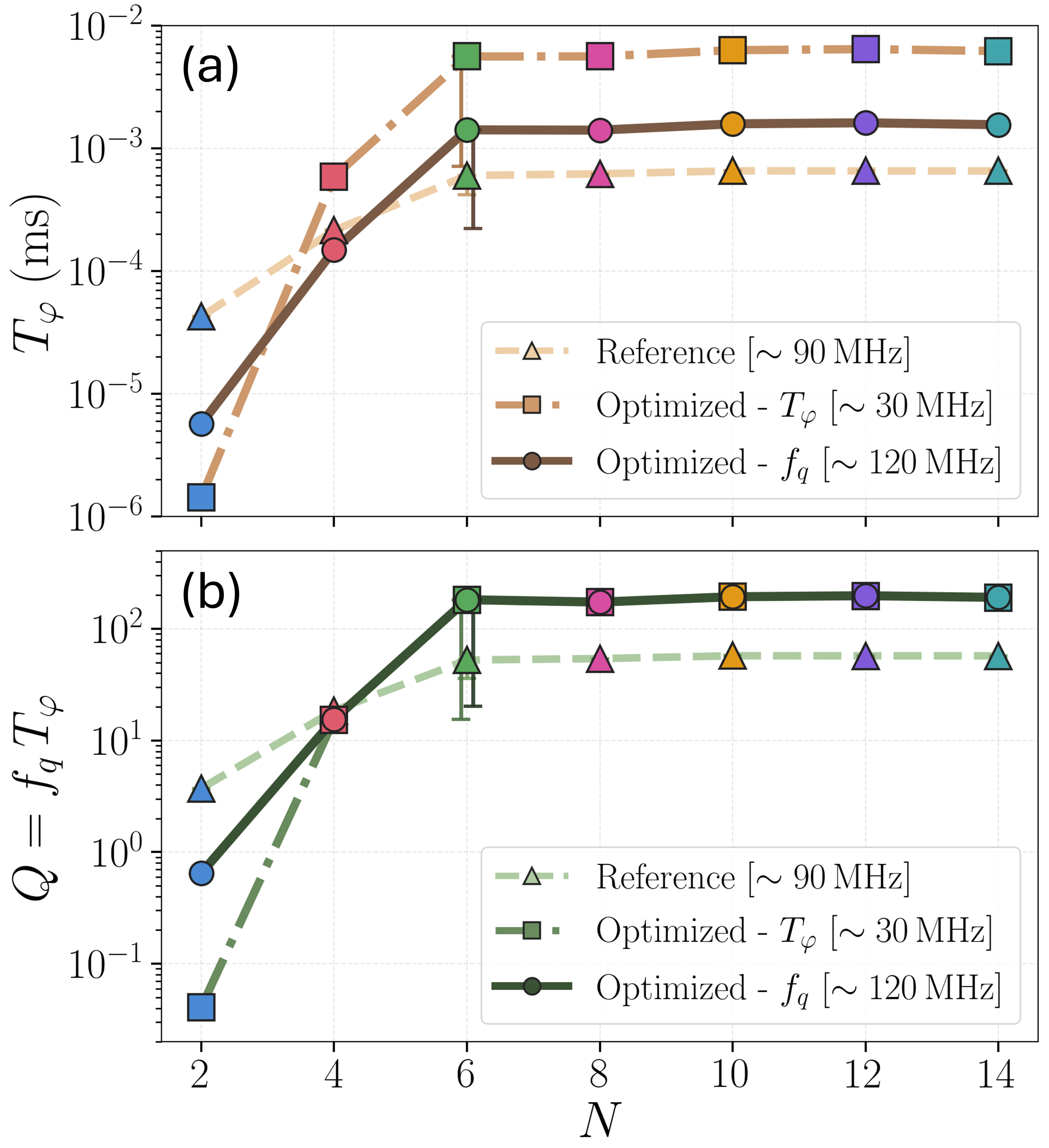}
  \caption{
\textbf{Extended-chain optimization and scaling with chain length for a strongly hybridized coupler.} Compensated pure dephasing time $T_\varphi$ (up to 2nd-order contributions including all 2nd-order cross terms) panel (a) and quality factor $Q = f_q T_\varphi$ panel (b) as a function of chain length $N$, evaluated at the fixed low-detuning plateau point marked in Fig.~\ref{fig:qubit_noise_optimization} ($\varepsilon_c = 7.0\,\mu$eV). Three operating regimes are compared at fixed fabrication parameters ($\Gamma_s = 0.2$~meV, $\Gamma_c = 0.3$~meV): the reference configuration of Fig.~\ref{fig:qubit_noise_optimization}, rightmost column (dashed lines, triangles; $V_z = 0.3$~meV, $V_{z,s} = V_{z,c} = 0.1$~meV, $t = 50\,\mu$eV, $t_c = 10\,\mu$eV; $f_q \approx 90$~MHz), and a high-field optimized regime obtained by doubling the global magnetic field ($V_z = 0.6$~meV, $V_{z,s} = V_{z,c} = 0.2$~meV) with enhanced intra-chain hopping ($t = 70\,\mu$eV) for reduced coupler tunneling $t_c = 5\,\mu$eV (Optimized-$T_\varphi$, dash-dotted lines, squares; $f_q \approx 30$~MHz) and identical reference barrier $t_c = 10\,\mu$eV (Optimized-$f_q$, solid lines, circles; $f_q \approx 120$~MHz). Markers denote the ensemble median over $M = 100$ independent CMA-ES isolated-chain Majorana sweet-spot optimization realizations, while vertical error bars indicate the 16th--84th percentile dispersion range (smaller than the symbol size for $N \neq 6$). Perturbative inner-dot compensation is applied throughout. We use $\theta = \pi/5$, $\phi = \chi = 0$, and $A_{\mu_c}^{sc} = 0.059\,\mu$eV.
}
  \label{fig:optimization_longchain}
\end{figure}

We explicitly demonstrate this scaling in Figure~\ref{fig:optimization_longchain}, comparing the strongly hybridized reference configuration of Fig.~\ref{fig:qubit_noise_optimization} (rightmost column) against an optimized high-field chain regime for even lengths up to $N = 14$, all evaluated conservatively at the same fixed low-detuning plateau point ($\varepsilon_c = 7.0\,\mu$eV). To assess the general scaling trends against run-to-run variability in the Majorana sweet-spot optimization algorithm, each data point reports the median and 16th--84th percentile dispersion over an ensemble of $M = 100$ independent CMA-ES realizations. 
In the reference regime (dashed lines, triangles; $f_q \approx 90$~MHz), as the intra-chain hybrids remain far from resonance, coherence improves smoothly from $N = 2$ ($Q \approx 4$) through $N = 6$ ($Q \approx 50$) to a flat, inner-dot-limited plateau at $T_\varphi \approx 0.65\,\mu$s and $Q \approx 55$ for $N \ge 10$, see Fig.~\ref{fig:optimization_longchain}~(a, b). 

To overcome this inner-dot bottleneck without altering device fabrication ($\Gamma_s = 0.2$~meV, $\Gamma_c = 0.3$~meV), we double the global magnetic field and increase the intra-chain tunneling, pushing the intra-chain hybrids to the threshold of their ABS parity crossing ($V_{z,s} = \Gamma_s$, with $\varepsilon_{A,s} \approx 3.4\text{--}6.5$~GHz at the sweet spot). Thus, we are able to trade part of the large excess hybrid-noise margin ($A_{\mu_s} \ll A_\mu$) for a larger excitation gap and tighter Majorana localization at the boundary QDs, which suppresses the inner-dot gate susceptibility $\partial_{\mu_{\mathrm{in}}}\Omega_q$.
At fixed $\Gamma_c$, however, doubling the field reduces $\Gamma_c/V_{z,c}$ from $3.0$ to $1.5$ and shifts the coupler sweet-spot off $\varepsilon_c = 7.0\,\mu$eV. Re-centering $\mu_c$---or fabricating a more strongly hybridized coupler ($\Gamma_c \gg \Gamma_s$)---would push performance even higher.

Adjusting the coupler barrier $t_c$ then trades coherence time for speed: reducing $t_c = 5\,\mu$eV (Optimized-$T_\varphi$, dash-dotted lines, squares; $f_q \approx 30$~MHz) boosts low-detuning coherence times by nearly an order of magnitude over the reference plateau, already exceeding $T_\varphi \approx 5\,\mu$s at $N = 6$ and reaching $T_\varphi \approx 6\,\mu$s ($Q \approx 200$) at $N = 12$, see Fig.~\ref{fig:optimization_longchain}~(a, b). Conversely, keeping the same coupler barrier as the reference ($t_c = 10\,\mu$eV; Optimized-$f_q$, solid lines, circles) simultaneously raises qubit speed ($f_q \approx 120$~MHz) and doubles the dephasing time ($T_\varphi \approx 1.5\,\mu$s), achieving the same boost in quality factor ($Q \approx 180$ already at $N = 6$, rising to $Q \approx 200$ at $N = 12$).

For the minimal chain ($N = 2$), longitudinal parity-splitting-noise (dominated by second-order cross terms) remains significant at small $t_c$; since this contribution scales inversely with the coupling ($\Gamma_\varphi \propto t_c^{-2}$), it favors larger tunneling amplitudes and yields a higher quality factor in Optimized-$f_q$ ($t_c = 10\,\mu\mathrm{eV}$) than in Optimized-$T_\varphi$ ($t_c = 5\,\mu\mathrm{eV}$), see Fig.~\ref{fig:optimization_longchain}~(b).
As the chain length grows to $N \ge 6$, inner-dot fluctuations are suppressed so effectively that the limiting channel crosses over back to the central coupler at the fixed evaluation point $\varepsilon_c = 7.0\,\mu$eV ($T_\varphi[\mu_{in}] > T_\varphi[\mu_c]$), while collective intra-chain hybrid dephasing time ($T_\varphi[\mu_s]$) remains nearly an order of magnitude larger.

Finally, across all $M = 100$ independent realizations, every run remains in the off-resonant $\Lambda_s > 0$ branch ($|\varepsilon_{A,s}| \ge 2.4$~GHz), and the 16th--84th percentile dispersion collapses below the symbol size for both the short- ($N = 2, 4$) and long-chains ($N \ge 8$). Noticeable dispersion concentrates exclusively at the transitional length $N = 6$ ($Q_{\mathrm{med}} \approx 180$, with the 16th percentile extending down to $Q \approx 20$ and best realizations reaching $Q \approx 190-200$), reflecting the coexistence of competing sweet-spot branches with markedly different inner-dot susceptibilities. 

Consistently accessing such high-$Q$ ($Q\gtrsim 100$) regimes in extended arrays requires moving beyond isolated-chain static tuning toward noise-aware multiobjective optimization of the coupled junction, combining full dressed inner-dot compensation with site-resolved gate tuning to keep the intra-chain hybrids well detuned from resonance. Navigating this high-dimensional parameter space in realistic devices makes automated, machine-learning-assisted tuning protocols particularly promising~\cite{Zwolak2023, Koch2023, vanDriel2026}.

\section{Conclusions \& Outlook}

In this work, we have presented a comprehensive study of the coherent dynamics and $1/f$ charge-noise dephasing of Majorana parity qubits built from quantum-dot-based Kitaev chains. Unlike phenomenological spinless models, our framework explicitly retains the microscopic degrees of freedom of both the intra-chain superconducting segments and the central coupler. This yields analytical effective Josephson potentials and qubit transition frequencies directly in terms of experimental gate voltages and magnetic fluxes, capturing how local boundary renormalizations and correlated fluctuations govern qubit dephasing.

We first compared the low-energy spectrum and noise susceptibility across different junction schemes, showing that replacing a normal quantum-dot coupler with a proximitized hybrid segment qualitatively alters the qubit response. Because a hybrid coupler mediates both elastic cotunneling and crossed Andreev reflection controlled by two independent superconducting phases, their interference enables in situ spectral control, on-demand decoupling of the chains, and continuous contours of first-order charge-noise sweet-spots across phase space.

Analyzing $1/f$ charge noise as a function of coupler detuning uncovers a hierarchy of asymptotic dephasing regimes, including an intermediate polarization-noise regime where electrostatic fluctuations modulate the Majorana localization at the inner-dots. We demonstrated that compensating these local shifts on the inner-dots is essential to restore the sweet-spot condition and isolate the coupler as the primary dephasing bottleneck. Within this near-resonance high-frequency regime, a hybrid coupler substantially improves qubit performance:
Andreev bound state hybridization flattens the spectral dispersion near resonance, while electrostatic screening from the superconductor lowers the gate lever arm. Together, these effects shift the optimal operating point to smaller detunings, enabling faster operations with high quality factors before reaching the intrinsic chain limit.

To evaluate scaling beyond minimal setups, we combined an exact Bogoliubov--de Gennes mapping with statistical ensembles of $M = 100$ independent CMA-ES optimization runs to evaluate longer arrays up to $N = 14$ sites. While longer chains exponentially suppress splitting-noise, removing coupler dephasing reveals an intrinsic ceiling set by inner-dot localization fluctuations. We showed that jointly tuning the chain parameters and coupler transparency leaves substantial room for optimization---enabling quality factors well above $Q > 10^2$ while flexibly trading coherence time against operation speed. Consistently reaching these regimes in extended arrays motivates moving beyond static isolated-chain tuning toward noise-aware, multiobjective---or machine-learning-assisted---optimization.

Finally, our results point to several directions for future work. While we have focused on electrostatic charge noise in the local chemical potentials, a complete noise characterization should also incorporate tunnel-barrier fluctuations and $1/f$ flux noise threading the superconducting loops---particularly relevant in longer chains with multiple loops or at phase-tuned sweet-spots in hybrid couplers---as well as incoherent parity-switching events induced by quasiparticle poisoning to establish the fault-tolerance limits of these architectures. A second natural step is extending our microscopic framework to time-dependent pulsed protocols, such as Ramsey interferometry. Although decoupling the chains during free evolution isolates the exponential suppression of the parity splitting $\mathcal{E}$ with $N$~\cite{Theory2610}, realistic implementations must still contend with coupler-induced inner-dot renormalizations during fast strong-coupling pulses and with collective intra-chain hybrid fluctuations in extended arrays. Here, the interferometric decoupling points of the hybrid coupler ($\Omega_q^{(0)}(\phi, \chi) = 0$) offer an attractive route to switch off the inter-chain interaction on demand without large gate detunings, while implementing Hahn-echo protocols could further mitigate the slow $1/f$ charge fluctuations. In addition, the analytical Josephson potentials derived in this work can be directly embedded into circuit-QED architectures such as the ``Kitmon'' (Kitaev-transmon) qubit~\cite{Pino-Kitmon24}. Ultimately, our findings demonstrate that retaining microscopic degrees of freedom is essential to identify optimal operating windows and guide ongoing experimental efforts toward robust Majorana parity qubits.

\acknowledgments

We thank Michael Wimmer, Francesco Zatelli, Antonio Lombardi, and Sebastian Miles, for their critical reading of the manuscript and insightful comments.
Work supported by the Horizon Europe Framework Program of the European Commission through the European Innovation Council Pathfinder Grant No. 101115315 (QuKiT), the Spanish Comunidad de Madrid (CM) ``Talento Program'' (Project No. 2022-T1/IND-24070), the Spanish Ministry of Science, Innovation, and Universities, Agencia Estatal de Investigación (AEI) through Grants CEX2024-001445-S (Severo Ochoa Centres of Excellence program), PID2024-161156NB-I00, PID2025-169814NB-I00 and PRE2022-103741.
Support from the CSIC Interdisciplinary Thematic Platform (PTI+) on Quantum Technologies (PTI-QTEP+) is also acknowledged.

\begingroup
\appendix

\section{Low-energy projection}\label{app:low_energy_projection}

To gain analytical insight into the topological qubit dynamics, we decompose the total 16-dimensional Fock space of an isolated $N=2$ mesoscopic chain into two decoupled 8-dimensional fermion-parity sectors.  In the Zeeman-dominated topological regime ($|\epsilon_\up| \gg |\epsilon_\dw|$), single-particle spin-up excitations and local double occupancies lie at comparable high energies ($\epsilon_\up+\epsilon_\dw\sim \epsilon_\up$), so neither can be eliminated independently. We therefore perform a Schrieffer-Wolff (SW) projection that maps each parity block onto a minimal $2\times2$ low-energy subspace, integrating out high-energy spin-up states and double occupancies simultaneously.

For our microscopic parameter convention, the low-energy subspace retains only spin-down occupations: the even-parity sector is spanned by the bare uncoupled vacuum and the non-local $p$-wave Cooper pair state ${\cal B}^{SW}_e = \{\ket{0,0},\ket{\dw,\dw}\}$, while the odd-parity sector is spanned by the lowest single-quasiparticle states, ${\cal B}^{SW}_o = \{\ket{\dw,0},\ket{0,\dw}\}$. 
We partition the Hamiltonian as $H = H_0 + \lambda V$, where $H_0$ contains the diagonal unperturbed contributions, $V$ collects the effective off-diagonal couplings between the low- and high-energy subspaces, and the auxiliary parameter $\lambda$ tracks the perturbative order. Retaining virtual transitions up to $\mathcal{O}(\lambda^2)$ yields the effective $2\times2$ Hamiltonians:

\begin{widetext}

\begin{subequations}
\begin{gather}
\mathcal{H}^{(2)}_{\mathrm{even}} =
\begin{pmatrix}
-\dfrac{\Delta_p^2}{2\epsilon_{\up}} - \dfrac{2(\Delta_s^2 + \Delta_x^2)}{\epsilon_{\dw} + \epsilon_{\up}} \qquad \quad & 
\Delta_p - \dfrac{2\epsilon_{\up}(\alpha\Delta_s - \Delta_x V_y)}{(\epsilon_{\dw}-\epsilon_{\up})(\epsilon_{\dw}+\epsilon_{\up})} \\[4mm]
\Delta_p - \dfrac{2\epsilon_{\up}(\alpha\Delta_s - \Delta_x V_y)}{(\epsilon_{\dw}-\epsilon_{\up})(\epsilon_{\dw}+\epsilon_{\up})} \qquad \quad & 
2\epsilon_{\dw} + \dfrac{\Delta_p^2(\epsilon_{\up}-\epsilon_{\dw}) + 4\epsilon_{\up}(\alpha^2+V_y^2)}{2\epsilon_{\up}(\epsilon_{\dw}-\epsilon_{\up})}
\end{pmatrix} \, , \\
\nonumber \\
\mathcal{H}^{(2)}_{\mathrm{odd}} =
\begin{pmatrix}
\epsilon_{\dw} - \dfrac{\Delta_p^2}{2\epsilon_{\up}} - \dfrac{\Delta_s^2+\Delta_x^2}{\epsilon_{\dw}+\epsilon_{\up}} + \dfrac{\alpha^2+V_y^2}{\epsilon_{\dw}-\epsilon_{\up}}  & 
t_{\dw} + \dfrac{2\Delta_s\Delta_x}{\epsilon_{\dw}+\epsilon_{\up}} + \dfrac{2\alpha V_y}{\epsilon_{\dw}-\epsilon_{\up}} \\[4mm]
t_{\dw} + \dfrac{2\Delta_s\Delta_x}{\epsilon_{\dw}+\epsilon_{\up}} + \dfrac{2\alpha V_y}{\epsilon_{\dw}-\epsilon_{\up}}  & 
\epsilon_{\dw} - \dfrac{\Delta_p^2}{2\epsilon_{\up}} - \dfrac{\Delta_s^2+\Delta_x^2}{\epsilon_{\dw}+\epsilon_{\up}} + \dfrac{\alpha^2+V_y^2}{\epsilon_{\dw}-\epsilon_{\up}}
\end{pmatrix}.
\end{gather}
\end{subequations}

Diagonalizing these $2\times 2$ effective Hamiltonians yields the approximate parity energies in Eq.~\eqref{eq:chain_energies}, with leading-order spin-down eigenstates $(u_e, \, v_e)^T \propto (\epsilon_\dw + \sqrt{\epsilon_\dw^2 + \Delta_p^2},\, -\Delta_p)^T$ [reducing to $(1, -\Delta_p/(2\epsilon_{\dw}))^T$ in the perturbative regime $\epsilon_\dw \gg \Delta_p$ and $(1, -1)^T$ at the sweet-spot $\epsilon_\dw = 0$] and $(u_o, \, v_o)^T \propto (1, 1)^T$, cf. the SM for the breakdown of the different analytical limits.
Mapping the low-energy $2\times2$ eigenstates $(u_\nu, \, v_\nu)^T$ back to the full 8-dimensional parity subspace via the first-order SW transformation yields the dressed eigenstates $\ket{\Psi_{\nu}} \approx \mathcal{T}_\nu \,(u_\nu, \, v_\nu)^T$. In the ordered even- and odd-parity bases,
\begin{subequations}
\bea
{\cal B}_e &=& \{\ket{0,0},\, \ket{\dw,\dw},\, \ket{\up\dw,0},\, \ket{0,\up\dw},\, \ket{\dw,\up},\, \ket{\up,\dw},\, \ket{\up,\up},\, \ket{\up\dw,\up\dw}\} \, , \\
{\cal B}_o &=& \{\ket{\dw,0},\, \ket{0,\dw},\, \ket{\dw,\up\dw},\, \ket{\up\dw,\dw},\, \ket{0,\up},\, \ket{\up,0},\, \ket{\up,\up\dw},\, \ket{\up\dw,\up} \} \, ,
\eea
\end{subequations}
the dressing matrices $\mathcal{T}_{\nu}$ read:

\begin{subequations}
\bea 
\mathcal{T}_{e} &=& \begin{pmatrix}
1 & 0 & \dfrac{-\Delta_s}{\epsilon_{\dw}+\epsilon_{\up}} & \dfrac{-\Delta_s}{\epsilon_{\dw}+\epsilon_{\up}} & \dfrac{\Delta_x}{\epsilon_{\dw}+\epsilon_{\up}} & \dfrac{-\Delta_x}{\epsilon_{\dw}+\epsilon_{\up}} & \dfrac{-\Delta_p}{2\epsilon_{\up}} & 0 \\[4mm]
0 & 1 & \dfrac{-\alpha}{\epsilon_{\dw}-\epsilon_{\up}} & \dfrac{-\alpha}{\epsilon_{\dw}-\epsilon_{\up}} & \dfrac{-V_y}{\epsilon_{\dw}-\epsilon_{\up}} & \dfrac{V_y}{\epsilon_{\dw}-\epsilon_{\up}} & 0 & \dfrac{\Delta_p}{2\epsilon_{\up}}
\end{pmatrix}^T, \\
\mathcal{T}_{o} &=& \begin{pmatrix}
1 & 0 & \dfrac{-\Delta_s}{\epsilon_{\dw}+\epsilon_{\up}} & \dfrac{\Delta_x}{\epsilon_{\dw}+\epsilon_{\up}} & \dfrac{-\alpha}{\epsilon_{\dw}-\epsilon_{\up}} & \dfrac{V_y}{\epsilon_{\dw}-\epsilon_{\up}} & 0 & \dfrac{\Delta_p}{2\epsilon_{\up}} \\[4mm]
0 & 1 & \dfrac{\Delta_x}{\epsilon_{\dw}+\epsilon_{\up}} & \dfrac{-\Delta_s}{\epsilon_{\dw}+\epsilon_{\up}} & \dfrac{-V_y}{\epsilon_{\dw}-\epsilon_{\up}} & \dfrac{\alpha}{\epsilon_{\dw}-\epsilon_{\up}} & \dfrac{-\Delta_p}{2\epsilon_{\up}} & 0
\end{pmatrix}^T.
\eea
\end{subequations}
\end{widetext}
Reconstructing the dressed eigenstates $\ket{\Psi_{e/o}}$ through $\mathcal{T}_{e/o}$ enables the direct evaluation of the Josephson potentials in Sec.~\ref{sec:qubit}.

\section{Effective Josephson potentials}\label{app:effective-josephson-pot}

The leading-order microscopic couplings $\mathcal{V}_{e,o}$ of Sec.~\ref{sec:qubit.direct-coupling} can be benchmarked against a junction between idealized two-site Kitaev chains. While the even-sector Josephson potential of such a junction was derived in closed form for a mirror-symmetric configuration in Ref.~\cite{Pino-Kitmon24}, here we include the odd-sector counterpart within the same projection, providing a unified description of both sectors. Each chain $\alpha=L,R$ is described by the toy model for a given site $i$ following
\be
H_\alpha^K = \sum_{i=1,2}\mu_{\alpha i} \, \hat{n}_{\alpha i} + t \, c_{\alpha 1}^\dagger c_{\alpha 2} + \Delta \, c_{\alpha 1}^\dagger c_{\alpha 2}^\dagger + \mathrm{H.c.} \, ,
\ee
where $t$ and $\Delta$ are the phenomenological elastic cotunneling (ECT) and crossed Andreev reflection (CAR) amplitudes, distinct from the microscopic parameters of Sec.~\ref{sec:model}.
Note that $H_\alpha^K$ matches the low-energy spin-down sector of Eqs.~\eqref{eq:chain_hamiltonian_0} and \eqref{eq:chain_hamiltonian_t}, with $\{\mu_{\alpha i},t,\Delta\}$ playing the role of $\{\epsilon_{i,\dw},t_\dw,\Delta_p\}$. To match the  sign criteria of the microscopic model at the Majorana sweet-spot --- where $\mu_s = \bar{\mu}_s^+$ in Eq.~\eqref{eq:sweet_spot_mu}, yielding $t_\dw = -\Delta_p$  --- we assume $\Delta > 0$ and $t < 0$.

The chains are coupled through their inner-dots by the spinless counterpart of the direct coupling $H_T^c(\phi)$ in Eq.~\eqref{eq:Hamiltonian_direct_soupling}. Assuming a mirror-symmetric configuration, $\mu_{L1}=\mu_{R2}\equiv\mu_E$ (outer-dots) and $\mu_{L2}=\mu_{R1}\equiv\mu_I$ (inner-dots), we follow Ref.~\cite{Pino-Kitmon24}, and introduce the average chemical potential $\mu=(\mu_E+\mu_I)/2$ and the detuning $\delta=(\mu_E-\mu_I)/2$.

In each isolated chain, the even sector forms a two-level system $\{\ket{00},\ket{11}\}$ coupled by $\Delta$ and split by $2\mu$, and the odd sector is spanned by $\{\ket{10},\ket{01}\}$ coupled by $t$ and split by $2\delta$. Their ground-state energies, $\epsilon_e^-=\mu-\sqrt{\Delta^2+\mu^2}$ and $\epsilon_o^-=\mu-\sqrt{t^2+\delta^2}$, are identical in both chains, since mirror symmetry only reverses the sign of $\delta$. Consequently, the unperturbed parity splitting is $\mathcal{E} = \sqrt{\Delta^2+\mu^2}-\sqrt{t^2+\delta^2}$.

Projecting $H_T^c$ onto the four lowest joint states, $\{\ket{ee},\ket{oo}\}$ and $\{\ket{eo},\ket{oe}\}$, the Josephson potentials take the form of Sec.~\ref{sec:qubit.direct-coupling},
\be \label{eq:app_VJJ_kitaev}
V_\mathrm{even}^{JJ} = \begin{pmatrix}
    -\mathcal{E} & \mathcal{V}_e^K \\
    [\mathcal{V}_e^K]^* & \mathcal{E}
\end{pmatrix}, \quad
V_\mathrm{odd}^{JJ} = \begin{pmatrix}
    0 & \mathcal{V}_o^K \\
    [\mathcal{V}_o^K]^* & 0
\end{pmatrix},
\ee
where $\mathcal{V}_e^K=\bra{ee}H_T^c\ket{oo}$, $\mathcal{V}_o^K=\bra{eo}H_T^c\ket{oe}$ are described by the compact analytical form
\begin{subequations}\label{eq:app_wq-Ve-Vo_kitaev}
\bea
&\mathcal{V}_e^K(\phi)& = \frac{t_c}{2}\frac{t\Delta}{\sqrt{(\Delta^2+\mu^2)(t^2+\delta^2)}}\cos\frac{\phi}{2} \, , \label{eq:app_Ve_kitaev}
\\
&\mathcal{V}_o^K(\phi)& = \frac{t_c}{2}\left[ 1+\frac{\mu\delta}{\sqrt{(\Delta^2+\mu^2)(t^2+\delta^2)}} \right]\cos\frac{\phi}{2} \nonumber
\\
& & -i\,\frac{t_c}{2}\left[ \frac{\mu}{\sqrt{\Delta^2+\mu^2}} + \frac{\delta}{\sqrt{t^2+\delta^2}} \right]\sin\frac{\phi}{2} \, . \qquad \label{eq:app_Vo_kitaev}
\eea
\end{subequations}
Whereas the uncoupled odd sector remains strictly degenerate ($\mathcal{E}_{\mathrm{odd}} = 0$) for all parameter values, the even sector exhibits a finite diagonal splitting $\mathcal{E}$ that vanishes only along the degeneracy manifold $t^2 - \Delta^2 = \mu_E \mu_I$, which contains the Majorana sweet-spot for $|t| = \Delta$ and $\mu_E = \mu_I = 0$.

Note that, unlike the purely real even-sector coupling in Eq.~\eqref{eq:app_Ve_kitaev}, the odd-sector Josephson potential in Eq.~\eqref{eq:app_Vo_kitaev} acquires an imaginary $\sin(\phi/2)$ component away from the sweet-spot. Consequently, $\mathcal{V}_o(\phi)$ remains finite at $\phi = \pi$ due to the unequal electron and hole amplitudes on the inner-dots.

These expressions simplify considerably for uniform detuning, $\mu_E=\mu_I=\mu$ ($\delta=0$), where the ECT amplitude drops out of both Josephson potentials and enters only through the parity splitting $\mathcal{E}$:
\begin{subequations}\label{eq:app_Ve-Vo_kitaev}
\bea
\mathcal{V}_e^K(\phi) &=& -\frac{t_c}{2}\frac{\Delta}{\sqrt{\Delta^2+\mu^2}}\cos\frac{\phi}{2} \, ,
\\
\mathcal{V}_o^K(\phi) &=& \frac{t_c}{2}\cos\frac{\phi}{2} - i\,\frac{t_c}{2}\sqrt{1-\frac{\Delta^2}{\Delta^2+\mu^2}} \, \sin\frac{\phi}{2} \, , \qquad
\eea
\end{subequations}
where we assumed $\mu > 0$ (for $\mu < 0$, the imaginary part of $\mathcal{V}_o^K$ changes sign). Within the four-state low-energy subspace --- valid for $t_c \ll 2\Delta$ --- both potentials are exact and governed by the single factor $\Delta/\sqrt{\Delta^2+\mu^2}$.

Under the mapping $\{\mu,t,\Delta\}\to\{\epsilon_\dw,t_\dw,\Delta_p\}$, Eqs.~\eqref{eq:app_Ve-Vo_kitaev} coincide identically with the leading-order microscopic potentials in Eqs.~\eqref{eq:josephson_pot_even} and~\eqref{eq:josephson_pot_odd}, smoothly connecting the off-resonant regime ($\epsilon_\dw \gg \Delta_p$) to the Majorana sweet-spot ($\epsilon_\dw = 0$), where $\Delta_p/\sqrt{\epsilon_\dw^2+\Delta_p^2} \to 1$. 

\section{Majorana Polarization}\label{app:MP}

Building on the isolated-chain analysis in Sec.~\ref{sec:discussion.MajoranaQuality}, this appendix derives the microscopic Majorana polarization in Eq.~\eqref{eq:MP_microscopic} and establishes its direct link to the Josephson potentials. We then extend this framework to the full coupled junction to isolate the effects of inter-chain tunneling and coupler-induced boundary renormalizations. Full derivations and the spinless Kitaev-chain limit are provided in the SM.

\subsection{Isolated chains}

In the spinless Kitaev model of App.~\ref{app:effective-josephson-pot}, where the low-energy description is exact, Eq.~\eqref{eq:MP_definition} for an isolated chain with $\mu = (\mu_1+\mu_2)/2$ and $\delta = (\mu_1-\mu_2)/2$ gives
\be
\mathcal{P}_{1,2}^K = -\frac{t\Delta}{\mu\delta\mp\sqrt{(t^2+\delta^2)(\Delta^2+\mu^2)}} \, ,
\ee
matching the magnitudes of Ref.~\cite{Pino-Kitmon24}. For uniform detuning ($\delta = 0$) and $t < 0$, $\mathcal{P}_{1,2}^K = \mp\Delta/\sqrt{\Delta^2+\mu^2}$, reaching $|\mathcal{P}^K| = 1$ at the sweet-spot. Labeling $\mathcal{P}_E \equiv \mathcal{P}_{L1} = -\mathcal{P}_{R2}$ and $\mathcal{P}_I \equiv \mathcal{P}_{L2} = -\mathcal{P}_{R1}$~\cite{Pino-Kitmon24}, Eqs.~\eqref{eq:app_wq-Ve-Vo_kitaev} satisfy, for arbitrary detunings,
\begin{subequations}
\bea
\mathcal{V}_e^K(0) &=& -\mathcal{V}_o^K(0)\,\mathcal{P}^K_I \, , \\
|\mathcal{V}^K_o(\pi)|&=& |\mathcal{V}_o^K(0)|\sqrt{1-[\mathcal{P}_I^K]^2} \, .
\eea
\end{subequations}

In the microscopic model, evaluating Eq.~\eqref{eq:MP_definition} with the bare low-energy amplitudes $(u_\nu, v_\nu)$ of App.~\ref{app:low_energy_projection} gives $\mathcal{P}_{1,2}^{(0)} = \pm 2u_e v_e / (u_e^2 + v_e^2) = \mp \Delta_p/\sqrt{\Delta_p^2+\epsilon_\dw^2}$ for arbitrary detuning $\epsilon_\dw$, matching $\mathcal{P}_{1,2}^K$ identically under $\{\mu, \Delta\} \to \{\epsilon_\dw, \Delta_p\}$. In the off-resonant regime ($\epsilon_\dw \gg \Delta_p$), this reduces to $\mp\Delta_p/\epsilon_\dw$, while virtual spin-up SW dressing generates the second term of Eq.~\eqref{eq:MP_microscopic} (cf. the SM).

Consequently, the leading-order microscopic potentials in Eqs.~\eqref{eq:josephson_pot_even} and~\eqref{eq:josephson_pot_odd} obey the exact Kitaev relations $\mathcal{V}_e(0) = -\mathcal{V}_o(0)\,\mathcal{P}_I^{(0)}$ and $|\mathcal{V}_o(\pi)| = |\mathcal{V}_o(0)|\sqrt{1 - [\mathcal{P}_I^{(0)}]^2}$ across all detunings (with $\mathcal{P}_I^{(0)} = \Delta_p/\sqrt{\Delta_p^2 + \epsilon_\dw^2}$). Hence, as noted in Sec.~\ref{sec:discussion.MajoranaQuality}, the inner MP governs both the even-to-odd ratio of the $4\pi$-periodic Josephson potential amplitudes and the anomalous $\sin(\phi/2)$ component of $\mathcal{V}_o$, while high-energy spin-up fluctuations introduce higher-order corrections detailed in the SM.

\subsection{Junction polarization}

When the chains are coupled ($t_c \neq 0$), individual chain parities are no longer conserved, and the MP can no longer be evaluated from isolated-chain parity states. Instead, one must work with the joint-parity eigenstates of the full junction---namely, $\ket{E_\pm}$ of $V_\mathrm{even}^{JJ}$ and $\ket{O_\pm}$ of $V_\mathrm{odd}^{JJ}$ in Eq.~\eqref{eq:app_VJJ_kitaev}, where $+$ ($-$) denotes the upper (lower) branch. 

Because each joint-parity sector contains two low-energy states, evaluating Eq.~\eqref{eq:MP_definition} between opposite-parity sectors defines four distinct transitions $(\ket{O_s},\ket{E_{s'}})$, each of which defines the junction MP ($\mathcal{P}_{j,i}^J$) of dot $i=\{E,I\}$ in chain $j=\{L,R\}$. These four transitions separate into two classes corresponding to the single-particle BdG energies of Sec.~\ref{sec:discussion}: (i) same-branch transitions, $(O_-, E_-)$ and $(O_+, E_+)$, with energy $E_0 = |\Omega_q/2 - |\mathcal{V}_o||$, which at the sweet-spot reside exclusively on the outer-dots and describe the decoupled outer MZMs; and (ii) crossed transitions, $(O_+, E_-)$ and $(O_-, E_+)$, with energy $E_1 = \Omega_q/2 + |\mathcal{V}_o|$, which reside solely on the inner-dots and describe the inner Majoranas hybridized across the junction.

A local Majorana operator $c_{j,i}\pm c_{j,i}^\dagger$ connects these joint states through two paths --- {\it e.g.}, $\ket{ee} \to \ket{oe}$ and $\ket{oo} \to \ket{eo}$ for $j = L$ --- each weighted by the isolated-chain elements $w_{j,i}$ and $z_{j,i}$. Since $c+c^\dagger$ is Hermitian whereas $c-c^\dagger$ is anti-Hermitian, the two paths interfere constructively in one Majorana channel and destructively in the other. Within the four-state manifold, this gives
\be  \label{eq:app_PJ}
\mathcal{P}_{j,i}^{J,\pm} = \frac{\mathcal{P}_{j,i}+\kappa_j^\pm}{1+\kappa_j^\pm \, \mathcal{P}_{j,i}} \, .
\ee 
Here, the upper (lower) sign corresponds to same-branch (crossed) transitions, the isolated-chain MP satisfies $\mathcal{P}_{L,i}=-\mathcal{P}_{R,i}=\mathcal{P}_i$, and
\begin{subequations}
\bea
\kappa_L^\pm &=& \pm \sin2\beta\cos(\xi_e+\xi_o)\, , \label{eq:app_kappaL}
\\
\kappa_R^\pm &=& \mp \sin2\beta\cos(\xi_e-\xi_o)\, , \label{eq:app_kappaR}
\eea
\end{subequations}
with $\xi_{e,o}=\arg\mathcal{V}_{e,o}$ and $\sin2\beta=2|\mathcal{V}_e|/\Omega_q$, cf. the SM for a detailed derivation.

Notably, Eq.~\eqref{eq:app_PJ}  has the structure of a hyperbolic (relativistic) velocity-addition law, where $\arctanh\mathcal{P}_{j,i}^{J,\pm} = \arctanh\mathcal{P}_{j,i} \pm \arctanh\kappa_j^+$. Hence, the isolated-chain MP lies exactly at the midpoint of the two junction branches, 
\be 
\arctanh\mathcal{P}_{j,i}=\frac{1}{2}(\arctanh\mathcal{P}_{j,i}^{J,+}+\arctanh\mathcal{P}_{j,i}^{J,-}) \, ,
\ee 
and both branches reduce to $\mathcal{P}_{j,i}$ whenever $\kappa_j^\pm=0$, in particular whenever $\mathcal{V}_e=0$, such as for direct coupling at $\phi=\pi$.

\subsection{Effect of the coupling and coupler-induced renormalizations}

This hyperbolic structure has a direct physical consequence for the stability of the Majorana modes under inter-chain coupling. Because coherent tunneling $H_T^c(\phi)$ within the four-state manifold leaves the underlying single-chain states intact, $\mathcal{P}_{j,i}=\pm1$ are fixed points of Eq.~\eqref{eq:app_PJ}: a dot hosting a perfectly localized Majorana retains $\mathcal{P}_{j,i}^{J,\pm}=\pm1$ in every transition with nonvanishing weight on that dot, and for arbitrary coupling strength. Even for partially overlapping modes ($|\mathcal{P}_{j,i}|<1$), $H_T^c(\phi)$ merely splits the two junction branches symmetrically around $\mathcal{P}_{j,i}$ (by $\pm\arctanh\kappa_j^+$), without degrading the intrinsic chain polarization\footnote{Conversely, observing $\mathcal{P}^J\simeq\pm1$ does not by itself certify localized Majoranas: {\it e.g.}, for $\mathcal{E}=0$ and $\phi=0$, one has $|\kappa|=1$ and thus $\mathcal{P}_{j,i}^J=\pm1$ regardless of $\mathcal{P}_{j,i}$.}. Therefore, the direct coupling does not degrade well-localized Majoranas. 

Because higher-energy states outside the four-state manifold only correct $\mathcal{P}_{j,i}^{J,\pm}$ at first order in the coupling-to-gap ratio, this explains why the MP degradation near coupler resonance ($\Lambda_c \to 0$) in Sec.~\ref{sec:discussion.MajoranaQuality} stems from the local inner-dot shift $\delta\epsilon_\dw^c$ rather than from the inter-chain tunneling $H_T^c$.
Unlike $H_T^c(\phi)$ (which enters Eq.~\eqref{eq:app_PJ} solely through $\kappa_j^\pm$), the local renormalization $H_0^c$ in Eq.~\eqref{eq:H_cJ_renorm_0} acts directly within each chain and modifies the isolated-chain MP ($\mathcal{P}_{j,i}$). In the Kitaev benchmark, $\delta\epsilon_\dw^c$ shifts the average dot level to $\varepsilon_\dw = \epsilon_\dw + \delta\epsilon_\dw^c/2$ and induces an inner-outer asymmetry $\delta = -\delta\epsilon_\dw^c/2$. At $|t_\dw| = \Delta_p$, the global MP of Sec.~\ref{sec:discussion.MajoranaQuality} takes the closed form
\be\label{eq:app_MP_global}
    \mathcal{P}^K = |\mathcal{P}^K_E\mathcal{P}^K_I| = \frac{\Delta_p^2}{\Delta_p^2 + \varepsilon_\dw^2 + (\delta\epsilon_\dw^c/2)^2}.
\ee

First, whenever $|\delta\epsilon_\dw^c| \ll 2\sqrt{\Delta_p^2 + \varepsilon_\dw^2}$ (in particular in the off-resonant regime $\varepsilon_\dw \gg |\delta\epsilon_\dw^c|/2$ or for weak local shifts), Eq.~\eqref{eq:app_MP_global} reduces to $\mathcal{P}^K \simeq [\mathcal{P}^{(0)}]^2$ up to relative corrections of order $(\delta\epsilon_\dw^c)^2 / [4(\Delta_p^2 + \varepsilon_\dw^2)]$, where $\mathcal{P}^{(0)} = \Delta_p / \sqrt{\Delta_p^2+\varepsilon_\dw^2}$ is the renormalized prefactor of Sec.~\ref{sec:discussion.MajoranaQuality}. Thus, the global MP depends on the coupler shift only through the average level $\varepsilon_\dw$. By contrast, the individual polarizations $\mathcal{P}_{E,I}^K$ shift in opposite directions at first order in $\delta\epsilon_\dw^c / (2\Delta_p)$, so the symmetric approximation $\mathcal{P}_{E,I}^K \simeq \mp\mathcal{P}^{(0)}$ of Sec.~\ref{sec:discussion.MajoranaQuality} holds only for $|\delta\epsilon_\dw^c| \ll 2\Delta_p$.

Second, at the isolated Majorana sweet-spot ($\epsilon_\dw = 0$), the inner-dot polarization remains pinned at $\mathcal{P}^K_I = 1$ while the outer-dot polarization $\mathcal{P}^K_E$ drops:  the inner Majorana leaks toward the outer-dot, and the couplings  --- while still degenerate and $4\pi$-periodic ---  are suppressed by the factor $[1+(\delta\epsilon_\dw^c/2\Delta_p)^2]^{-1}$, consistent with the sublinear flattening of the qubit frequency of Fig.~\ref{fig:qubit_compensated}~(a). This analytical picture explains why the electrostatic compensation of the inner-dot gates restores both the MP and the bare qubit frequency. In the full explicit-hybrid numerical calculations of Fig.~\ref{fig:qubit_compensated}, we avoid the divergences associated with statically integrating out the coupler near resonance by retaining the coupler explicitly and constructing the local MP directly from the low-energy subspace of the full coupled junction. This formulation remains smooth and nonsingular across resonance, naturally capturing Majorana leakage into the coupler while recovering the isolated-chain polarization in the off-resonant regime.

% \bibliography{bibliography}

\begin{thebibliography}{59}%
\makeatletter
\providecommand \@ifxundefined [1]{%
 \@ifx{#1\undefined}
}%
\providecommand \@ifnum [1]{%
 \ifnum #1\expandafter \@firstoftwo
 \else \expandafter \@secondoftwo
 \fi
}%
\providecommand \@ifx [1]{%
 \ifx #1\expandafter \@firstoftwo
 \else \expandafter \@secondoftwo
 \fi
}%
\providecommand \natexlab [1]{#1}%
\providecommand \enquote  [1]{``#1''}%
\providecommand \bibnamefont  [1]{#1}%
\providecommand \bibfnamefont [1]{#1}%
\providecommand \citenamefont [1]{#1}%
\providecommand \href@noop [0]{\@secondoftwo}%
\providecommand \href [0]{\begingroup \@sanitize@url \@href}%
\providecommand \@href[1]{\@@startlink{#1}\@@href}%
\providecommand \@@href[1]{\endgroup#1\@@endlink}%
\providecommand \@sanitize@url [0]{\catcode `\\12\catcode `\$12\catcode `\&12\catcode `\#12\catcode `\^12\catcode `\_12\catcode `\%12\relax}%
\providecommand \@@startlink[1]{}%
\providecommand \@@endlink[0]{}%
\providecommand \url  [0]{\begingroup\@sanitize@url \@url }%
\providecommand \@url [1]{\endgroup\@href {#1}{\urlprefix }}%
\providecommand \urlprefix  [0]{URL }%
\providecommand \Eprint [0]{\href }%
\providecommand \doibase [0]{https://doi.org/}%
\providecommand \selectlanguage [0]{\@gobble}%
\providecommand \bibinfo  [0]{\@secondoftwo}%
\providecommand \bibfield  [0]{\@secondoftwo}%
\providecommand \translation [1]{[#1]}%
\providecommand \BibitemOpen [0]{}%
\providecommand \bibitemStop [0]{}%
\providecommand \bibitemNoStop [0]{.\EOS\space}%
\providecommand \EOS [0]{\spacefactor3000\relax}%
\providecommand \BibitemShut  [1]{\csname bibitem#1\endcsname}%
\let\auto@bib@innerbib\@empty
%</preamble>
\bibitem [{\citenamefont {Kitaev}(2001)}]{Kitaev2001}%
  \BibitemOpen
  \bibfield  {author} {\bibinfo {author} {\bibfnamefont {A.~Y.}\ \bibnamefont {Kitaev}},\ }\bibfield  {title} {\bibinfo {title} {Unpaired majorana fermions in quantum wires},\ }\href {https://doi.org/10.1070/1063-7869/44/10S/S29} {\bibfield  {journal} {\bibinfo  {journal} {Physics-Uspekhi}\ }\textbf {\bibinfo {volume} {44}},\ \bibinfo {pages} {131} (\bibinfo {year} {2001})}\BibitemShut {NoStop}%
\bibitem [{\citenamefont {Nayak}\ \emph {et~al.}(2008)\citenamefont {Nayak}, \citenamefont {Simon}, \citenamefont {Stern}, \citenamefont {Freedman},\ and\ \citenamefont {Das~Sarma}}]{Nayak2008}%
  \BibitemOpen
  \bibfield  {author} {\bibinfo {author} {\bibfnamefont {C.}~\bibnamefont {Nayak}}, \bibinfo {author} {\bibfnamefont {S.~H.}\ \bibnamefont {Simon}}, \bibinfo {author} {\bibfnamefont {A.}~\bibnamefont {Stern}}, \bibinfo {author} {\bibfnamefont {M.}~\bibnamefont {Freedman}},\ and\ \bibinfo {author} {\bibfnamefont {S.}~\bibnamefont {Das~Sarma}},\ }\bibfield  {title} {\bibinfo {title} {Non-abelian anyons and topological quantum computation},\ }\href {https://doi.org/10.1103/RevModPhys.80.1083} {\bibfield  {journal} {\bibinfo  {journal} {Rev. Mod. Phys.}\ }\textbf {\bibinfo {volume} {80}},\ \bibinfo {pages} {1083} (\bibinfo {year} {2008})}\BibitemShut {NoStop}%
\bibitem [{\citenamefont {Alicea}(2012)}]{Alicea2012}%
  \BibitemOpen
  \bibfield  {author} {\bibinfo {author} {\bibfnamefont {J.}~\bibnamefont {Alicea}},\ }\bibfield  {title} {\bibinfo {title} {New directions in the pursuit of majorana fermions in solid state systems},\ }\href {https://doi.org/10.1088/0034-4885/75/7/076501} {\bibfield  {journal} {\bibinfo  {journal} {Reports on progress in physics}\ }\textbf {\bibinfo {volume} {75}},\ \bibinfo {pages} {076501} (\bibinfo {year} {2012})}\BibitemShut {NoStop}%
\bibitem [{\citenamefont {Pita-Vidal}\ \emph {et~al.}(2027)\citenamefont {Pita-Vidal}, \citenamefont {{Seoane Souto}}, \citenamefont {Goswami}, \citenamefont {Andersen}, \citenamefont {Katsaros}, \citenamefont {Shabani},\ and\ \citenamefont {Aguado}}]{PITAVIDAL20271}%
  \BibitemOpen
  \bibfield  {author} {\bibinfo {author} {\bibfnamefont {M.}~\bibnamefont {Pita-Vidal}}, \bibinfo {author} {\bibfnamefont {R.}~\bibnamefont {{Seoane Souto}}}, \bibinfo {author} {\bibfnamefont {S.}~\bibnamefont {Goswami}}, \bibinfo {author} {\bibfnamefont {C.~K.}\ \bibnamefont {Andersen}}, \bibinfo {author} {\bibfnamefont {G.}~\bibnamefont {Katsaros}}, \bibinfo {author} {\bibfnamefont {J.}~\bibnamefont {Shabani}},\ and\ \bibinfo {author} {\bibfnamefont {R.}~\bibnamefont {Aguado}},\ }\bibfield  {title} {\bibinfo {title} {Novel qubits in hybrid semiconductor--superconductor nanostructures},\ }\href {https://doi.org/https://doi.org/10.1016/j.physrep.2026.10.002} {\bibfield  {journal} {\bibinfo  {journal} {Physics Reports}\ }\textbf {\bibinfo {volume} {1218}},\ \bibinfo {pages} {1} (\bibinfo {year} {2027})}\BibitemShut {NoStop}%
\bibitem [{\citenamefont {Lutchyn}\ \emph {et~al.}(2010)\citenamefont {Lutchyn}, \citenamefont {Sau},\ and\ \citenamefont {Das~Sarma}}]{Lutchyn2010}%
  \BibitemOpen
  \bibfield  {author} {\bibinfo {author} {\bibfnamefont {R.~M.}\ \bibnamefont {Lutchyn}}, \bibinfo {author} {\bibfnamefont {J.~D.}\ \bibnamefont {Sau}},\ and\ \bibinfo {author} {\bibfnamefont {S.}~\bibnamefont {Das~Sarma}},\ }\bibfield  {title} {\bibinfo {title} {Majorana fermions and a topological phase transition in semiconductor-superconductor heterostructures},\ }\href {https://doi.org/10.1103/PhysRevLett.105.077001} {\bibfield  {journal} {\bibinfo  {journal} {Phys. Rev. Lett.}\ }\textbf {\bibinfo {volume} {105}},\ \bibinfo {pages} {077001} (\bibinfo {year} {2010})}\BibitemShut {NoStop}%
\bibitem [{\citenamefont {Oreg}\ \emph {et~al.}(2010)\citenamefont {Oreg}, \citenamefont {Refael},\ and\ \citenamefont {von Oppen}}]{Oreg2010}%
  \BibitemOpen
  \bibfield  {author} {\bibinfo {author} {\bibfnamefont {Y.}~\bibnamefont {Oreg}}, \bibinfo {author} {\bibfnamefont {G.}~\bibnamefont {Refael}},\ and\ \bibinfo {author} {\bibfnamefont {F.}~\bibnamefont {von Oppen}},\ }\bibfield  {title} {\bibinfo {title} {Helical liquids and majorana bound states in quantum wires},\ }\href {https://doi.org/10.1103/PhysRevLett.105.177002} {\bibfield  {journal} {\bibinfo  {journal} {Phys. Rev. Lett.}\ }\textbf {\bibinfo {volume} {105}},\ \bibinfo {pages} {177002} (\bibinfo {year} {2010})}\BibitemShut {NoStop}%
\bibitem [{\citenamefont {Aguado}(2017)}]{Aguado2017}%
  \BibitemOpen
  \bibfield  {author} {\bibinfo {author} {\bibfnamefont {R.}~\bibnamefont {Aguado}},\ }\bibfield  {title} {\bibinfo {title} {Majorana quasiparticles in condensed matter},\ }\href {https://doi.org/10.1393/ncr/i2017-10141-9} {\bibfield  {journal} {\bibinfo  {journal} {La Rivista del Nuovo Cimento}\ }\textbf {\bibinfo {volume} {40}},\ \bibinfo {pages} {523} (\bibinfo {year} {2017})}\BibitemShut {NoStop}%
\bibitem [{\citenamefont {Quantum}\ \emph {et~al.}(2025)\citenamefont {Quantum}, \citenamefont {Aghaee}, \citenamefont {Alcaraz~Ramirez}, \citenamefont {Alam}, \citenamefont {Ali}, \citenamefont {Andrzejczuk}, \citenamefont {Antipov}, \citenamefont {Astafev}, \citenamefont {Barzegar}, \citenamefont {Bauer} \emph {et~al.}}]{Aghaee2025}%
  \BibitemOpen
  \bibfield  {author} {\bibinfo {author} {\bibfnamefont {M.~A.}\ \bibnamefont {Quantum}}, \bibinfo {author} {\bibfnamefont {M.}~\bibnamefont {Aghaee}}, \bibinfo {author} {\bibfnamefont {A.}~\bibnamefont {Alcaraz~Ramirez}}, \bibinfo {author} {\bibfnamefont {Z.}~\bibnamefont {Alam}}, \bibinfo {author} {\bibfnamefont {R.}~\bibnamefont {Ali}}, \bibinfo {author} {\bibfnamefont {M.}~\bibnamefont {Andrzejczuk}}, \bibinfo {author} {\bibfnamefont {A.}~\bibnamefont {Antipov}}, \bibinfo {author} {\bibfnamefont {M.}~\bibnamefont {Astafev}}, \bibinfo {author} {\bibfnamefont {A.}~\bibnamefont {Barzegar}}, \bibinfo {author} {\bibfnamefont {B.}~\bibnamefont {Bauer}}, \emph {et~al.},\ }\bibfield  {title} {\bibinfo {title} {Interferometric single-shot parity measurement in inas--al hybrid devices},\ }\href {https://doi.org/https://doi.org/10.1038/s41586-024-08445-2} {\bibfield  {journal} {\bibinfo  {journal} {Nature}\ }\textbf {\bibinfo {volume} {638}},\ \bibinfo {pages} {651} (\bibinfo {year} {2025})}\BibitemShut {NoStop}%
\bibitem [{\citenamefont {Aghaee~et al.}(2026)}]{Aghaee2025tetron}%
  \BibitemOpen
  \bibfield  {author} {\bibinfo {author} {\bibfnamefont {M.}~\bibnamefont {Aghaee~et al.}},\ }\bibfield  {title} {\bibinfo {title} {Distinct lifetimes for $x$ and $z$ loop measurements in a majorana tetron device},\ }\href {https://doi.org/10.1103/cx4w-lxx1} {\bibfield  {journal} {\bibinfo  {journal} {Phys. Rev. A}\ } (\bibinfo {year} {2026})}\BibitemShut {NoStop}%
\bibitem [{\citenamefont {Sau}\ and\ \citenamefont {Sarma}(2012)}]{Sau2012}%
  \BibitemOpen
  \bibfield  {author} {\bibinfo {author} {\bibfnamefont {J.~D.}\ \bibnamefont {Sau}}\ and\ \bibinfo {author} {\bibfnamefont {S.~D.}\ \bibnamefont {Sarma}},\ }\bibfield  {title} {\bibinfo {title} {Realizing a robust practical majorana chain in a quantum-dot-superconductor linear array},\ }\href {https://doi.org/10.1038/ncomms1966} {\bibfield  {journal} {\bibinfo  {journal} {Nature communications}\ }\textbf {\bibinfo {volume} {3}},\ \bibinfo {pages} {964} (\bibinfo {year} {2012})}\BibitemShut {NoStop}%
\bibitem [{\citenamefont {Leijnse}\ and\ \citenamefont {Flensberg}(2012)}]{Leijnse2012}%
  \BibitemOpen
  \bibfield  {author} {\bibinfo {author} {\bibfnamefont {M.}~\bibnamefont {Leijnse}}\ and\ \bibinfo {author} {\bibfnamefont {K.}~\bibnamefont {Flensberg}},\ }\bibfield  {title} {\bibinfo {title} {Parity qubits and poor man's majorana bound states in double quantum dots},\ }\href {https://doi.org/10.1103/PhysRevB.86.134528} {\bibfield  {journal} {\bibinfo  {journal} {Phys. Rev. B}\ }\textbf {\bibinfo {volume} {86}},\ \bibinfo {pages} {134528} (\bibinfo {year} {2012})}\BibitemShut {NoStop}%
\bibitem [{\citenamefont {Fulga}\ \emph {et~al.}(2013)\citenamefont {Fulga}, \citenamefont {Haim}, \citenamefont {Akhmerov},\ and\ \citenamefont {Oreg}}]{Fulga2013}%
  \BibitemOpen
  \bibfield  {author} {\bibinfo {author} {\bibfnamefont {I.~C.}\ \bibnamefont {Fulga}}, \bibinfo {author} {\bibfnamefont {A.}~\bibnamefont {Haim}}, \bibinfo {author} {\bibfnamefont {A.~R.}\ \bibnamefont {Akhmerov}},\ and\ \bibinfo {author} {\bibfnamefont {Y.}~\bibnamefont {Oreg}},\ }\bibfield  {title} {\bibinfo {title} {Adaptive tuning of majorana fermions in a quantum dot chain},\ }\href {https://doi.org/10.1088/1367-2630/15/4/045020} {\bibfield  {journal} {\bibinfo  {journal} {New journal of physics}\ }\textbf {\bibinfo {volume} {15}},\ \bibinfo {pages} {045020} (\bibinfo {year} {2013})}\BibitemShut {NoStop}%
\bibitem [{\citenamefont {Aghaee}\ \emph {et~al.}(2023)\citenamefont {Aghaee} \emph {et~al.}}]{Aghaee2023}%
  \BibitemOpen
  \bibfield  {author} {\bibinfo {author} {\bibfnamefont {M.}~\bibnamefont {Aghaee}} \emph {et~al.} (\bibinfo {collaboration} {Microsoft Quantum}),\ }\bibfield  {title} {\bibinfo {title} {Inas-al hybrid devices passing the topological gap protocol},\ }\href {https://doi.org/10.1103/PhysRevB.107.245423} {\bibfield  {journal} {\bibinfo  {journal} {Phys. Rev. B}\ }\textbf {\bibinfo {volume} {107}},\ \bibinfo {pages} {245423} (\bibinfo {year} {2023})}\BibitemShut {NoStop}%
\bibitem [{\citenamefont {Prada}\ \emph {et~al.}(2020)\citenamefont {Prada}, \citenamefont {San-Jose}, \citenamefont {de~Moor}, \citenamefont {Geresdi}, \citenamefont {Lee}, \citenamefont {Klinovaja}, \citenamefont {Loss}, \citenamefont {Nyg{\aa}rd}, \citenamefont {Aguado},\ and\ \citenamefont {Kouwenhoven}}]{Prada2020}%
  \BibitemOpen
  \bibfield  {author} {\bibinfo {author} {\bibfnamefont {E.}~\bibnamefont {Prada}}, \bibinfo {author} {\bibfnamefont {P.}~\bibnamefont {San-Jose}}, \bibinfo {author} {\bibfnamefont {M.~W.}\ \bibnamefont {de~Moor}}, \bibinfo {author} {\bibfnamefont {A.}~\bibnamefont {Geresdi}}, \bibinfo {author} {\bibfnamefont {E.~J.}\ \bibnamefont {Lee}}, \bibinfo {author} {\bibfnamefont {J.}~\bibnamefont {Klinovaja}}, \bibinfo {author} {\bibfnamefont {D.}~\bibnamefont {Loss}}, \bibinfo {author} {\bibfnamefont {J.}~\bibnamefont {Nyg{\aa}rd}}, \bibinfo {author} {\bibfnamefont {R.}~\bibnamefont {Aguado}},\ and\ \bibinfo {author} {\bibfnamefont {L.~P.}\ \bibnamefont {Kouwenhoven}},\ }\bibfield  {title} {\bibinfo {title} {From andreev to majorana bound states in hybrid superconductor--semiconductor nanowires},\ }\href {https://doi.org/10.1038/s42254-020-0228-y} {\bibfield  {journal} {\bibinfo  {journal} {Nature Reviews Physics}\ }\textbf {\bibinfo {volume} {2}},\ \bibinfo {pages} {575} (\bibinfo {year} {2020})}\BibitemShut
  {NoStop}%
\bibitem [{\citenamefont {Liu}\ \emph {et~al.}(2022)\citenamefont {Liu}, \citenamefont {Wang}, \citenamefont {Dvir},\ and\ \citenamefont {Wimmer}}]{Liu2022}%
  \BibitemOpen
  \bibfield  {author} {\bibinfo {author} {\bibfnamefont {C.-X.}\ \bibnamefont {Liu}}, \bibinfo {author} {\bibfnamefont {G.}~\bibnamefont {Wang}}, \bibinfo {author} {\bibfnamefont {T.}~\bibnamefont {Dvir}},\ and\ \bibinfo {author} {\bibfnamefont {M.}~\bibnamefont {Wimmer}},\ }\bibfield  {title} {\bibinfo {title} {Tunable superconducting coupling of quantum dots via andreev bound states in semiconductor-superconductor nanowires},\ }\href {https://doi.org/10.1103/PhysRevLett.129.267701} {\bibfield  {journal} {\bibinfo  {journal} {Phys. Rev. Lett.}\ }\textbf {\bibinfo {volume} {129}},\ \bibinfo {pages} {267701} (\bibinfo {year} {2022})}\BibitemShut {NoStop}%
\bibitem [{\citenamefont {Tsintzis}\ \emph {et~al.}(2022)\citenamefont {Tsintzis}, \citenamefont {Souto},\ and\ \citenamefont {Leijnse}}]{Souto2022}%
  \BibitemOpen
  \bibfield  {author} {\bibinfo {author} {\bibfnamefont {A.}~\bibnamefont {Tsintzis}}, \bibinfo {author} {\bibfnamefont {R.~S.}\ \bibnamefont {Souto}},\ and\ \bibinfo {author} {\bibfnamefont {M.}~\bibnamefont {Leijnse}},\ }\bibfield  {title} {\bibinfo {title} {Creating and detecting poor man's majorana bound states in interacting quantum dots},\ }\href {https://doi.org/10.1103/PhysRevB.106.L201404} {\bibfield  {journal} {\bibinfo  {journal} {Phys. Rev. B}\ }\textbf {\bibinfo {volume} {106}},\ \bibinfo {pages} {L201404} (\bibinfo {year} {2022})}\BibitemShut {NoStop}%
\bibitem [{\citenamefont {Dvir}\ \emph {et~al.}(2023)\citenamefont {Dvir}, \citenamefont {Wang}, \citenamefont {van Loo}, \citenamefont {Liu}, \citenamefont {Mazur}, \citenamefont {Bordin}, \citenamefont {Ten~Haaf}, \citenamefont {Wang}, \citenamefont {van Driel}, \citenamefont {Zatelli} \emph {et~al.}}]{Dvir2023}%
  \BibitemOpen
  \bibfield  {author} {\bibinfo {author} {\bibfnamefont {T.}~\bibnamefont {Dvir}}, \bibinfo {author} {\bibfnamefont {G.}~\bibnamefont {Wang}}, \bibinfo {author} {\bibfnamefont {N.}~\bibnamefont {van Loo}}, \bibinfo {author} {\bibfnamefont {C.-X.}\ \bibnamefont {Liu}}, \bibinfo {author} {\bibfnamefont {G.~P.}\ \bibnamefont {Mazur}}, \bibinfo {author} {\bibfnamefont {A.}~\bibnamefont {Bordin}}, \bibinfo {author} {\bibfnamefont {S.~L.}\ \bibnamefont {Ten~Haaf}}, \bibinfo {author} {\bibfnamefont {J.-Y.}\ \bibnamefont {Wang}}, \bibinfo {author} {\bibfnamefont {D.}~\bibnamefont {van Driel}}, \bibinfo {author} {\bibfnamefont {F.}~\bibnamefont {Zatelli}}, \emph {et~al.},\ }\bibfield  {title} {\bibinfo {title} {Realization of a minimal kitaev chain in coupled quantum dots},\ }\href {https://doi.org/10.1038/s41586-022-05585-1} {\bibfield  {journal} {\bibinfo  {journal} {Nature}\ }\textbf {\bibinfo {volume} {614}},\ \bibinfo {pages} {445} (\bibinfo {year} {2023})}\BibitemShut {NoStop}%
\bibitem [{\citenamefont {ten Haaf}\ \emph {et~al.}(2024)\citenamefont {ten Haaf} \emph {et~al.}}]{tenHaaf2024}%
  \BibitemOpen
  \bibfield  {author} {\bibinfo {author} {\bibfnamefont {S.~L.~D.}\ \bibnamefont {ten Haaf}} \emph {et~al.},\ }\bibfield  {title} {\bibinfo {title} {A two-site {K}itaev chain in a two-dimensional electron gas},\ }\href {https://doi.org/10.1038/s41586-024-07434-9} {\bibfield  {journal} {\bibinfo  {journal} {Nature}\ }\textbf {\bibinfo {volume} {630}},\ \bibinfo {pages} {329} (\bibinfo {year} {2024})}\BibitemShut {NoStop}%
\bibitem [{\citenamefont {Bordin}\ \emph {et~al.}(2025)\citenamefont {Bordin}, \citenamefont {Liu}, \citenamefont {Dvir}, \citenamefont {Zatelli}, \citenamefont {Ten~Haaf}, \citenamefont {van Driel}, \citenamefont {Wang}, \citenamefont {Van~Loo}, \citenamefont {Zhang}, \citenamefont {Wolff} \emph {et~al.}}]{Bordin2025}%
  \BibitemOpen
  \bibfield  {author} {\bibinfo {author} {\bibfnamefont {A.}~\bibnamefont {Bordin}}, \bibinfo {author} {\bibfnamefont {C.-X.}\ \bibnamefont {Liu}}, \bibinfo {author} {\bibfnamefont {T.}~\bibnamefont {Dvir}}, \bibinfo {author} {\bibfnamefont {F.}~\bibnamefont {Zatelli}}, \bibinfo {author} {\bibfnamefont {S.~L.}\ \bibnamefont {Ten~Haaf}}, \bibinfo {author} {\bibfnamefont {D.}~\bibnamefont {van Driel}}, \bibinfo {author} {\bibfnamefont {G.}~\bibnamefont {Wang}}, \bibinfo {author} {\bibfnamefont {N.}~\bibnamefont {Van~Loo}}, \bibinfo {author} {\bibfnamefont {Y.}~\bibnamefont {Zhang}}, \bibinfo {author} {\bibfnamefont {J.~C.}\ \bibnamefont {Wolff}}, \emph {et~al.},\ }\bibfield  {title} {\bibinfo {title} {Enhanced majorana stability in a three-site kitaev chain},\ }\href {https://doi.org/https://doi.org/10.1038/s41565-025-01894-4} {\bibfield  {journal} {\bibinfo  {journal} {Nature Nanotechnology}\ ,\ \bibinfo {pages} {1}} (\bibinfo {year} {2025})}\BibitemShut {NoStop}%
\bibitem [{\citenamefont {ten Haaf}\ \emph {et~al.}(2025)\citenamefont {ten Haaf}, \citenamefont {Zhang}, \citenamefont {Wang}, \citenamefont {Bordin}, \citenamefont {Liu}, \citenamefont {Kulesh}, \citenamefont {Sietses}, \citenamefont {Prosko}, \citenamefont {Xiao}, \citenamefont {Thomas}, \citenamefont {Manfra}, \citenamefont {Wimmer},\ and\ \citenamefont {Goswami}}]{Bas-Haaf2025}%
  \BibitemOpen
  \bibfield  {author} {\bibinfo {author} {\bibfnamefont {S.~L.~D.}\ \bibnamefont {ten Haaf}}, \bibinfo {author} {\bibfnamefont {Y.}~\bibnamefont {Zhang}}, \bibinfo {author} {\bibfnamefont {Q.}~\bibnamefont {Wang}}, \bibinfo {author} {\bibfnamefont {A.}~\bibnamefont {Bordin}}, \bibinfo {author} {\bibfnamefont {C.-X.}\ \bibnamefont {Liu}}, \bibinfo {author} {\bibfnamefont {I.}~\bibnamefont {Kulesh}}, \bibinfo {author} {\bibfnamefont {V.~P.~M.}\ \bibnamefont {Sietses}}, \bibinfo {author} {\bibfnamefont {C.~G.}\ \bibnamefont {Prosko}}, \bibinfo {author} {\bibfnamefont {D.}~\bibnamefont {Xiao}}, \bibinfo {author} {\bibfnamefont {C.}~\bibnamefont {Thomas}}, \bibinfo {author} {\bibfnamefont {M.~J.}\ \bibnamefont {Manfra}}, \bibinfo {author} {\bibfnamefont {M.}~\bibnamefont {Wimmer}},\ and\ \bibinfo {author} {\bibfnamefont {S.}~\bibnamefont {Goswami}},\ }\bibfield  {title} {\bibinfo {title} {Observation of edge and bulk states in a three-site kitaev chain},\ }\href {https://doi.org/10.1038/s41586-025-08892-5}
  {\bibfield  {journal} {\bibinfo  {journal} {Nature}\ }\textbf {\bibinfo {volume} {641}},\ \bibinfo {pages} {890} (\bibinfo {year} {2025})}\BibitemShut {NoStop}%
\bibitem [{\citenamefont {van Loo}\ \emph {et~al.}(2026)\citenamefont {van Loo}, \citenamefont {Zatelli}, \citenamefont {Steffensen}, \citenamefont {Roovers}, \citenamefont {Wang}, \citenamefont {Van~Caekenberghe}, \citenamefont {Bordin}, \citenamefont {van Driel}, \citenamefont {Zhang}, \citenamefont {Huisman}, \citenamefont {Badawy}, \citenamefont {Bakkers}, \citenamefont {Mazur}, \citenamefont {Aguado},\ and\ \citenamefont {Kouwenhoven}}]{vanloo2026}%
  \BibitemOpen
  \bibfield  {author} {\bibinfo {author} {\bibfnamefont {N.}~\bibnamefont {van Loo}}, \bibinfo {author} {\bibfnamefont {F.}~\bibnamefont {Zatelli}}, \bibinfo {author} {\bibfnamefont {G.~O.}\ \bibnamefont {Steffensen}}, \bibinfo {author} {\bibfnamefont {B.}~\bibnamefont {Roovers}}, \bibinfo {author} {\bibfnamefont {G.}~\bibnamefont {Wang}}, \bibinfo {author} {\bibfnamefont {T.}~\bibnamefont {Van~Caekenberghe}}, \bibinfo {author} {\bibfnamefont {A.}~\bibnamefont {Bordin}}, \bibinfo {author} {\bibfnamefont {D.}~\bibnamefont {van Driel}}, \bibinfo {author} {\bibfnamefont {Y.}~\bibnamefont {Zhang}}, \bibinfo {author} {\bibfnamefont {W.~D.}\ \bibnamefont {Huisman}}, \bibinfo {author} {\bibfnamefont {G.}~\bibnamefont {Badawy}}, \bibinfo {author} {\bibfnamefont {E.~P. A.~M.}\ \bibnamefont {Bakkers}}, \bibinfo {author} {\bibfnamefont {G.~P.}\ \bibnamefont {Mazur}}, \bibinfo {author} {\bibfnamefont {R.}~\bibnamefont {Aguado}},\ and\ \bibinfo {author} {\bibfnamefont {L.~P.}\ \bibnamefont {Kouwenhoven}},\ }\bibfield
  {title} {\bibinfo {title} {Single-shot parity readout of a minimal kitaev chain},\ }\href {https://doi.org/10.1038/s41586-025-09927-7} {\bibfield  {journal} {\bibinfo  {journal} {Nature}\ }\textbf {\bibinfo {volume} {650}},\ \bibinfo {pages} {334} (\bibinfo {year} {2026})}\BibitemShut {NoStop}%
\bibitem [{\citenamefont {Tsintzis}\ \emph {et~al.}(2024)\citenamefont {Tsintzis}, \citenamefont {Souto}, \citenamefont {Flensberg}, \citenamefont {Danon},\ and\ \citenamefont {Leijnse}}]{Tsintzis2024}%
  \BibitemOpen
  \bibfield  {author} {\bibinfo {author} {\bibfnamefont {A.}~\bibnamefont {Tsintzis}}, \bibinfo {author} {\bibfnamefont {R.~S.}\ \bibnamefont {Souto}}, \bibinfo {author} {\bibfnamefont {K.}~\bibnamefont {Flensberg}}, \bibinfo {author} {\bibfnamefont {J.}~\bibnamefont {Danon}},\ and\ \bibinfo {author} {\bibfnamefont {M.}~\bibnamefont {Leijnse}},\ }\bibfield  {title} {\bibinfo {title} {Majorana qubits and non-abelian physics in quantum dot--based minimal kitaev chains},\ }\href {https://doi.org/10.1103/PRXQuantum.5.010323} {\bibfield  {journal} {\bibinfo  {journal} {PRX Quantum}\ }\textbf {\bibinfo {volume} {5}},\ \bibinfo {pages} {010323} (\bibinfo {year} {2024})}\BibitemShut {NoStop}%
\bibitem [{\citenamefont {Pino}\ \emph {et~al.}(2024)\citenamefont {Pino}, \citenamefont {Souto},\ and\ \citenamefont {Aguado}}]{Pino-Kitmon24}%
  \BibitemOpen
  \bibfield  {author} {\bibinfo {author} {\bibfnamefont {D.~M.}\ \bibnamefont {Pino}}, \bibinfo {author} {\bibfnamefont {R.~S.}\ \bibnamefont {Souto}},\ and\ \bibinfo {author} {\bibfnamefont {R.}~\bibnamefont {Aguado}},\ }\bibfield  {title} {\bibinfo {title} {Minimal kitaev-transmon qubit based on double quantum dots},\ }\href {https://doi.org/10.1103/PhysRevB.109.075101} {\bibfield  {journal} {\bibinfo  {journal} {Phys. Rev. B}\ }\textbf {\bibinfo {volume} {109}},\ \bibinfo {pages} {075101} (\bibinfo {year} {2024})}\BibitemShut {NoStop}%
\bibitem [{\citenamefont {Zatelli}\ \emph {et~al.}(2026)\citenamefont {Zatelli}, \citenamefont {Roovers}, \citenamefont {van Loo}, \citenamefont {Lombardi}, \citenamefont {Torres~Luna}, \citenamefont {Miles}, \citenamefont {Sietses}, \citenamefont {Bennebroek~Evertsz’}, \citenamefont {Cova~Fari{\~n}a}, \citenamefont {Bordin} \emph {et~al.}}]{Exp2607}%
  \BibitemOpen
  \bibfield  {author} {\bibinfo {author} {\bibfnamefont {F.}~\bibnamefont {Zatelli}}, \bibinfo {author} {\bibfnamefont {B.}~\bibnamefont {Roovers}}, \bibinfo {author} {\bibfnamefont {N.}~\bibnamefont {van Loo}}, \bibinfo {author} {\bibfnamefont {A.}~\bibnamefont {Lombardi}}, \bibinfo {author} {\bibfnamefont {J.~D.}\ \bibnamefont {Torres~Luna}}, \bibinfo {author} {\bibfnamefont {S.}~\bibnamefont {Miles}}, \bibinfo {author} {\bibfnamefont {V.~P.}\ \bibnamefont {Sietses}}, \bibinfo {author} {\bibfnamefont {F.~J.}\ \bibnamefont {Bennebroek~Evertsz’}}, \bibinfo {author} {\bibfnamefont {P.}~\bibnamefont {Cova~Fari{\~n}a}}, \bibinfo {author} {\bibfnamefont {A.}~\bibnamefont {Bordin}}, \emph {et~al.},\ }\bibfield  {title} {\bibinfo {title} {Coherent parity oscillations in coupled minimal kitaev chains},\ }\bibfield  {journal} {\bibinfo  {journal} {Nature}\ }\href {https://doi.org/10.1038/s41586-026-11309-6} {10.1038/s41586-026-11309-6} (\bibinfo {year} {2026})\BibitemShut {NoStop}%
\bibitem [{\citenamefont {Pan}\ \emph {et~al.}(2025)\citenamefont {Pan}, \citenamefont {Das~Sarma},\ and\ \citenamefont {Liu}}]{PRB111075416}%
  \BibitemOpen
  \bibfield  {author} {\bibinfo {author} {\bibfnamefont {H.}~\bibnamefont {Pan}}, \bibinfo {author} {\bibfnamefont {S.}~\bibnamefont {Das~Sarma}},\ and\ \bibinfo {author} {\bibfnamefont {C.-X.}\ \bibnamefont {Liu}},\ }\bibfield  {title} {\bibinfo {title} {Rabi and ramsey oscillations of a majorana qubit in a quantum dot-superconductor array},\ }\href {https://doi.org/10.1103/PhysRevB.111.075416} {\bibfield  {journal} {\bibinfo  {journal} {Phys. Rev. B}\ }\textbf {\bibinfo {volume} {111}},\ \bibinfo {pages} {075416} (\bibinfo {year} {2025})}\BibitemShut {NoStop}%
\bibitem [{\citenamefont {Miles}\ \emph {et~al.}(2026)\citenamefont {Miles}, \citenamefont {Luna}, \citenamefont {Zatelli}, \citenamefont {van Loo}, \citenamefont {Lombardi}, \citenamefont {Sietses}, \citenamefont {Evertsz}, \citenamefont {Roovers}, \citenamefont {Kouwenhoven},\ and\ \citenamefont {Wimmer}}]{Theory2610}%
  \BibitemOpen
  \bibfield  {author} {\bibinfo {author} {\bibfnamefont {S.}~\bibnamefont {Miles}}, \bibinfo {author} {\bibfnamefont {J.~D.~T.}\ \bibnamefont {Luna}}, \bibinfo {author} {\bibfnamefont {F.}~\bibnamefont {Zatelli}}, \bibinfo {author} {\bibfnamefont {N.}~\bibnamefont {van Loo}}, \bibinfo {author} {\bibfnamefont {A.}~\bibnamefont {Lombardi}}, \bibinfo {author} {\bibfnamefont {V.~P.}\ \bibnamefont {Sietses}}, \bibinfo {author} {\bibfnamefont {F.~J.~B.}\ \bibnamefont {Evertsz}}, \bibinfo {author} {\bibfnamefont {B.}~\bibnamefont {Roovers}}, \bibinfo {author} {\bibfnamefont {L.~P.}\ \bibnamefont {Kouwenhoven}},\ and\ \bibinfo {author} {\bibfnamefont {M.}~\bibnamefont {Wimmer}},\ }\bibfield  {title} {\bibinfo {title} {Revealing topological protection through unprotected operations in a majorana parity qubit},\ }\href {https://arxiv.org/abs/2610.17198} {\bibfield  {journal} {\bibinfo  {journal} {arXiv preprint arXiv:2610.17198}\ } (\bibinfo {year} {2026})}\BibitemShut {NoStop}%
\bibitem [{\citenamefont {Pan}\ and\ \citenamefont {Sarma}(2026)}]{Theory2609}%
  \BibitemOpen
  \bibfield  {author} {\bibinfo {author} {\bibfnamefont {H.}~\bibnamefont {Pan}}\ and\ \bibinfo {author} {\bibfnamefont {S.~D.}\ \bibnamefont {Sarma}},\ }\bibfield  {title} {\bibinfo {title} {Scaling of qubit coherence in quantum dot based majorana chains: Rabi and ramsey oscillations of majorana qubits formed by four and six quantum dots},\ }\href {https://arxiv.org/abs/2609.25223} {\bibfield  {journal} {\bibinfo  {journal} {arXiv preprint arXiv:2609.25223}\ } (\bibinfo {year} {2026})}\BibitemShut {NoStop}%
\bibitem [{\citenamefont {Alvarado}\ \emph {et~al.}(2026)\citenamefont {Alvarado}, \citenamefont {Souto}, \citenamefont {Calder\'on},\ and\ \citenamefont {Aguado}}]{Alvarado2026}%
  \BibitemOpen
  \bibfield  {author} {\bibinfo {author} {\bibfnamefont {M.}~\bibnamefont {Alvarado}}, \bibinfo {author} {\bibfnamefont {R.~S.}\ \bibnamefont {Souto}}, \bibinfo {author} {\bibfnamefont {M.~J.}\ \bibnamefont {Calder\'on}},\ and\ \bibinfo {author} {\bibfnamefont {R.}~\bibnamefont {Aguado}},\ }\bibfield  {title} {\bibinfo {title} {Optimal majoranas in mesoscopic kitaev chains},\ }\href {https://doi.org/10.1103/w8f7-6cyy} {\bibfield  {journal} {\bibinfo  {journal} {Phys. Rev. B}\ }\textbf {\bibinfo {volume} {114}},\ \bibinfo {pages} {034512} (\bibinfo {year} {2026})}\BibitemShut {NoStop}%
\bibitem [{\citenamefont {G\'omez-Le\'on}\ \emph {et~al.}(2025)\citenamefont {G\'omez-Le\'on}, \citenamefont {Schir\`o},\ and\ \citenamefont {Dmytruk}}]{GomezLeon2025}%
  \BibitemOpen
  \bibfield  {author} {\bibinfo {author} {\bibfnamefont {A.}~\bibnamefont {G\'omez-Le\'on}}, \bibinfo {author} {\bibfnamefont {M.}~\bibnamefont {Schir\`o}},\ and\ \bibinfo {author} {\bibfnamefont {O.}~\bibnamefont {Dmytruk}},\ }\bibfield  {title} {\bibinfo {title} {Majorana bound states from cavity embedding in an interacting two-site kitaev chain},\ }\href {https://doi.org/10.1103/PhysRevB.111.155410} {\bibfield  {journal} {\bibinfo  {journal} {Phys. Rev. B}\ }\textbf {\bibinfo {volume} {111}},\ \bibinfo {pages} {155410} (\bibinfo {year} {2025})}\BibitemShut {NoStop}%
\bibitem [{\citenamefont {Buonemani}\ \emph {et~al.}(2026)\citenamefont {Buonemani}, \citenamefont {Gómez-León}, \citenamefont {Schirò},\ and\ \citenamefont {Dmytruk}}]{Buonemani2026}%
  \BibitemOpen
  \bibfield  {author} {\bibinfo {author} {\bibfnamefont {F.}~\bibnamefont {Buonemani}}, \bibinfo {author} {\bibfnamefont {A.}~\bibnamefont {Gómez-León}}, \bibinfo {author} {\bibfnamefont {M.}~\bibnamefont {Schirò}},\ and\ \bibinfo {author} {\bibfnamefont {O.}~\bibnamefont {Dmytruk}},\ }\bibfield  {title} {\bibinfo {title} {Poor man's majorana bound states in quantum dot based kitaev chain coupled to a photonic cavity},\ }\href {https://arxiv.org/abs/2604.15036} {\bibfield  {journal} {\bibinfo  {journal} {arXiv preprint arXiv:2604.15036}\ } (\bibinfo {year} {2026})}\BibitemShut {NoStop}%
\bibitem [{\citenamefont {Cuevas}\ \emph {et~al.}(1996)\citenamefont {Cuevas}, \citenamefont {Mart\'{\i}n-Rodero},\ and\ \citenamefont {Yeyati}}]{Cuevas1996}%
  \BibitemOpen
  \bibfield  {author} {\bibinfo {author} {\bibfnamefont {J.~C.}\ \bibnamefont {Cuevas}}, \bibinfo {author} {\bibfnamefont {A.}~\bibnamefont {Mart\'{\i}n-Rodero}},\ and\ \bibinfo {author} {\bibfnamefont {A.~L.}\ \bibnamefont {Yeyati}},\ }\bibfield  {title} {\bibinfo {title} {Hamiltonian approach to the transport properties of superconducting quantum point contacts},\ }\href {https://doi.org/10.1103/PhysRevB.54.7366} {\bibfield  {journal} {\bibinfo  {journal} {Phys. Rev. B}\ }\textbf {\bibinfo {volume} {54}},\ \bibinfo {pages} {7366} (\bibinfo {year} {1996})}\BibitemShut {NoStop}%
\bibitem [{\citenamefont {Zazunov}\ \emph {et~al.}(2016)\citenamefont {Zazunov}, \citenamefont {Egger},\ and\ \citenamefont {Levy~Yeyati}}]{Zazunov2016}%
  \BibitemOpen
  \bibfield  {author} {\bibinfo {author} {\bibfnamefont {A.}~\bibnamefont {Zazunov}}, \bibinfo {author} {\bibfnamefont {R.}~\bibnamefont {Egger}},\ and\ \bibinfo {author} {\bibfnamefont {A.}~\bibnamefont {Levy~Yeyati}},\ }\bibfield  {title} {\bibinfo {title} {Low-energy theory of transport in majorana wire junctions},\ }\href {https://doi.org/10.1103/PhysRevB.94.014502} {\bibfield  {journal} {\bibinfo  {journal} {Phys. Rev. B}\ }\textbf {\bibinfo {volume} {94}},\ \bibinfo {pages} {014502} (\bibinfo {year} {2016})}\BibitemShut {NoStop}%
\bibitem [{\citenamefont {Zazunov}\ \emph {et~al.}(2018)\citenamefont {Zazunov}, \citenamefont {Iks}, \citenamefont {Alvarado}, \citenamefont {Yeyati},\ and\ \citenamefont {Egger}}]{Alvarado2018}%
  \BibitemOpen
  \bibfield  {author} {\bibinfo {author} {\bibfnamefont {A.}~\bibnamefont {Zazunov}}, \bibinfo {author} {\bibfnamefont {A.}~\bibnamefont {Iks}}, \bibinfo {author} {\bibfnamefont {M.}~\bibnamefont {Alvarado}}, \bibinfo {author} {\bibfnamefont {A.~L.}\ \bibnamefont {Yeyati}},\ and\ \bibinfo {author} {\bibfnamefont {R.}~\bibnamefont {Egger}},\ }\bibfield  {title} {\bibinfo {title} {Josephson effect in junctions of conventional and topological superconductors},\ }\href {https://doi.org/10.3762/bjnano.9.158} {\bibfield  {journal} {\bibinfo  {journal} {Beilstein Journal of Nanotechnology}\ }\textbf {\bibinfo {volume} {9}},\ \bibinfo {pages} {1659} (\bibinfo {year} {2018})}\BibitemShut {NoStop}%
\bibitem [{\citenamefont {Alvarado}\ \emph {et~al.}(2020)\citenamefont {Alvarado}, \citenamefont {Iks}, \citenamefont {Zazunov}, \citenamefont {Egger},\ and\ \citenamefont {Yeyati}}]{Alvarado2020}%
  \BibitemOpen
  \bibfield  {author} {\bibinfo {author} {\bibfnamefont {M.}~\bibnamefont {Alvarado}}, \bibinfo {author} {\bibfnamefont {A.}~\bibnamefont {Iks}}, \bibinfo {author} {\bibfnamefont {A.}~\bibnamefont {Zazunov}}, \bibinfo {author} {\bibfnamefont {R.}~\bibnamefont {Egger}},\ and\ \bibinfo {author} {\bibfnamefont {A.~L.}\ \bibnamefont {Yeyati}},\ }\bibfield  {title} {\bibinfo {title} {Boundary green's function approach for spinful single-channel and multichannel majorana nanowires},\ }\href {https://doi.org/10.1103/PhysRevB.101.094511} {\bibfield  {journal} {\bibinfo  {journal} {Physical Review B}\ }\textbf {\bibinfo {volume} {101}},\ \bibinfo {pages} {094511} (\bibinfo {year} {2020})}\BibitemShut {NoStop}%
\bibitem [{\citenamefont {Alvarado}\ and\ \citenamefont {Yeyati}(2022)}]{Alvarado2022}%
  \BibitemOpen
  \bibfield  {author} {\bibinfo {author} {\bibfnamefont {M.}~\bibnamefont {Alvarado}}\ and\ \bibinfo {author} {\bibfnamefont {A.~L.}\ \bibnamefont {Yeyati}},\ }\bibfield  {title} {\bibinfo {title} {{2D topological matter from a boundary Green's functions perspective: Faddeev-LeVerrier algorithm implementation}},\ }\href {https://doi.org/10.21468/SciPostPhys.13.1.009} {\bibfield  {journal} {\bibinfo  {journal} {SciPost Phys.}\ }\textbf {\bibinfo {volume} {13}},\ \bibinfo {pages} {009} (\bibinfo {year} {2022})}\BibitemShut {NoStop}%
\bibitem [{\citenamefont {Alvarado}\ \emph {et~al.}(2025)\citenamefont {Alvarado}, \citenamefont {Yeyati}, \citenamefont {Aguado},\ and\ \citenamefont {Souto}}]{Alvarado2025}%
  \BibitemOpen
  \bibfield  {author} {\bibinfo {author} {\bibfnamefont {M.}~\bibnamefont {Alvarado}}, \bibinfo {author} {\bibfnamefont {A.~L.}\ \bibnamefont {Yeyati}}, \bibinfo {author} {\bibfnamefont {R.}~\bibnamefont {Aguado}},\ and\ \bibinfo {author} {\bibfnamefont {R.~S.}\ \bibnamefont {Souto}},\ }\bibfield  {title} {\bibinfo {title} {Characterizing local majorana properties using andreev states},\ }\href {https://doi.org/10.1103/1jqt-3ht5} {\bibfield  {journal} {\bibinfo  {journal} {Phys. Rev. B}\ }\textbf {\bibinfo {volume} {112}},\ \bibinfo {pages} {L241403} (\bibinfo {year} {2025})}\BibitemShut {NoStop}%
\bibitem [{\citenamefont {Luna}\ \emph {et~al.}(2025)\citenamefont {Luna}, \citenamefont {Miles}, \citenamefont {Bozkurt}, \citenamefont {Liu}, \citenamefont {Manesco}, \citenamefont {Akhmerov},\ and\ \citenamefont {Wimmer}}]{Wimmer2025}%
  \BibitemOpen
  \bibfield  {author} {\bibinfo {author} {\bibfnamefont {J.~D.~T.}\ \bibnamefont {Luna}}, \bibinfo {author} {\bibfnamefont {S.}~\bibnamefont {Miles}}, \bibinfo {author} {\bibfnamefont {A.~M.}\ \bibnamefont {Bozkurt}}, \bibinfo {author} {\bibfnamefont {C.-X.}\ \bibnamefont {Liu}}, \bibinfo {author} {\bibfnamefont {A.~L.}\ \bibnamefont {Manesco}}, \bibinfo {author} {\bibfnamefont {A.~R.}\ \bibnamefont {Akhmerov}},\ and\ \bibinfo {author} {\bibfnamefont {M.}~\bibnamefont {Wimmer}},\ }\bibfield  {title} {\bibinfo {title} {Pareto-optimality of majoranas in hybrid platforms},\ }\href {https://doi.org/10.48550/arXiv.2510.07406} {\bibfield  {journal} {\bibinfo  {journal} {arXiv preprint arXiv:2510.07406}\ } (\bibinfo {year} {2025})}\BibitemShut {NoStop}%
\bibitem [{\citenamefont {Zhang}\ \emph {et~al.}(2026)\citenamefont {Zhang}, \citenamefont {Yue}, \citenamefont {Qiao},\ and\ \citenamefont {Sun}}]{Zhang2026}%
  \BibitemOpen
  \bibfield  {author} {\bibinfo {author} {\bibfnamefont {Z.-L.}\ \bibnamefont {Zhang}}, \bibinfo {author} {\bibfnamefont {X.}~\bibnamefont {Yue}}, \bibinfo {author} {\bibfnamefont {G.-J.}\ \bibnamefont {Qiao}},\ and\ \bibinfo {author} {\bibfnamefont {C.~P.}\ \bibnamefont {Sun}},\ }\bibfield  {title} {\bibinfo {title} {Sensitive dependence of poor man's majorana modes on the length of superconductor},\ }\href {https://arxiv.org/abs/2604.12950} {\bibfield  {journal} {\bibinfo  {journal} {arXiv preprint arXiv:2604.12950}\ } (\bibinfo {year} {2026})}\BibitemShut {NoStop}%
\bibitem [{\citenamefont {Ithier}\ \emph {et~al.}(2005)\citenamefont {Ithier}, \citenamefont {Collin}, \citenamefont {Joyez}, \citenamefont {Meeson}, \citenamefont {Vion}, \citenamefont {Esteve}, \citenamefont {Chiarello}, \citenamefont {Shnirman}, \citenamefont {Makhlin}, \citenamefont {Schriefl},\ and\ \citenamefont {Sch\"on}}]{Ithier2005}%
  \BibitemOpen
  \bibfield  {author} {\bibinfo {author} {\bibfnamefont {G.}~\bibnamefont {Ithier}}, \bibinfo {author} {\bibfnamefont {E.}~\bibnamefont {Collin}}, \bibinfo {author} {\bibfnamefont {P.}~\bibnamefont {Joyez}}, \bibinfo {author} {\bibfnamefont {P.~J.}\ \bibnamefont {Meeson}}, \bibinfo {author} {\bibfnamefont {D.}~\bibnamefont {Vion}}, \bibinfo {author} {\bibfnamefont {D.}~\bibnamefont {Esteve}}, \bibinfo {author} {\bibfnamefont {F.}~\bibnamefont {Chiarello}}, \bibinfo {author} {\bibfnamefont {A.}~\bibnamefont {Shnirman}}, \bibinfo {author} {\bibfnamefont {Y.}~\bibnamefont {Makhlin}}, \bibinfo {author} {\bibfnamefont {J.}~\bibnamefont {Schriefl}},\ and\ \bibinfo {author} {\bibfnamefont {G.}~\bibnamefont {Sch\"on}},\ }\bibfield  {title} {\bibinfo {title} {Decoherence in a superconducting quantum bit circuit},\ }\href {https://doi.org/10.1103/PhysRevB.72.134519} {\bibfield  {journal} {\bibinfo  {journal} {Phys. Rev. B}\ }\textbf {\bibinfo {volume} {72}},\ \bibinfo {pages} {134519} (\bibinfo {year}
  {2005})}\BibitemShut {NoStop}%
\bibitem [{\citenamefont {Fu}\ and\ \citenamefont {Kane}(2009)}]{Fu2009}%
  \BibitemOpen
  \bibfield  {author} {\bibinfo {author} {\bibfnamefont {L.}~\bibnamefont {Fu}}\ and\ \bibinfo {author} {\bibfnamefont {C.~L.}\ \bibnamefont {Kane}},\ }\bibfield  {title} {\bibinfo {title} {Josephson current and noise at a superconductor/quantum-spin-hall-insulator/superconductor junction},\ }\href {https://doi.org/10.1103/PhysRevB.79.161408} {\bibfield  {journal} {\bibinfo  {journal} {Phys. Rev. B}\ }\textbf {\bibinfo {volume} {79}},\ \bibinfo {pages} {161408(R)} (\bibinfo {year} {2009})}\BibitemShut {NoStop}%
\bibitem [{\citenamefont {San-Jose}\ \emph {et~al.}(2012)\citenamefont {San-Jose}, \citenamefont {Prada},\ and\ \citenamefont {Aguado}}]{Sanjose2012}%
  \BibitemOpen
  \bibfield  {author} {\bibinfo {author} {\bibfnamefont {P.}~\bibnamefont {San-Jose}}, \bibinfo {author} {\bibfnamefont {E.}~\bibnamefont {Prada}},\ and\ \bibinfo {author} {\bibfnamefont {R.}~\bibnamefont {Aguado}},\ }\bibfield  {title} {\bibinfo {title} {ac josephson effect in finite-length nanowire junctions with majorana modes},\ }\href {https://doi.org/10.1103/PhysRevLett.108.257001} {\bibfield  {journal} {\bibinfo  {journal} {Phys. Rev. Lett.}\ }\textbf {\bibinfo {volume} {108}},\ \bibinfo {pages} {257001} (\bibinfo {year} {2012})}\BibitemShut {NoStop}%
\bibitem [{\citenamefont {Pikulin}\ and\ \citenamefont {Nazarov}(2012)}]{Nazarov2012}%
  \BibitemOpen
  \bibfield  {author} {\bibinfo {author} {\bibfnamefont {D.~I.}\ \bibnamefont {Pikulin}}\ and\ \bibinfo {author} {\bibfnamefont {Y.~V.}\ \bibnamefont {Nazarov}},\ }\bibfield  {title} {\bibinfo {title} {Phenomenology and dynamics of a majorana josephson junction},\ }\href {https://doi.org/10.1103/PhysRevB.86.140504} {\bibfield  {journal} {\bibinfo  {journal} {Phys. Rev. B}\ }\textbf {\bibinfo {volume} {86}},\ \bibinfo {pages} {140504(R)} (\bibinfo {year} {2012})}\BibitemShut {NoStop}%
\bibitem [{\citenamefont {Sedlmayr}\ and\ \citenamefont {Bena}(2015)}]{Bena2015}%
  \BibitemOpen
  \bibfield  {author} {\bibinfo {author} {\bibfnamefont {N.}~\bibnamefont {Sedlmayr}}\ and\ \bibinfo {author} {\bibfnamefont {C.}~\bibnamefont {Bena}},\ }\bibfield  {title} {\bibinfo {title} {Visualizing majorana bound states in one and two dimensions using the generalized majorana polarization},\ }\href {https://doi.org/10.1103/PhysRevB.92.115115} {\bibfield  {journal} {\bibinfo  {journal} {Phys. Rev. B}\ }\textbf {\bibinfo {volume} {92}},\ \bibinfo {pages} {115115} (\bibinfo {year} {2015})}\BibitemShut {NoStop}%
\bibitem [{\citenamefont {Sedlmayr}\ \emph {et~al.}(2016)\citenamefont {Sedlmayr}, \citenamefont {Aguiar-Hualde},\ and\ \citenamefont {Bena}}]{Bena2016}%
  \BibitemOpen
  \bibfield  {author} {\bibinfo {author} {\bibfnamefont {N.}~\bibnamefont {Sedlmayr}}, \bibinfo {author} {\bibfnamefont {J.~M.}\ \bibnamefont {Aguiar-Hualde}},\ and\ \bibinfo {author} {\bibfnamefont {C.}~\bibnamefont {Bena}},\ }\bibfield  {title} {\bibinfo {title} {Majorana bound states in open quasi-one-dimensional and two-dimensional systems with transverse rashba coupling},\ }\href {https://doi.org/10.1103/PhysRevB.93.155425} {\bibfield  {journal} {\bibinfo  {journal} {Phys. Rev. B}\ }\textbf {\bibinfo {volume} {93}},\ \bibinfo {pages} {155425} (\bibinfo {year} {2016})}\BibitemShut {NoStop}%
\bibitem [{\citenamefont {G\l{}odzik}\ \emph {et~al.}(2020)\citenamefont {G\l{}odzik}, \citenamefont {Sedlmayr},\ and\ \citenamefont {Doma\ifmmode~\acute{n}\else \'{n}\fi{}ski}}]{Glodzik2020}%
  \BibitemOpen
  \bibfield  {author} {\bibinfo {author} {\bibfnamefont {S.}~\bibnamefont {G\l{}odzik}}, \bibinfo {author} {\bibfnamefont {N.}~\bibnamefont {Sedlmayr}},\ and\ \bibinfo {author} {\bibfnamefont {T.}~\bibnamefont {Doma\ifmmode~\acute{n}\else \'{n}\fi{}ski}},\ }\bibfield  {title} {\bibinfo {title} {How to measure the majorana polarization of a topological planar josephson junction},\ }\href {https://doi.org/10.1103/PhysRevB.102.085411} {\bibfield  {journal} {\bibinfo  {journal} {Phys. Rev. B}\ }\textbf {\bibinfo {volume} {102}},\ \bibinfo {pages} {085411} (\bibinfo {year} {2020})}\BibitemShut {NoStop}%
\bibitem [{\citenamefont {Aksenov}\ \emph {et~al.}(2020)\citenamefont {Aksenov}, \citenamefont {Zlotnikov},\ and\ \citenamefont {Shustin}}]{Aksenov2020}%
  \BibitemOpen
  \bibfield  {author} {\bibinfo {author} {\bibfnamefont {S.~V.}\ \bibnamefont {Aksenov}}, \bibinfo {author} {\bibfnamefont {A.~O.}\ \bibnamefont {Zlotnikov}},\ and\ \bibinfo {author} {\bibfnamefont {M.~S.}\ \bibnamefont {Shustin}},\ }\bibfield  {title} {\bibinfo {title} {Strong coulomb interactions in the problem of majorana modes in a wire of the nontrivial topological class bdi},\ }\href {https://doi.org/10.1103/PhysRevB.101.125431} {\bibfield  {journal} {\bibinfo  {journal} {Phys. Rev. B}\ }\textbf {\bibinfo {volume} {101}},\ \bibinfo {pages} {125431} (\bibinfo {year} {2020})}\BibitemShut {NoStop}%
\bibitem [{\citenamefont {Samuelson}\ \emph {et~al.}(2024)\citenamefont {Samuelson}, \citenamefont {Svensson},\ and\ \citenamefont {Leijnse}}]{Leijnse2024}%
  \BibitemOpen
  \bibfield  {author} {\bibinfo {author} {\bibfnamefont {W.}~\bibnamefont {Samuelson}}, \bibinfo {author} {\bibfnamefont {V.}~\bibnamefont {Svensson}},\ and\ \bibinfo {author} {\bibfnamefont {M.}~\bibnamefont {Leijnse}},\ }\bibfield  {title} {\bibinfo {title} {Minimal quantum dot based kitaev chain with only local superconducting proximity effect},\ }\href {https://doi.org/10.1103/PhysRevB.109.035415} {\bibfield  {journal} {\bibinfo  {journal} {Phys. Rev. B}\ }\textbf {\bibinfo {volume} {109}},\ \bibinfo {pages} {035415} (\bibinfo {year} {2024})}\BibitemShut {NoStop}%
\bibitem [{\citenamefont {Awoga}\ and\ \citenamefont {Cayao}(2024)}]{Ola2024}%
  \BibitemOpen
  \bibfield  {author} {\bibinfo {author} {\bibfnamefont {O.~A.}\ \bibnamefont {Awoga}}\ and\ \bibinfo {author} {\bibfnamefont {J.}~\bibnamefont {Cayao}},\ }\bibfield  {title} {\bibinfo {title} {Identifying trivial and majorana zero-energy modes using the majorana polarization},\ }\href {https://doi.org/10.1103/PhysRevB.110.165404} {\bibfield  {journal} {\bibinfo  {journal} {Phys. Rev. B}\ }\textbf {\bibinfo {volume} {110}},\ \bibinfo {pages} {165404} (\bibinfo {year} {2024})}\BibitemShut {NoStop}%
\bibitem [{\citenamefont {Samuelson}\ \emph {et~al.}(2026)\citenamefont {Samuelson}, \citenamefont {Torres~Luna}, \citenamefont {Miles}, \citenamefont {Bozkurt}, \citenamefont {Leijnse}, \citenamefont {Wimmer},\ and\ \citenamefont {Svensson}}]{Samuelson2025}%
  \BibitemOpen
  \bibfield  {author} {\bibinfo {author} {\bibfnamefont {W.}~\bibnamefont {Samuelson}}, \bibinfo {author} {\bibfnamefont {J.~D.}\ \bibnamefont {Torres~Luna}}, \bibinfo {author} {\bibfnamefont {S.}~\bibnamefont {Miles}}, \bibinfo {author} {\bibfnamefont {A.~M.}\ \bibnamefont {Bozkurt}}, \bibinfo {author} {\bibfnamefont {M.}~\bibnamefont {Leijnse}}, \bibinfo {author} {\bibfnamefont {M.}~\bibnamefont {Wimmer}},\ and\ \bibinfo {author} {\bibfnamefont {V.}~\bibnamefont {Svensson}},\ }\bibfield  {title} {\bibinfo {title} {Quantifying robustness and locality of majorana bound states in interacting systems},\ }\href {https://doi.org/10.1103/pw51-tnsz} {\bibfield  {journal} {\bibinfo  {journal} {PRX Quantum}\ }\textbf {\bibinfo {volume} {7}},\ \bibinfo {pages} {020341} (\bibinfo {year} {2026})}\BibitemShut {NoStop}%
\bibitem [{\citenamefont {Zazunov}\ \emph {et~al.}(2017)\citenamefont {Zazunov}, \citenamefont {Egger}, \citenamefont {Alvarado},\ and\ \citenamefont {Yeyati}}]{Zazunov2017}%
  \BibitemOpen
  \bibfield  {author} {\bibinfo {author} {\bibfnamefont {A.}~\bibnamefont {Zazunov}}, \bibinfo {author} {\bibfnamefont {R.}~\bibnamefont {Egger}}, \bibinfo {author} {\bibfnamefont {M.}~\bibnamefont {Alvarado}},\ and\ \bibinfo {author} {\bibfnamefont {A.~L.}\ \bibnamefont {Yeyati}},\ }\bibfield  {title} {\bibinfo {title} {Josephson effect in multiterminal topological junctions},\ }\href {https://doi.org/10.1103/PhysRevB.96.024516} {\bibfield  {journal} {\bibinfo  {journal} {Phys. Rev. B}\ }\textbf {\bibinfo {volume} {96}},\ \bibinfo {pages} {024516} (\bibinfo {year} {2017})}\BibitemShut {NoStop}%
\bibitem [{\citenamefont {Paladino}\ \emph {et~al.}(2014)\citenamefont {Paladino}, \citenamefont {Galperin}, \citenamefont {Falci},\ and\ \citenamefont {Altshuler}}]{RevModPhys.86.361}%
  \BibitemOpen
  \bibfield  {author} {\bibinfo {author} {\bibfnamefont {E.}~\bibnamefont {Paladino}}, \bibinfo {author} {\bibfnamefont {Y.~M.}\ \bibnamefont {Galperin}}, \bibinfo {author} {\bibfnamefont {G.}~\bibnamefont {Falci}},\ and\ \bibinfo {author} {\bibfnamefont {B.~L.}\ \bibnamefont {Altshuler}},\ }\bibfield  {title} {\bibinfo {title} {$1/f$ noise: Implications for solid-state quantum information},\ }\href {https://doi.org/10.1103/RevModPhys.86.361} {\bibfield  {journal} {\bibinfo  {journal} {Rev. Mod. Phys.}\ }\textbf {\bibinfo {volume} {86}},\ \bibinfo {pages} {361} (\bibinfo {year} {2014})}\BibitemShut {NoStop}%
\bibitem [{\citenamefont {Krantz}\ \emph {et~al.}(2019)\citenamefont {Krantz}, \citenamefont {Kjaergaard}, \citenamefont {Yan}, \citenamefont {Orlando}, \citenamefont {Gustavsson},\ and\ \citenamefont {Oliver}}]{Krantz2019}%
  \BibitemOpen
  \bibfield  {author} {\bibinfo {author} {\bibfnamefont {P.}~\bibnamefont {Krantz}}, \bibinfo {author} {\bibfnamefont {M.}~\bibnamefont {Kjaergaard}}, \bibinfo {author} {\bibfnamefont {F.}~\bibnamefont {Yan}}, \bibinfo {author} {\bibfnamefont {T.~P.}\ \bibnamefont {Orlando}}, \bibinfo {author} {\bibfnamefont {S.}~\bibnamefont {Gustavsson}},\ and\ \bibinfo {author} {\bibfnamefont {W.~D.}\ \bibnamefont {Oliver}},\ }\bibfield  {title} {\bibinfo {title} {A quantum engineer's guide to superconducting qubits},\ }\href {https://doi.org/10.1063/1.5089550} {\bibfield  {journal} {\bibinfo  {journal} {Applied physics reviews}\ }\textbf {\bibinfo {volume} {6}} (\bibinfo {year} {2019})}\BibitemShut {NoStop}%
\bibitem [{\citenamefont {Zatelli}\ \emph {et~al.}(2024)\citenamefont {Zatelli}, \citenamefont {van Driel}, \citenamefont {Xu}, \citenamefont {Wang}, \citenamefont {Liu}, \citenamefont {Bordin}, \citenamefont {Roovers}, \citenamefont {Mazur}, \citenamefont {van Loo}, \citenamefont {Wolff} \emph {et~al.}}]{Zatelli2024}%
  \BibitemOpen
  \bibfield  {author} {\bibinfo {author} {\bibfnamefont {F.}~\bibnamefont {Zatelli}}, \bibinfo {author} {\bibfnamefont {D.}~\bibnamefont {van Driel}}, \bibinfo {author} {\bibfnamefont {D.}~\bibnamefont {Xu}}, \bibinfo {author} {\bibfnamefont {G.}~\bibnamefont {Wang}}, \bibinfo {author} {\bibfnamefont {C.-X.}\ \bibnamefont {Liu}}, \bibinfo {author} {\bibfnamefont {A.}~\bibnamefont {Bordin}}, \bibinfo {author} {\bibfnamefont {B.}~\bibnamefont {Roovers}}, \bibinfo {author} {\bibfnamefont {G.~P.}\ \bibnamefont {Mazur}}, \bibinfo {author} {\bibfnamefont {N.}~\bibnamefont {van Loo}}, \bibinfo {author} {\bibfnamefont {J.~C.}\ \bibnamefont {Wolff}}, \emph {et~al.},\ }\bibfield  {title} {\bibinfo {title} {Robust poor man’s majorana zero modes using yu-shiba-rusinov states},\ }\href {https://doi.org/10.1038/s41467-024-52066-2} {\bibfield  {journal} {\bibinfo  {journal} {Nature Communications}\ }\textbf {\bibinfo {volume} {15}},\ \bibinfo {pages} {7933} (\bibinfo {year} {2024})}\BibitemShut {NoStop}%
\bibitem [{\citenamefont {Deb}(2000)}]{Deb2000}%
  \BibitemOpen
  \bibfield  {author} {\bibinfo {author} {\bibfnamefont {K.}~\bibnamefont {Deb}},\ }\bibfield  {title} {\bibinfo {title} {An efficient constraint handling method for genetic algorithms},\ }\href {https://doi.org/10.1016/S0045-7825(99)00389-8} {\bibfield  {journal} {\bibinfo  {journal} {Computer methods in applied mechanics and engineering}\ }\textbf {\bibinfo {volume} {186}},\ \bibinfo {pages} {311} (\bibinfo {year} {2000})}\BibitemShut {NoStop}%
\bibitem [{\citenamefont {Hansen}(2016)}]{Hansen2016}%
  \BibitemOpen
  \bibfield  {author} {\bibinfo {author} {\bibfnamefont {N.}~\bibnamefont {Hansen}},\ }\bibfield  {title} {\bibinfo {title} {The cma evolution strategy: A tutorial},\ }\href {https://arxiv.org/abs/1604.00772} {\bibfield  {journal} {\bibinfo  {journal} {arXiv preprint arXiv:1604.00772}\ } (\bibinfo {year} {2016})}\BibitemShut {NoStop}%
\bibitem [{\citenamefont {Miles}\ \emph {et~al.}(2024)\citenamefont {Miles}, \citenamefont {van Driel}, \citenamefont {Wimmer},\ and\ \citenamefont {Liu}}]{Miles2023}%
  \BibitemOpen
  \bibfield  {author} {\bibinfo {author} {\bibfnamefont {S.}~\bibnamefont {Miles}}, \bibinfo {author} {\bibfnamefont {D.}~\bibnamefont {van Driel}}, \bibinfo {author} {\bibfnamefont {M.}~\bibnamefont {Wimmer}},\ and\ \bibinfo {author} {\bibfnamefont {C.-X.}\ \bibnamefont {Liu}},\ }\bibfield  {title} {\bibinfo {title} {Kitaev chain in an alternating quantum dot-andreev bound state array},\ }\href {https://doi.org/10.1103/PhysRevB.110.024520} {\bibfield  {journal} {\bibinfo  {journal} {Phys. Rev. B}\ }\textbf {\bibinfo {volume} {110}},\ \bibinfo {pages} {024520} (\bibinfo {year} {2024})}\BibitemShut {NoStop}%
\bibitem [{\citenamefont {Zwolak}\ and\ \citenamefont {Taylor}(2023)}]{Zwolak2023}%
  \BibitemOpen
  \bibfield  {author} {\bibinfo {author} {\bibfnamefont {J.~P.}\ \bibnamefont {Zwolak}}\ and\ \bibinfo {author} {\bibfnamefont {J.~M.}\ \bibnamefont {Taylor}},\ }\bibfield  {title} {\bibinfo {title} {Colloquium: Advances in automation of quantum dot devices control},\ }\href {https://doi.org/10.1103/RevModPhys.95.011006} {\bibfield  {journal} {\bibinfo  {journal} {Rev. Mod. Phys.}\ }\textbf {\bibinfo {volume} {95}},\ \bibinfo {pages} {011006} (\bibinfo {year} {2023})}\BibitemShut {NoStop}%
\bibitem [{\citenamefont {Koch}\ \emph {et~al.}(2023)\citenamefont {Koch}, \citenamefont {van Driel}, \citenamefont {Bordin}, \citenamefont {Lado},\ and\ \citenamefont {Greplova}}]{Koch2023}%
  \BibitemOpen
  \bibfield  {author} {\bibinfo {author} {\bibfnamefont {R.}~\bibnamefont {Koch}}, \bibinfo {author} {\bibfnamefont {D.}~\bibnamefont {van Driel}}, \bibinfo {author} {\bibfnamefont {A.}~\bibnamefont {Bordin}}, \bibinfo {author} {\bibfnamefont {J.~L.}\ \bibnamefont {Lado}},\ and\ \bibinfo {author} {\bibfnamefont {E.}~\bibnamefont {Greplova}},\ }\bibfield  {title} {\bibinfo {title} {Adversarial hamiltonian learning of quantum dots in a minimal kitaev chain},\ }\href {https://doi.org/10.1103/PhysRevApplied.20.044081} {\bibfield  {journal} {\bibinfo  {journal} {Phys. Rev. Appl.}\ }\textbf {\bibinfo {volume} {20}},\ \bibinfo {pages} {044081} (\bibinfo {year} {2023})}\BibitemShut {NoStop}%
\bibitem [{\citenamefont {van Driel}\ \emph {et~al.}(2026)\citenamefont {van Driel}, \citenamefont {Koch}, \citenamefont {Sietses}, \citenamefont {Haaf}, \citenamefont {Liu}, \citenamefont {Zatelli}, \citenamefont {Roovers}, \citenamefont {Bordin}, \citenamefont {van Loo}, \citenamefont {Wang}, \citenamefont {Wolff}, \citenamefont {Mazur}, \citenamefont {Dvir}, \citenamefont {Kulesh}, \citenamefont {Wang}, \citenamefont {Bozkurt}, \citenamefont {Gazibegovic}, \citenamefont {Badawy}, \citenamefont {Bakkers}, \citenamefont {Wimmer}, \citenamefont {Goswami}, \citenamefont {Lado}, \citenamefont {Kouwenhoven},\ and\ \citenamefont {Greplova}}]{vanDriel2026}%
  \BibitemOpen
  \bibfield  {author} {\bibinfo {author} {\bibfnamefont {D.}~\bibnamefont {van Driel}}, \bibinfo {author} {\bibfnamefont {R.}~\bibnamefont {Koch}}, \bibinfo {author} {\bibfnamefont {V.~P.~M.}\ \bibnamefont {Sietses}}, \bibinfo {author} {\bibfnamefont {S.~L. D.~t.}\ \bibnamefont {Haaf}}, \bibinfo {author} {\bibfnamefont {C.-X.}\ \bibnamefont {Liu}}, \bibinfo {author} {\bibfnamefont {F.}~\bibnamefont {Zatelli}}, \bibinfo {author} {\bibfnamefont {B.}~\bibnamefont {Roovers}}, \bibinfo {author} {\bibfnamefont {A.}~\bibnamefont {Bordin}}, \bibinfo {author} {\bibfnamefont {N.}~\bibnamefont {van Loo}}, \bibinfo {author} {\bibfnamefont {G.}~\bibnamefont {Wang}}, \bibinfo {author} {\bibfnamefont {J.~C.}\ \bibnamefont {Wolff}}, \bibinfo {author} {\bibfnamefont {G.~P.}\ \bibnamefont {Mazur}}, \bibinfo {author} {\bibfnamefont {T.}~\bibnamefont {Dvir}}, \bibinfo {author} {\bibfnamefont {I.}~\bibnamefont {Kulesh}}, \bibinfo {author} {\bibfnamefont {Q.}~\bibnamefont {Wang}}, \bibinfo {author} {\bibfnamefont {A.~M.}\
  \bibnamefont {Bozkurt}}, \bibinfo {author} {\bibfnamefont {S.}~\bibnamefont {Gazibegovic}}, \bibinfo {author} {\bibfnamefont {G.}~\bibnamefont {Badawy}}, \bibinfo {author} {\bibfnamefont {E.~P. A.~M.}\ \bibnamefont {Bakkers}}, \bibinfo {author} {\bibfnamefont {M.}~\bibnamefont {Wimmer}}, \bibinfo {author} {\bibfnamefont {S.}~\bibnamefont {Goswami}}, \bibinfo {author} {\bibfnamefont {J.~L.}\ \bibnamefont {Lado}}, \bibinfo {author} {\bibfnamefont {L.~P.}\ \bibnamefont {Kouwenhoven}},\ and\ \bibinfo {author} {\bibfnamefont {E.}~\bibnamefont {Greplova}},\ }\bibfield  {title} {\bibinfo {title} {Cross-platform autonomous control of minimal kitaev chains},\ }\href {https://doi.org/10.1103/ryll-qb42} {\bibfield  {journal} {\bibinfo  {journal} {PRX Intelligence}\ }\textbf {\bibinfo {volume} {1}},\ \bibinfo {pages} {013005} (\bibinfo {year} {2026})}\BibitemShut {NoStop}%
\end{thebibliography}

\begin{thebibliography}{12}%
\makeatletter
\providecommand \@ifxundefined [1]{%
 \@ifx{#1\undefined}
}%
\providecommand \@ifnum [1]{%
 \ifnum #1\expandafter \@firstoftwo
 \else \expandafter \@secondoftwo
 \fi
}%
\providecommand \@ifx [1]{%
 \ifx #1\expandafter \@firstoftwo
 \else \expandafter \@secondoftwo
 \fi
}%
\providecommand \natexlab [1]{#1}%
\providecommand \enquote  [1]{``#1''}%
\providecommand \bibnamefont  [1]{#1}%
\providecommand \bibfnamefont [1]{#1}%
\providecommand \citenamefont [1]{#1}%
\providecommand \href@noop [0]{\@secondoftwo}%
\providecommand \href [0]{\begingroup \@sanitize@url \@href}%
\providecommand \@href[1]{\@@startlink{#1}\@@href}%
\providecommand \@@href[1]{\endgroup#1\@@endlink}%
\providecommand \@sanitize@url [0]{\catcode `\\12\catcode `\$12\catcode `\&12\catcode `\#12\catcode `\^12\catcode `\_12\catcode `\%12\relax}%
\providecommand \@@startlink[1]{}%
\providecommand \@@endlink[0]{}%
\providecommand \url  [0]{\begingroup\@sanitize@url \@url }%
\providecommand \@url [1]{\endgroup\@href {#1}{\urlprefix }}%
\providecommand \urlprefix  [0]{URL }%
\providecommand \Eprint [0]{\href }%
\providecommand \doibase [0]{https://doi.org/}%
\providecommand \selectlanguage [0]{\@gobble}%
\providecommand \bibinfo  [0]{\@secondoftwo}%
\providecommand \bibfield  [0]{\@secondoftwo}%
\providecommand \translation [1]{[#1]}%
\providecommand \BibitemOpen [0]{}%
\providecommand \bibitemStop [0]{}%
\providecommand \bibitemNoStop [0]{.\EOS\space}%
\providecommand \EOS [0]{\spacefactor3000\relax}%
\providecommand \BibitemShut  [1]{\csname bibitem#1\endcsname}%
\let\auto@bib@innerbib\@empty
%</preamble>
\bibitem [{\citenamefont {Cuevas}\ \emph {et~al.}(1996)\citenamefont {Cuevas}, \citenamefont {Mart\'{\i}n-Rodero},\ and\ \citenamefont {Yeyati}}]{SM-Cuevas1996}%
  \BibitemOpen
  \bibfield  {author} {\bibinfo {author} {\bibfnamefont {J.~C.}\ \bibnamefont {Cuevas}}, \bibinfo {author} {\bibfnamefont {A.}~\bibnamefont {Mart\'{\i}n-Rodero}},\ and\ \bibinfo {author} {\bibfnamefont {A.~L.}\ \bibnamefont {Yeyati}},\ }\bibfield  {title} {\bibinfo {title} {Hamiltonian approach to the transport properties of superconducting quantum point contacts},\ }\href {https://doi.org/10.1103/PhysRevB.54.7366} {\bibfield  {journal} {\bibinfo  {journal} {Phys. Rev. B}\ }\textbf {\bibinfo {volume} {54}},\ \bibinfo {pages} {7366} (\bibinfo {year} {1996})}\BibitemShut {NoStop}%
\bibitem [{\citenamefont {Zazunov}\ \emph {et~al.}(2016)\citenamefont {Zazunov}, \citenamefont {Egger},\ and\ \citenamefont {Levy~Yeyati}}]{SM-Zazunov2016}%
  \BibitemOpen
  \bibfield  {author} {\bibinfo {author} {\bibfnamefont {A.}~\bibnamefont {Zazunov}}, \bibinfo {author} {\bibfnamefont {R.}~\bibnamefont {Egger}},\ and\ \bibinfo {author} {\bibfnamefont {A.}~\bibnamefont {Levy~Yeyati}},\ }\bibfield  {title} {\bibinfo {title} {Low-energy theory of transport in majorana wire junctions},\ }\href {https://doi.org/10.1103/PhysRevB.94.014502} {\bibfield  {journal} {\bibinfo  {journal} {Phys. Rev. B}\ }\textbf {\bibinfo {volume} {94}},\ \bibinfo {pages} {014502} (\bibinfo {year} {2016})}\BibitemShut {NoStop}%
\bibitem [{\citenamefont {Zazunov}\ \emph {et~al.}(2018)\citenamefont {Zazunov}, \citenamefont {Iks}, \citenamefont {Alvarado}, \citenamefont {Yeyati},\ and\ \citenamefont {Egger}}]{SM-Alvarado2018}%
  \BibitemOpen
  \bibfield  {author} {\bibinfo {author} {\bibfnamefont {A.}~\bibnamefont {Zazunov}}, \bibinfo {author} {\bibfnamefont {A.}~\bibnamefont {Iks}}, \bibinfo {author} {\bibfnamefont {M.}~\bibnamefont {Alvarado}}, \bibinfo {author} {\bibfnamefont {A.~L.}\ \bibnamefont {Yeyati}},\ and\ \bibinfo {author} {\bibfnamefont {R.}~\bibnamefont {Egger}},\ }\bibfield  {title} {\bibinfo {title} {Josephson effect in junctions of conventional and topological superconductors},\ }\href {https://doi.org/10.3762/bjnano.9.158} {\bibfield  {journal} {\bibinfo  {journal} {Beilstein Journal of Nanotechnology}\ }\textbf {\bibinfo {volume} {9}},\ \bibinfo {pages} {1659} (\bibinfo {year} {2018})}\BibitemShut {NoStop}%
\bibitem [{\citenamefont {Alvarado}\ \emph {et~al.}(2020)\citenamefont {Alvarado}, \citenamefont {Iks}, \citenamefont {Zazunov}, \citenamefont {Egger},\ and\ \citenamefont {Yeyati}}]{SM-Alvarado2020}%
  \BibitemOpen
  \bibfield  {author} {\bibinfo {author} {\bibfnamefont {M.}~\bibnamefont {Alvarado}}, \bibinfo {author} {\bibfnamefont {A.}~\bibnamefont {Iks}}, \bibinfo {author} {\bibfnamefont {A.}~\bibnamefont {Zazunov}}, \bibinfo {author} {\bibfnamefont {R.}~\bibnamefont {Egger}},\ and\ \bibinfo {author} {\bibfnamefont {A.~L.}\ \bibnamefont {Yeyati}},\ }\bibfield  {title} {\bibinfo {title} {Boundary green's function approach for spinful single-channel and multichannel majorana nanowires},\ }\href {https://doi.org/10.1103/PhysRevB.101.094511} {\bibfield  {journal} {\bibinfo  {journal} {Physical Review B}\ }\textbf {\bibinfo {volume} {101}},\ \bibinfo {pages} {094511} (\bibinfo {year} {2020})}\BibitemShut {NoStop}%
\bibitem [{\citenamefont {Alvarado}\ and\ \citenamefont {Yeyati}(2022)}]{SM-Alvarado2022}%
  \BibitemOpen
  \bibfield  {author} {\bibinfo {author} {\bibfnamefont {M.}~\bibnamefont {Alvarado}}\ and\ \bibinfo {author} {\bibfnamefont {A.~L.}\ \bibnamefont {Yeyati}},\ }\bibfield  {title} {\bibinfo {title} {{2D topological matter from a boundary Green's functions perspective: Faddeev-LeVerrier algorithm implementation}},\ }\href {https://doi.org/10.21468/SciPostPhys.13.1.009} {\bibfield  {journal} {\bibinfo  {journal} {SciPost Phys.}\ }\textbf {\bibinfo {volume} {13}},\ \bibinfo {pages} {009} (\bibinfo {year} {2022})}\BibitemShut {NoStop}%
\bibitem [{\citenamefont {Alvarado}\ \emph {et~al.}(2025)\citenamefont {Alvarado}, \citenamefont {Yeyati}, \citenamefont {Aguado},\ and\ \citenamefont {Souto}}]{SM-Alvarado2025}%
  \BibitemOpen
  \bibfield  {author} {\bibinfo {author} {\bibfnamefont {M.}~\bibnamefont {Alvarado}}, \bibinfo {author} {\bibfnamefont {A.~L.}\ \bibnamefont {Yeyati}}, \bibinfo {author} {\bibfnamefont {R.}~\bibnamefont {Aguado}},\ and\ \bibinfo {author} {\bibfnamefont {R.~S.}\ \bibnamefont {Souto}},\ }\bibfield  {title} {\bibinfo {title} {Characterizing local majorana properties using andreev states},\ }\href {https://doi.org/10.1103/1jqt-3ht5} {\bibfield  {journal} {\bibinfo  {journal} {Phys. Rev. B}\ }\textbf {\bibinfo {volume} {112}},\ \bibinfo {pages} {L241403} (\bibinfo {year} {2025})}\BibitemShut {NoStop}%
\bibitem [{\citenamefont {Alvarado}\ \emph {et~al.}(2026)\citenamefont {Alvarado}, \citenamefont {Souto}, \citenamefont {Calder\'on},\ and\ \citenamefont {Aguado}}]{SM-Alvarado2026}%
  \BibitemOpen
  \bibfield  {author} {\bibinfo {author} {\bibfnamefont {M.}~\bibnamefont {Alvarado}}, \bibinfo {author} {\bibfnamefont {R.~S.}\ \bibnamefont {Souto}}, \bibinfo {author} {\bibfnamefont {M.~J.}\ \bibnamefont {Calder\'on}},\ and\ \bibinfo {author} {\bibfnamefont {R.}~\bibnamefont {Aguado}},\ }\bibfield  {title} {\bibinfo {title} {Optimal majoranas in mesoscopic kitaev chains},\ }\href {https://doi.org/10.1103/w8f7-6cyy} {\bibfield  {journal} {\bibinfo  {journal} {Phys. Rev. B}\ }\textbf {\bibinfo {volume} {114}},\ \bibinfo {pages} {034512} (\bibinfo {year} {2026})}\BibitemShut {NoStop}%
\bibitem [{\citenamefont {Ithier}\ \emph {et~al.}(2005)\citenamefont {Ithier}, \citenamefont {Collin}, \citenamefont {Joyez}, \citenamefont {Meeson}, \citenamefont {Vion}, \citenamefont {Esteve}, \citenamefont {Chiarello}, \citenamefont {Shnirman}, \citenamefont {Makhlin}, \citenamefont {Schriefl},\ and\ \citenamefont {Sch\"on}}]{SM-Ithier2005}%
  \BibitemOpen
  \bibfield  {author} {\bibinfo {author} {\bibfnamefont {G.}~\bibnamefont {Ithier}}, \bibinfo {author} {\bibfnamefont {E.}~\bibnamefont {Collin}}, \bibinfo {author} {\bibfnamefont {P.}~\bibnamefont {Joyez}}, \bibinfo {author} {\bibfnamefont {P.~J.}\ \bibnamefont {Meeson}}, \bibinfo {author} {\bibfnamefont {D.}~\bibnamefont {Vion}}, \bibinfo {author} {\bibfnamefont {D.}~\bibnamefont {Esteve}}, \bibinfo {author} {\bibfnamefont {F.}~\bibnamefont {Chiarello}}, \bibinfo {author} {\bibfnamefont {A.}~\bibnamefont {Shnirman}}, \bibinfo {author} {\bibfnamefont {Y.}~\bibnamefont {Makhlin}}, \bibinfo {author} {\bibfnamefont {J.}~\bibnamefont {Schriefl}},\ and\ \bibinfo {author} {\bibfnamefont {G.}~\bibnamefont {Sch\"on}},\ }\bibfield  {title} {\bibinfo {title} {Decoherence in a superconducting quantum bit circuit},\ }\href {https://doi.org/10.1103/PhysRevB.72.134519} {\bibfield  {journal} {\bibinfo  {journal} {Phys. Rev. B}\ }\textbf {\bibinfo {volume} {72}},\ \bibinfo {pages} {134519} (\bibinfo {year}
  {2005})}\BibitemShut {NoStop}%
\bibitem [{\citenamefont {Paladino}\ \emph {et~al.}(2014)\citenamefont {Paladino}, \citenamefont {Galperin}, \citenamefont {Falci},\ and\ \citenamefont {Altshuler}}]{SM-RevModPhys.86.361}%
  \BibitemOpen
  \bibfield  {author} {\bibinfo {author} {\bibfnamefont {E.}~\bibnamefont {Paladino}}, \bibinfo {author} {\bibfnamefont {Y.~M.}\ \bibnamefont {Galperin}}, \bibinfo {author} {\bibfnamefont {G.}~\bibnamefont {Falci}},\ and\ \bibinfo {author} {\bibfnamefont {B.~L.}\ \bibnamefont {Altshuler}},\ }\bibfield  {title} {\bibinfo {title} {$1/f$ noise: Implications for solid-state quantum information},\ }\href {https://doi.org/10.1103/RevModPhys.86.361} {\bibfield  {journal} {\bibinfo  {journal} {Rev. Mod. Phys.}\ }\textbf {\bibinfo {volume} {86}},\ \bibinfo {pages} {361} (\bibinfo {year} {2014})}\BibitemShut {NoStop}%
\bibitem [{\citenamefont {Kitaev}(2001)}]{SM-Kitaev2001}%
  \BibitemOpen
  \bibfield  {author} {\bibinfo {author} {\bibfnamefont {A.~Y.}\ \bibnamefont {Kitaev}},\ }\bibfield  {title} {\bibinfo {title} {Unpaired majorana fermions in quantum wires},\ }\href {https://doi.org/10.1070/1063-7869/44/10S/S29} {\bibfield  {journal} {\bibinfo  {journal} {Physics-Uspekhi}\ }\textbf {\bibinfo {volume} {44}},\ \bibinfo {pages} {131} (\bibinfo {year} {2001})}\BibitemShut {NoStop}%
\bibitem [{\citenamefont {Deb}(2000)}]{SM-Deb2000}%
  \BibitemOpen
  \bibfield  {author} {\bibinfo {author} {\bibfnamefont {K.}~\bibnamefont {Deb}},\ }\bibfield  {title} {\bibinfo {title} {An efficient constraint handling method for genetic algorithms},\ }\href {https://doi.org/10.1016/S0045-7825(99)00389-8} {\bibfield  {journal} {\bibinfo  {journal} {Computer methods in applied mechanics and engineering}\ }\textbf {\bibinfo {volume} {186}},\ \bibinfo {pages} {311} (\bibinfo {year} {2000})}\BibitemShut {NoStop}%
\bibitem [{\citenamefont {Hansen}(2016)}]{SM-Hansen2016}%
  \BibitemOpen
  \bibfield  {author} {\bibinfo {author} {\bibfnamefont {N.}~\bibnamefont {Hansen}},\ }\bibfield  {title} {\bibinfo {title} {The cma evolution strategy: A tutorial},\ }\href {https://arxiv.org/abs/1604.00772} {\bibfield  {journal} {\bibinfo  {journal} {arXiv preprint arXiv:1604.00772}\ } (\bibinfo {year} {2016})}\BibitemShut {NoStop}%
\end{thebibliography}

\providecommand{\noopsort}[1]{}\providecommand{\singleletter}[1]{#1}%

\endgroup
\pagebreak
\clearpage

%%%%%%%%%%%%%%%%%%%%%%%%%%%%%%%%%%%%%

\begingroup
\counterwithout{equation}{section}
\setcounter{section}{0}
\setcounter{subsection}{0}
\setcounter{subsubsection}{0}
\setcounter{equation}{0}
\setcounter{figure}{0}
\setcounter{table}{0}

\renewcommand{\theequation}{S\arabic{equation}}
\renewcommand{\thefigure}{S\arabic{figure}}
\renewcommand{\thetable}{S\arabic{table}}

\makeatletter
\renewcommand{\p@subsection}{}
\renewcommand{\p@subsubsection}{}
\makeatother

\onecolumngrid
\vspace{\columnsep}
\section*{Supplemental Material to ``Optimizing Majorana parity qubits in hybrid quantum-dot-based Kitaev chains''}
\vspace{\columnsep}

\section{Microscopic Hamiltonian}\label{sec:SM_microscopic_model}

To make this Supplemental Material self-contained, we briefly summarize the microscopic Hamiltonian of the hybrid quantum-dot array and the boundary Green's function (bGF) formalism used to integrate out the proximitized superconducting (SC) segments. Following Sec.~II of the main text, the total microscopic Hamiltonian of an isolated spinful chain formed by quantum-dots (QDs, odd sites) coupled through proximitized semiconductor-superconductor segments (even sites) reads $h_{kc} = h_0 + h_T + h_S$, where the local chain contribution is given by
\be 
h_0 = \sum_{i=1}^L \sum_\sigma (\mu_i + s_\sigma V_{z,i}) \, \hat{n}_{i,\sigma} \, , 
\ee 
where $\mu_{i}$ is the local chemical potential (specifically, $\mu_{2j-1}$ on the QDs and $\mu_{2j} \equiv \mu_{s,j}$ on the proximitized segments) and $V_{z,i} = \mu_B g_i B/2$ is the site-dependent Zeeman energy along the $z$-axis ($s_{\up, \dw} = \pm 1$). The tunneling contribution $h_T = h_t + h_t^{so}$ includes spin-conserving and spin-orbit-induced spin-flip terms parameterized by the hopping strength $t_i$ and the SOC angle $\theta_i$:
\be
h_t = \sum_{i=1}^{L-1}\sum_\sigma t_i \cos \left(\frac{\theta_i}{2}\right) c_{i+1,\sigma}^\dagger c_{i,\sigma} + \mathrm{H.c.} \, , \qquad h_t^{so} = \sum_{i=1}^{L-1}\sum_\sigma t_i \, s_\sigma \sin\left(\frac{\theta_i}{2}\right)  c_{i+1,\sigma}^\dagger c_{i,\bar{\sigma}} + \mathrm{H.c.} \, .
\ee
The superconducting lead contribution $h_S = h_{s,0} + h_{s,T}$ describes the grounded BCS leads coupled via $t_{s,i}$ to the even sites of the chain, generating an effective hybridization rate $\Gamma_{s,i} = t_{s,i}^2 / D_{s,i}$:
\be 
h_{s,0} = \sum_{i=2j}^{L-1} \sum_k \sum_\sigma \xi_{i,k} \, d_{k\sigma}^\dagger d_{k\sigma} + \Delta_i \, d_{k\up}^\dagger d_{-k\dw}^\dagger + \mathrm{H.c.} \, , \qquad h_{s,T} = \sum_{i=2j}^{L-1} \sum_k \sum_\sigma t_{s,i} \, c_{i,\sigma}^\dagger d_{k,\sigma} + \mathrm{H.c.} \, .
\ee 
Employing the bGF formalism~\cite{SM-Cuevas1996, SM-Zazunov2016, SM-Alvarado2018, SM-Alvarado2020, SM-Alvarado2022, SM-Alvarado2025, SM-Alvarado2026}, we integrate out the hybrid regions up to second order in perturbation theory $\mathcal{O}(t^2)$ for the homogeneous case (equivalent QDs and hybrid sites). In the $4\times 4$ Nambu basis (hat notation) $\hat{\Psi}_j = (\psi_{j,\up}, \psi_{j,\up}^\dagger, \psi_{j,\dw}, \psi_{j,\dw}^\dagger)^T$, the advanced bGF of a semi-infinite quasi-1D SC lead in the wide-band limit ($D_s \gg \omega, \Delta$) reads:
\be
\hat{\mathcal{G}}_s(\omega) = -\frac{\omega\,\sigma_0\tau_0 - \Delta\,\sigma_y\tau_y}{D_s\sqrt{\Delta^2 - \omega^2}} \, ,
\ee
with Pauli matrices $\sigma_\mu$ and $\tau_\mu$ acting in spin and electron-hole space, respectively.
Integrating out the SC lead via $\hat{h}_{s,T} = t_s\,\sigma_0\tau_z$ dresses each even hybrid site ($\hat{h}_{0,s} = \mu_s\,\sigma_0\tau_z + V_{z,s}\,\sigma_z\tau_z$) with the lead self-energy $\hat{\Sigma}_s(\omega) = \hat{h}_{s,T}\,\hat{\mathcal{G}}_s(\omega)\,\hat{h}_{s,T}^\dagger$, yielding the isolated hybrid bGF $\hat{\mathcal{G}}_h(\omega) = [\omega\hat{\mathbb{I}} - \hat{h}_{0,s} - \hat{\Sigma}_s(\omega)]^{-1}$ given in Ref.~\cite{SM-Alvarado2026}. 

Coupling the adjacent QDs via $\hat{h}_T = t\cos(\theta/2)\,\sigma_0\tau_z - i\,t\sin(\theta/2)\,\sigma_y\tau_z$ and evaluating the second-order self-energies in the static limit ($\omega \to 0$) yields both the local QD renormalizations $\hat{\Sigma}_{0,L}^{(2)} = \hat{h}_T \, \hat{\mathcal{G}}_h(0) \, \hat{h}_T^\dagger$ and $\hat{\Sigma}_{0,R}^{(2)} = \hat{h}_T^\dagger \, \hat{\mathcal{G}}_h(0) \, \hat{h}_T$, and the effective inter-dot couplings $\hat{\Sigma}_{LR}^{(2)} = \hat{h}_T \, \hat{\mathcal{G}}_h(0) \, \hat{h}_T$ and $\hat{\Sigma}_{RL}^{(2)} = \hat{h}_T^\dagger \, \hat{\mathcal{G}}_h(0) \, \hat{h}_T^\dagger$, which take the exact analytical forms derived in Ref.~\cite{SM-Alvarado2026}: 
\begin{subequations}
\bea
\hat{\Sigma}^{(2)}_{0,L/R} &=& \frac{t^2}{\Lambda_s} \bmat
  -(\mu_s - V_{z,s}\cos(\theta)) & 0 & \pm V_{z,s} \sin(\theta) & \Gamma_s \\
  0 & (\mu_s - V_{z,s}\cos(\theta)) & -\Gamma_s & \mp V_{z,s} \sin(\theta) \\
  \pm V_{z,s} \sin(\theta) & -\Gamma_s & -(\mu_s + V_{z,s}\cos(\theta)) & 0 \\
  \Gamma_s & \mp V_{z,s} \sin(\theta) & 0 & (\mu_s + V_{z,s}\cos(\theta)) 
  \emat \, , \label{eq:self_energies_local} \\[4mm] 
\hat{\Sigma}^{(2)}_{LR/RL} &=& \frac{t^2}{\Lambda_s} \bmat
  (V_{z,s} - \mu_s \cos(\theta)) & \pm \Gamma_s \sin(\theta) & \pm \mu_s \sin(\theta) & \Gamma_s \cos(\theta) \\
  \mp \Gamma_s \sin(\theta) & -(V_{z,s} - \mu_s \cos(\theta)) & -\Gamma_s \cos(\theta) & \mp \mu_s \sin(\theta) \\
  \mp \mu_s \sin(\theta) & -\Gamma_s \cos(\theta) & -(V_{z,s} + \mu_s \cos(\theta)) & \pm \Gamma_s \sin(\theta) \\
  \Gamma_s \cos(\theta) & \pm \mu_s \sin(\theta) & \mp \Gamma_s \sin(\theta) & (V_{z,s} + \mu_s \cos(\theta)) 
  \emat \, , \label{eq:self_energies_nonlocal}
\eea 
\end{subequations}
where $\Lambda_s = \Gamma_s^2 + \mu_s^2 - V_{z,s}^2$ is the characteristic cotunneling denominator of the intra-chain hybrid segment. Projecting these static self-energies onto the adjacent QD operators directly yields the effective low-energy chain Hamiltonian in Eqs.~(4) and (5) and the microscopic parameter definitions in Table~I of the main text. 

To determine the analytical condition for Majorana sweet spots, we first impose equal ECT and CAR amplitudes in the low-energy spin-down sector ($|t_\dw| = |\Delta_p|$) from Eq.~\eqref{eq:self_energies_nonlocal}, directly fixing the hybrid chemical potential $|\mu_s\cos(\theta) + V_{z,s}| = \Gamma_s\sin(\theta)$ and giving Eq.~(6b) of the main text. Substituting $\mu_s = \bar{\mu}_s^\pm$ into the effective QD resonance condition including renormalization effects from Eq.~\eqref{eq:self_energies_local}, $\epsilon_\dw = \mu - V_z + \delta\epsilon_\dw = 0$, yields $\bar{\mu}^\pm = V_z - \delta\epsilon_\dw(\bar{\mu}_s^\pm)$, which is Eq.~(6a) of the main text.

Finally, replacing $\{t, \mu_s, V_{z,s}, \Gamma_s\} \to \{t_c, \mu_c, V_{z,c}, \Gamma_c\}$ and incorporating the superconducting phase drops $(\phi, \chi)$ analogously yields the coupler-induced boundary Hamiltonian $H_0^c(\phi,\chi)$ and inter-chain coupling $H_T^c(\phi,\chi)$ in Eqs.~(13) and (14) of the main text.

\section{Low-Energy Projection}\label{sec:SM_SW_projection}

In this section we project the effective two-site microscopic chain of Sec.~\ref{sec:SM_microscopic_model} onto its minimal low-energy fermion-parity subspaces. In Sec.~\ref{sec:SM_SW_states} we carry out a single-step Schrieffer-Wolff (SW) transformation to obtain the dressed parity eigenstates and energies, and in Sec.~\ref{sec:SM_MP_spinful} we evaluate their spin-resolved local boundary amplitudes and Majorana polarization (MP).

\subsection{Single-step SW projection and parity eigenstates}\label{sec:SM_SW_states}

Starting from the effective low-energy Hamiltonian of an isolated two-site chain obtained in Sec.~\ref{sec:SM_microscopic_model} [Eqs.~(4) and (5) of the main text], we follow App.~A of the main text and decompose its $16$-dimensional Fock space into two decoupled $8$-dimensional fermion-parity sectors $\nu = \{e, o\}$, spanned by the ordered bases [Eqs.~(A2a) and (A2b) of the main text]:
\begin{subequations}
\bea 
\mathcal{B}_e &=& \{\ket{0,0}, \ket{\dw,\dw}, \ket{\up\dw,0}, \ket{0,\up\dw}, \ket{\dw,\up}, \ket{\up,\dw}, \ket{\up,\up}, \ket{\up\dw,\up\dw}\} \, , \\[2mm]
\mathcal{B}_o &=& \{\ket{\dw,0}, \ket{0,\dw}, \ket{\dw,\up\dw}, \ket{\up\dw,\dw}, \ket{0,\up}, \ket{\up,0}, \ket{\up,\up\dw}, \ket{\up\dw,\up}\} \, .
\eea 
\end{subequations}
In this ordered parity basis, the full $8\times 8$ parity Hamiltonians are given by
\begin{subequations}
\bea \label{eq:H_even_8x8}
\mathcal{H}_{\mathrm{even}} &=& \begin{pmatrix}
0 & \Delta_{p} & \Delta_{s} & \Delta_{s} & -\Delta_{x} & \Delta_{x} & \Delta_{p} & 0 \\
\Delta_{p} & 2\epsilon_{\dw} & -\alpha & -\alpha & -V_{y} & V_{y} & 0 & -\Delta_{p} \\
\Delta_{s} & -\alpha & \epsilon_{\dw}+\epsilon_{\up} & 0 & -t_{\up} & t_{\dw} & -\alpha & \Delta_{s} \\
\Delta_{s} & -\alpha & 0 & \epsilon_{\dw}+\epsilon_{\up} & -t_{\dw} & t_{\up} & -\alpha & \Delta_{s} \\
-\Delta_{x} & -V_{y} & -t_{\up} & -t_{\dw} & \epsilon_{\dw}+\epsilon_{\up} & 0 & V_{y} & \Delta_{x} \\
\Delta_{x} & V_{y} & t_{\dw} & t_{\up} & 0 & \epsilon_{\dw}+\epsilon_{\up} & -V_{y} & -\Delta_{x} \\
\Delta_{p} & 0 & -\alpha & -\alpha & V_{y} & -V_{y} & 2\epsilon_{\up} & -\Delta_{p} \\
0 & -\Delta_{p} & \Delta_{s} & \Delta_{s} & \Delta_{x} & -\Delta_{x} & -\Delta_{p} & 2(\epsilon_{\dw}+\epsilon_{\up})
\end{pmatrix} \, , \\[4mm] 
\label{eq:H_odd_8x8}
\mathcal{H}_{\mathrm{odd}} &=& \begin{pmatrix}
\epsilon_{\dw} & t_{\dw} & \Delta_{s} & -\Delta_{x} & -\alpha & V_{y} & 0 & -\Delta_{p} \\
t_{\dw} & \epsilon_{\dw} & -\Delta_{x} & \Delta_{s} & -V_{y} & \alpha & \Delta_{p} & 0 \\
\Delta_{s} & -\Delta_{x} & 2\epsilon_{\dw}+\epsilon_{\up} & -t_{\up} & -\Delta_{p} & 0 & V_{y} & \alpha \\
-\Delta_{x} & \Delta_{s} & -t_{\up} & 2\epsilon_{\dw}+\epsilon_{\up} & 0 & \Delta_{p} & -\alpha & -V_{y} \\
-\alpha & -V_{y} & -\Delta_{p} & 0 & \epsilon_{\up} & t_{\up} & -\Delta_{x} & \Delta_{s} \\
V_{y} & \alpha & 0 & \Delta_{p} & t_{\up} & \epsilon_{\up} & \Delta_{s} & -\Delta_{x} \\
0 & \Delta_{p} & V_{y} & -\alpha & -\Delta_{x} & \Delta_{s} & \epsilon_{\dw}+2\epsilon_{\up} & -t_{\dw} \\
-\Delta_{p} & 0 & \alpha & -V_{y} & \Delta_{s} & -\Delta_{x} & -t_{\dw} & \epsilon_{\dw}+2\epsilon_{\up}
\end{pmatrix}.
\eea
\end{subequations}
In the Zeeman-dominated topological regime ($|\epsilon_\up| \gg |\epsilon_\dw|$), the first two states of each parity basis define the minimal $2\times 2$ low-energy subspace $P$ ($\mathcal{B}_{\nu}^{\mathrm{SW}}$ in App.~A), whereas the remaining six span the high-energy subspace $Q$. Because single-particle spin-up excitations and local double occupancies lie at comparable energies ($\epsilon_\up + \epsilon_\dw \sim \epsilon_\up$), standard cascaded projections fail to treat them on an equal footing. We therefore perform a single-step Schrieffer-Wolff (SW) transformation that projects each parity block onto $P$ while integrating out $Q$ simultaneously. Partitioning the Hamiltonian as $H = H_0 + \lambda V$, the effective $2\times 2$ matrix elements up to second order, $\mathcal{O}(\lambda^2)$, yield $\mathcal{H}_{\mathrm{even}}^{(2)}$ and $\mathcal{H}_{\mathrm{odd}}^{(2)}$ in Eqs.~(A1a) and (A1b) of the main text via
\be \label{eq:H_SW}
\bra{m} \mathcal{H}_\nu^{(2)} \ket{m'} = E_m \delta_{mm'} + \lambda \bra{m} V \ket{m'} + \frac{\lambda^2}{2} \sum_{l \in Q} \bra{m} V \ket{l} \bra{l} V \ket{m'} \left( \frac{1}{E_m - E_l} + \frac{1}{E_{m'} - E_l} \right),
\ee
where $E_m$ are the unperturbed diagonal energies and $V$ collects all off-diagonal couplings. Simultaneously, the first-order dressing matrices $\ket{\Psi_{\nu}} \approx \mathcal{T}^{(1)}_\nu (u_\nu,\, v_\nu )^T$ mapping the low-energy coordinates back to the full $8$-dimensional parity sector [$\mathcal{T}_{e/o}$ in Eqs.~(A3a) and (A3b) of the main text] are generated by
\be 
\bra{l} \mathcal{T}^{(1)}_\nu \ket{m} = \lambda \frac{\bra{l} V \ket{m}}{E_m - E_l}, \quad \text{for } l \in Q, \, m \in P,
\ee
while the $2\times 2$ block within $P$ is simply the identity ($\bra{m}\mathcal{T}^{(1)}_\nu\ket{m'} = \delta_{mm'}$ for $m, m' \in P$). 

Retaining $\mathcal{H}_{\nu}^{(2)}$ to second order captures the level repulsion governing the parity energies, while truncating $\mathcal{T}_{\nu}^{(1)}$ to first order preserves the leading fractional transport and anomalous phase shifts. Diagonalizing each effective $2\times 2$ parity block yields the exact eigenvalues
\be \label{eq:exact_root}
\mathcal{E}_{\pm} = \frac{h_{11} + h_{22}}{2} \pm \frac{1}{2}\sqrt{(h_{11} - h_{22})^2 + 4|h_{12}|^2} \, .
\ee
Preserving the unexpanded square root is essential to accurately describe the low-energy spectrum near the Majorana sweet spot ($\epsilon_\dw \to 0$), where the bare even-sector states in $\mathcal{B}^{\mathrm{SW}}_e$ become degenerate ($h_{11}^e \approx h_{22}^e$). In the off-resonant perturbative regime ($\epsilon_\dw \gg \Delta_p$, where $|h_{12}^e| \ll |h_{11}^e - h_{22}^e|$), expanding Eq.~\eqref{eq:exact_root} yields the even-parity ground-state energy [Eq.~(8a) of the main text]:
\be 
\mathcal{E}_{e}^{(2)} = h_{11}^{e} - \frac{|h_{12}^{e}|^2}{h_{22}^{e}-h_{11}^{e}} \approx - \frac{\Delta_{p}^{2}(\epsilon_{\dw}+\epsilon_{\up})}{2\epsilon_{\dw}\epsilon_{\up}} - \frac{2(\Delta_{s}^{2}+\Delta_{x}^{2})}{\epsilon_{\dw}+\epsilon_{\up}} \, ,
\ee
where the vacuum is dressed by virtual $p$-wave ($\Delta_p$) and local/extended $s$-wave ($\Delta_s, \Delta_x$) pairing fluctuations, which scale as $\mathcal{O}(t^4)$ since all effective couplings in Table~I of the main text are $\mathcal{O}(t^2)$.

Conversely, the odd-parity sector is diagonally degenerate ($h_{11}^{o} = h_{22}^{o}$), so its eigenvalues follow directly as $\mathcal{E}_o = h_{11}^{o} \pm h_{12}^{o}$. On the positive sweet-spot branch ($\mu_s = \bar{\mu}_s^+$, where $t_{\dw} = -\Delta_p < 0$ and $h_{12}^o < 0$), the ground state is the symmetric superposition [Eq.~(8b) of the main text]:
\be 
\mathcal{E}_{o}^{(2)} = h_{11}^o + h_{12}^o \approx \epsilon_{\dw} + t_{\dw} - \frac{\Delta_{p}^{2}}{2\epsilon_{\up}} - \frac{(\Delta_{s}-\Delta_{x})^{2}}{\epsilon_{\dw}+\epsilon_{\up}} + \frac{(\alpha+V_{y})^{2}}{\epsilon_{\dw}-\epsilon_{\up}}.
\ee
Beyond its bare spin-down energy $\mu - V_z$, the unpaired quasiparticle acquires a leading $\mathcal{O}(t^2)$ shift from local renormalization and direct elastic cotunneling ($\delta\epsilon_\dw + t_\dw$, with $t_{\dw} < 0$), together with high-energy $\mathcal{O}(t^4)$ virtual dressings from spin-up triplet pairing ($\Delta_p$), interfering local/extended $s$-wave pairing ($\Delta_s - \Delta_x$), and spin-flip processes ($\alpha + V_y$). Retaining these asymmetric $\mathcal{O}(t^4)$ self-energy shifts in the unperturbed parity splitting $\mathcal{E} = (\mathcal{E}_{oo} - \mathcal{E}_{ee})/2 = \mathcal{E}_o - \mathcal{E}_e$ is essential to accurately track the sweet-spot degeneracy between parity sectors.

To track the exact level repulsion of the $2\times 2$ formulation across the chain resonance ($\epsilon_\dw \to 0$), we parameterize the dressed eigenstates directly in terms of the unnormalized low-energy coordinates $(u_\nu, v_\nu)^T$ obtained from diagonalizing $\mathcal{H}_\nu^{(2)}$ [Eqs.~(A1a) and (A1b) of the main text], mapped back to the full $8$-dimensional parity subspace via the first-order dressing matrices $\mathcal{T}^{(1)}_\nu$ [Eqs.~(A3a) and (A3b) of the main text].
Fixing the global phase gauge $u_\nu > 0$, the ground-state branch of each $2\times 2$ block imposes $\operatorname{sgn}(v_\nu) = -\operatorname{sgn}(h_{12}^\nu)$. On the positive sweet-spot branch ($\bar{\mu}^+, \bar{\mu}_s^+$), where $h_{12}^e \approx \Delta_p > 0$ and $h_{12}^o \approx t_{\dw} < 0$, this uniquely determines $v_e < 0$ and $v_o > 0$, smoothly connecting the off-resonant perturbative regime---where $(u_e, v_e)^T \propto (1, -\Delta_p/2\epsilon_{\dw})^T$ and $(u_o, v_o)^T \propto (1, 1)^T$---to the resonant topological limit $(u_e, v_e)^T \propto (1, -1)^T$ and $(u_o, v_o)^T \propto (1, 1)^T$.

In Secs.~\ref{sec:SM_MP_spinful} and \ref{sec:SM_parity_qubit}, we denote by $\ket{\hat{\Psi}_\nu}$ the embedding of the unnormalized $8$-dimensional vectors $\ket{\Psi_\nu} = \mathcal{T}_\nu (u_\nu, v_\nu)^T$ into the full $16$-dimensional Fock space of a single chain, with squared norm $\mathcal{N}_\nu^2 = \braket{\Psi_\nu|\Psi_\nu}$.

\subsection{Spin-resolved boundary amplitudes and Majorana polarization}\label{sec:SM_MP_spinful}

To express both the MP and the inter-chain Josephson potentials in terms of physical local boundary observables, we introduce the normalized spin-resolved particle and hole transition amplitudes on dot $i$ for the SW eigenstates $\ket{\hat{\Psi}_\nu}$:
\be \label{eq:SM_ab_spin}
a_{i,\sigma} = \frac{\tilde{a}_{i,\sigma}}{\mathcal{N}_e \mathcal{N}_o} = \frac{\bra{\hat{\Psi}_o} c_{i,\sigma} \ket{\hat{\Psi}_e}}{\mathcal{N}_e \mathcal{N}_o} \, , \qquad
b_{i,\sigma} = \frac{\tilde{b}_{i,\sigma}}{\mathcal{N}_e \mathcal{N}_o} = \frac{\bra{\hat{\Psi}_o} c_{i,\sigma}^\dagger \ket{\hat{\Psi}_e}}{\mathcal{N}_e \mathcal{N}_o} \, ,
\ee
which are real for the real single-chain Hamiltonians of Sec.~\ref{sec:SM_SW_states}, together with the corresponding local Majorana amplitudes $w_{i,\sigma} = a_{i,\sigma} + b_{i,\sigma}$ and $z_{i,\sigma} = a_{i,\sigma} - b_{i,\sigma}$. Each site $i$ and spin channel $\sigma$ is then characterized by three physical local observables: the local spectral weight $W_{i,\sigma} = a_{i,\sigma}^2 + b_{i,\sigma}^2 = (w_{i,\sigma}^2 + z_{i,\sigma}^2)/2$, the local BCS quasiparticle charge $q_{i,\sigma} = b_{i,\sigma}^2 - a_{i,\sigma}^2 = -w_{i,\sigma} z_{i,\sigma}$, and the spin-resolved local Majorana polarization of Eq.~(26) of the main text,
\be\label{eq:SM_MP}
    \mathcal{P}_{i,\sigma} = \frac{w_{i,\sigma}^2 - z_{i,\sigma}^2}{w_{i,\sigma}^2 + z_{i,\sigma}^2} = \frac{2 a_{i,\sigma} b_{i,\sigma}}{a_{i,\sigma}^2 + b_{i,\sigma}^2} \, ,
\ee
which is insensitive to the normalization or on the signs of the two states. By elementary algebra, these three observables obey the exact identity for each spin channel
\be\label{eq:SM_MP_id}
\mathcal{P}_{i,\sigma}^2 + \left(\frac{q_{i,\sigma}}{W_{i,\sigma}}\right)^2 = 1 \quad \Longleftrightarrow \quad q_{i,\sigma} = \sgn(q_{i,\sigma})\, W_{i,\sigma} \sqrt{1 - \mathcal{P}_{i,\sigma}^2} \, ,
\ee

For homogeneous two-site chains ($\mu_i = \mu$, $V_{z,i} = V_{z}$), the diagonal degeneracy of the odd-parity block ($h_{11}^o = h_{22}^o$) holds throughout the entire parameter space. Fixing the gauge $u_o = 1$ therefore enforces the exact condition $v_o = s_o \equiv -\sgn(h_{12}^o) = \pm 1$ ($s_o = +1$ on the positive sweet-spot branch $\bar{\mu}_s^+$ and $s_o = -1$ on $\bar{\mu}_s^-$). Because the spin-flip terms ($\alpha, V_y$) simultaneously invert spin and spatial parity between dots $1$ and $2$ in a minimal chain, the single-chain amplitudes at the two ends have opposite spatial parity in the two spin channels:
\be \label{eq:SM_end_locking}
a_{2,\dw} = -s_o a_{1,\dw} \, , \qquad b_{2,\dw} = +s_o b_{1,\dw} \, , \qquad a_{2, \up} = +s_o a_{1,\up} \, , \qquad b_{2,\up} = -s_o b_{1,\up} \, .
\ee
Consequently, $W_{2,\sigma} = W_{1,\sigma} \equiv W_\sigma$, $q_{2,\sigma} = q_{1,\sigma} \equiv q_\sigma$, and $\mathcal{P}_{2,\sigma} = -\mathcal{P}_{1,\sigma}$, whereas the total spin-summed local Majorana polarization on dot~$1$ combines both channels as
\be \label{eq:SM_total_MP}
\mathcal{P}_1 = \frac{2(a_{1,\dw} b_{1,\dw} + a_{1,\up} b_{1,\up})}{(a_{1,\dw}^2 + b_{1,\dw}^2) + (a_{1,\up}^2 + b_{1,\up}^2)} = \frac{W_\dw \mathcal{P}_{1,\dw} + W_\up \mathcal{P}_{1,\up}}{W_\dw + W_\up} \, .
\ee
Evaluating Eq.~\eqref{eq:SM_ab_spin} with the first-order SW dressing matrices $\mathcal{T}^{(1)}_{e/o}$ [Eqs.~(A3a) and (A3b) of the main text] yields the unnormalized amplitudes in the low-energy spin-down sector up to $\mathcal{O}(\lambda^2)$ and the virtual spin-up sector to leading order $\mathcal{O}(\lambda^1)$, for arbitrary $(u_e, v_e)$:
\begin{subequations}\label{eq:SM_spin_amplitudes}
\begin{align}
\tilde{b}_{1,\dw} &= u_e \left[ 1 + \frac{\Delta_p^2}{4\epsilon_{\up}^2} + \frac{(\Delta_s - s_o \Delta_x)^2}{(\epsilon_{\dw} + \epsilon_{\up})^2} \right] + v_e \frac{(\Delta_s - s_o \Delta_x)(\alpha + s_o V_y)}{\epsilon_{\dw}^2 - \epsilon_{\up}^2} \, , \\[2mm]
\tilde{a}_{1,\dw} &= s_o v_e \left[ 1 + \frac{\Delta_p^2}{4\epsilon_{\up}^2} + \frac{(\alpha + s_o V_y)^2}{(\epsilon_{\dw} - \epsilon_{\up})^2} \right] + s_o u_e \frac{(\Delta_s - s_o \Delta_x)(\alpha + s_o V_y)}{\epsilon_{\dw}^2 - \epsilon_{\up}^2} \, , \\[2mm]
\tilde{b}_{1,\up} &= s_o u_e \frac{\alpha + s_o V_y}{\epsilon_{\dw} - \epsilon_{\up}} - s_o v_e \frac{\Delta_s - s_o \Delta_x}{\epsilon_{\dw} + \epsilon_{\up}} \, , \\[2mm]
\tilde{a}_{1,\up} &= -u_e \frac{\Delta_s + s_o \Delta_x}{\epsilon_{\dw} + \epsilon_{\up}} - v_e \frac{\alpha - s_o V_y}{\epsilon_{\dw} - \epsilon_{\up}} \, .
\end{align}
\end{subequations}
Eqs.~\eqref{eq:SM_spin_amplitudes} satisfy the local spectral-weight sum rule $W_\dw + W_\up = 1/2 + \mathcal{O}(\lambda^4)$ for arbitrary $(u_e, v_e)$ when including the norms $\mathcal{N}_e^2 \mathcal{N}_o^2$.

Two limiting regimes follow directly from Eqs.~\eqref{eq:SM_spin_amplitudes}. First, in the off-resonant perturbative regime ($\epsilon_\dw \gg \Delta_p$, where $u_e = 1$ and $v_e = -\Delta_p / 2\epsilon_\dw$ on the positive branch $s_o = +1$), the spin-down polarization [Eq.~(26) of the main text] reproduces Eq.~(27) of the main text:
\be \label{eq:SM_MP_offres}
\mathcal{P}_{1/2,\dw} = \mp \frac{\Delta_p}{\epsilon_\dw} \pm \frac{2(\Delta_s - \Delta_x)(\alpha + V_y)}{\epsilon_\dw^2 - \epsilon_\up^2} + \mathcal{O}(\lambda^3) \, .
\ee
Meanwhile, the virtual spin-up channel contributes $W_\up \mathcal{P}_{1,\up} = -(\Delta_s + \Delta_x)(\alpha + V_y)/(\epsilon_\dw^2 - \epsilon_\up^2)$, so that the spin-summed polarization of Eq.~\eqref{eq:SM_total_MP} reads
\be 
\mathcal{P}_{1/2} = \mp\frac{\Delta_p}{\epsilon_\dw} \mp \frac{4\Delta_x(\alpha + V_y)}{\epsilon_\dw^2 - \epsilon_\up^2} + \mathcal{O}(\lambda^3) \, .
\ee

Second, at the Majorana sweet spot ($u_e = 1$, $v_e = -1$), the virtual spin-up amplitudes separate into same-parity ($c_+$) and opposite-parity ($c_-$) Majorana components,
\be \label{eq:SM_c_pm}
c_+ = \frac{V_y}{\epsilon_{\dw} - \epsilon_{\up}} + \frac{\Delta_s}{\epsilon_{\dw} + \epsilon_{\up}} \, , \qquad c_- = \frac{\alpha}{\epsilon_{\dw} - \epsilon_{\up}} - \frac{\Delta_x}{\epsilon_{\dw} + \epsilon_{\up}} \, ,
\ee
giving $W_\up \mathcal{P}_{1,\up} = (c_-^2 - c_+^2)/2 + \mathcal{O}(\lambda^4)$. While the low-energy spin-down sector remains perfectly polarized up to fourth order $|\mathcal{P}_{1,\dw}| = 1 + \mathcal{O}(\lambda^4)$, the opposite-parity nonlocal spin-up contribution ($c_-$) degrades the total Majorana polarization to
\be \label{eq:SM_MP_SS}
|\mathcal{P}_1| = 1 - 2 c_-^2 + \mathcal{O}(\lambda^4) = 1 - 2\left(\frac{\alpha}{\epsilon_{\dw} - \epsilon_{\up}} - \frac{\Delta_x}{\epsilon_{\dw} + \epsilon_{\up}}\right)^2 + \mathcal{O}(\lambda^4) \, .
\ee

\section{Effective Josephson Potentials}\label{sec:SM_parity_qubit}

Here we derive the effective inter-chain Josephson potentials entering the parity-qubit Hamiltonians of the main text directly in terms of the local boundary observables of Sec.~\ref{sec:SM_MP_spinful}. We treat direct tunnel coupling in Sec.~\ref{sec:SM_direct_coupling}, generalize the derivation to a proximitized hybrid coupler in Sec.~\ref{sec:SM_hybrid_coupler}, and extend the exact factorization to chains of arbitrary length $N$ in Sec.~\ref{sec:SM_arbitrary_N}.

\subsection{Direct tunnel coupling}\label{sec:SM_direct_coupling}

To derive the effective Josephson couplings entering the parity-qubit Hamiltonians $V_{\mathrm{even}}^{JJ}$ and $V_{\mathrm{odd}}^{JJ}$ [Eqs.~(9) and (11) of the main text], we construct the $256$-dimensional two-chain Fock space as the tensor product of two identical isolated chains. Because the direct tunneling Hamiltonian $H_T^c(\phi)$ [Eq.~(7) of the main text] conserves spin and couples only the inner boundary dots (dot~$2$ of the left chain and dot~$1$ of the right chain), projecting $H_T^c(\phi)$ onto the joint even-parity states $\ket{ee} = \ket{\hat{\Psi}_e^L} \otimes \ket{\hat{\Psi}_e^R}$, $\ket{oo} = \ket{\hat{\Psi}_o^L} \otimes \ket{\hat{\Psi}_o^R}$ and the degenerate odd-parity states $\ket{eo} = \ket{\hat{\Psi}_e^L} \otimes \ket{\hat{\Psi}_o^R}$, $\ket{oe} = \ket{\hat{\Psi}_o^L} \otimes \ket{\hat{\Psi}_e^R}$ ($\mathcal{E}^{\mathrm{odd}} = 0$) factorizes all inter-chain matrix elements exactly into the single-chain transition amplitudes of Eq.~\eqref{eq:SM_ab_spin}.

Applying Eq.~\eqref{eq:SM_end_locking} together with Eq.~\eqref{eq:SM_MP_id} yields the normalized Josephson potentials ($\eta_\dw = +1$, $\eta_\up = -1$):
\begin{subequations}\label{eq:SM_V_spin_exact}
\begin{align}
\mathcal{V}_e(\phi) &= \frac{\bra{ee} H_T^c(\phi) \ket{oo}}{\mathcal{N}_e^2 \, \mathcal{N}_o^2} = \sum_\sigma s_o \,  \eta_\sigma \, t_c \, W_\sigma \mathcal{P}_{1,\sigma} \cos\left(\frac{\phi}{2}\right) \, , \\[2mm]
\mathcal{V}_o(\phi) &= \frac{\bra{eo} H_T^c(\phi) \ket{oe}}{\mathcal{N}_e^2 \, \mathcal{N}_o^2} = \sum_\sigma s_o \, \eta_\sigma \, t_c \, W_\sigma \left[ \cos\left(\frac{\phi}{2}\right) - i\,\sgn(q_\sigma)\sqrt{1 - \mathcal{P}_{1,\sigma}^2} \, \sin\left(\frac{\phi}{2}\right) \right] \, .
\end{align}
\end{subequations}
Equations~\eqref{eq:SM_V_spin_exact} are exact algebraic identities for homogeneous chains with real single-chain eigenstates at all orders in the SW dressing, and substituting Eqs.~\eqref{eq:SM_spin_amplitudes} reproduces the $\mathcal{O}(\lambda^2)$ implicit expressions in $(u_e, v_e)$ for both parity sectors. 

It should be noted that all $\sin(\phi/2)$ terms cancel identically in $\mathcal{V}_e(\phi)$, rendering the even-parity coupling purely real and $4\pi$-periodic everywhere; and the virtual spin-up channel enters both Josephson couplings with the opposite sign relative to the total Majorana polarization $\mathcal{P}_1$ in Eq.~\eqref{eq:SM_total_MP}. As shown in Sec.~\ref{sec:SM_arbitrary_N}, because this factorization relies solely on local boundary amplitudes and mirror symmetry, it extends directly to chains of arbitrary length $N$.

Neglecting the $\mathcal{O}(\lambda^2)$ virtual spin-up dressing sets $W_\dw = 1/2$ and $W_\up = 0$ in Eqs.~\eqref{eq:SM_V_spin_exact}, reducing both potentials exactly to the low-energy $2\times 2$ spin-down projection:
\begin{subequations}\label{eq:SM_V_2x2}
\begin{align}
\mathcal{V}_e^{(0)}(\phi) &= s_o \frac{t_c}{2}\mathcal{P}_{1,\dw}^{(0)} \cos\left(\frac{\phi}{2}\right) \, , \\[2mm]
\mathcal{V}_o^{(0)}(\phi) &= s_o \frac{t_c}{2}\left[ \cos\left(\frac{\phi}{2}\right) - i\,\sgn(u_e^2 - v_e^2)\sqrt{1 - \big[\mathcal{P}_{1,\dw}^{(0)}\big]^2} \,\sin\left(\frac{\phi}{2}\right) \right] \, ,
\end{align}
\end{subequations}
where $\mathcal{P}_{1,\dw}^{(0)} = 2 s_o u_e v_e / (u_e^2 + v_e^2)$. 
Substituting the exact $2\times 2$ even-sector eigenstate yields $\mathcal{P}_{1,\dw}^{(0)} = -s_o \Delta_p / \sqrt{\epsilon_\dw^2 + \Delta_p^2}$ and $\sgn(u_e^2 - v_e^2) = \sgn(\epsilon_\dw)$ for arbitrary detuning $\epsilon_\dw$, matching the uniform Kitaev benchmark of Eqs.~(B4) and directly reproducing Eqs.~(10) and (12) of the main text on the positive branch ($s_o = +1$). 

In the odd-parity sector, Eq.~\eqref{eq:SM_V_2x2} yields the Andreev-like transition frequency $\Omega_{\mathrm{odd}}^{(0)}(\phi) = 2|\mathcal{V}_o^{(0)}(\phi)| = t_c \sqrt{1 - [\mathcal{P}_{1,\dw}^{(0)}]^2 \sin^2(\phi/2)}$, where $[\mathcal{P}_{1,\dw}^{(0)}]^2$ acts as an effective junction transparency. Away from resonance, the finite local BCS charge $2q_\dw^{(0)} = \sgn(\epsilon_\dw)\sqrt{1 - [\mathcal{P}_{1,\dw}^{(0)}]^2}$ drives the imaginary $\sin(\phi/2)$ component of $\mathcal{V}_o^{(0)}(\phi)$, breaking definite parity under $\phi \to -\phi$ and opening a gap at $\phi = \pi$ that closes only at the sweet spot ($|\mathcal{P}_{1,\dw}^{(0)}| = 1$).

Inserting Eqs.~\eqref{eq:SM_spin_amplitudes} into Eqs.~\eqref{eq:SM_V_spin_exact} and expanding to $\mathcal{O}(\lambda^2)$ shows how the virtual spin-up channel interferes with the spin-down one in both physical regimes:

\textit{Off-resonant regime} ($\epsilon_\dw \gg \Delta_p$, $u_e = 1$, $v_e = -\Delta_p/2\epsilon_\dw$, $s_o = +1$):

Using Eq.~\eqref{eq:SM_MP_offres} together with the spin-up contribution of Sec.~\ref{sec:SM_MP_spinful}, the opposite sign of the spin-up interference leads to
\be \label{eq:SM_Ve_offres_O2}
\mathcal{V}_e(\phi) = \frac{t_c}{2}\left[ -\frac{\Delta_p}{\epsilon_\dw} + \frac{4\Delta_s(\alpha + V_y)}{\epsilon_\dw^2 - \epsilon_\up^2} \right] \cos\left(\frac{\phi}{2}\right) + \mathcal{O}(\lambda^3) \, ,
\ee
breaking strict proportionality between $\mathcal{V}_e(\phi)$ and the spin-summed MP $\mathcal{P}_1$ at $\mathcal{O}(\lambda^2)$, while recovering the leading-order $\mathcal{O}(t^2/\Lambda_s)$ limit of Eq.~(10) of the main text. 

In the odd-parity sector, $2W_\up = (\alpha+V_y)^2/(\epsilon_\dw-\epsilon_\up)^2 + (\Delta_s+\Delta_x)^2/(\epsilon_\dw+\epsilon_\up)^2$ and $2q_\up = (\alpha+V_y)^2/(\epsilon_\dw-\epsilon_\up)^2 - (\Delta_s+\Delta_x)^2/(\epsilon_\dw+\epsilon_\up)^2$, yielding
\be \label{eq:SM_Vo_offres_O2}
\mathcal{V}_o(\phi) = \frac{t_c}{2}\left[ 1 - \frac{2(\alpha + V_y)^2}{(\epsilon_\dw - \epsilon_\up)^2} - \frac{2(\Delta_s + \Delta_x)^2}{(\epsilon_\dw + \epsilon_\up)^2} \right] \cos\left(\frac{\phi}{2}\right) -i \frac{t_c}{2}\left[ 1 - \frac{\Delta_p^2}{2\epsilon_\dw^2} - \frac{2(\alpha + V_y)^2}{(\epsilon_\dw - \epsilon_\up)^2} \right] \sin\left(\frac{\phi}{2}\right) + \mathcal{O}(\lambda^3) \, .
\ee 
Retaining the dominant resonant $\epsilon_\dw^{-2}$ pole recovers the perturbative limit of Eq.~(12) of the main text. 

\textit{Majorana sweet spot} ($u_e = 1$, $v_e = -1$, $s_o=+1$):

In terms of the same-parity ($c_+$) and opposite-parity ($c_-$) spin-up components of Eq.~\eqref{eq:SM_c_pm}, the normalized couplings reduce to
\begin{subequations}\label{eq:SM_V_SS_O2}
\begin{align}
\mathcal{V}_e(\phi) &= -\frac{t_c}{2}\Big( 1 - 2c_+^2 \Big) \cos\left(\frac{\phi}{2}\right) + \mathcal{O}(\lambda^4) \, , \\[2mm]
\Re[\mathcal{V}_o(\phi)] &=  \frac{t_c}{2}\Big( 1 - 2c_+^2 - 2c_-^2 \Big) \cos\left(\frac{\phi}{2}\right) + \mathcal{O}(\lambda^4) \, ,
\end{align}
\end{subequations}
while $\Im[\mathcal{V}_o(\phi)] = - t_c (q_\dw - q_\up)\sin(\phi/2)$ acquires a subleading $\mathcal{O}(\lambda^2)$ contribution from $2q_\dw = (\Delta_s - \Delta_x)^2/(\epsilon_\dw+\epsilon_\up)^2 - (\alpha +  V_y)^2/(\epsilon_\dw-\epsilon_\up)^2$ and $q_\up =  c_+ c_-$. 

Equations~\eqref{eq:SM_V_SS_O2} reveal two distinct high-energy mechanisms at the sweet spot: first, even when $c_- = 0$ (preserving $|\mathcal{P}_1| = 1$ up to $\mathcal{O}(\lambda^4)$), local spin-up hybridization ($c_+ \neq 0$) still suppresses both Josephson amplitudes through spectral-weight depletion in the spin-down sector and destructive inter-chain interference. Second, nonlocal spin-up contributions ($c_- \neq 0$) lift the sweet-spot degeneracy between $|\mathcal{V}_e(\phi)|$ and $|\Re[\mathcal{V}_o(\phi)]|$ by an amount that directly refers to the higher-order total Majorana polarization defect of Eq.~\eqref{eq:SM_MP_SS}:
\be \label{eq:SM_degen_defect}
\frac{|\mathcal{V}_e(\phi)| - |\Re[\mathcal{V}_o(\phi)]|}{|\Re[\mathcal{V}_o(\phi)]|} = 1 - |\mathcal{P}_1| + \mathcal{O}(\lambda^4) = 2\left(\frac{\alpha}{\epsilon_{\dw} - \epsilon_{\up}} -  \frac{\Delta_x}{\epsilon_{\dw} + \epsilon_{\up}}\right)^2 + \mathcal{O}(\lambda^4) \, .
\ee

In summary, Eqs.~\eqref{eq:SM_V_spin_exact} -- \eqref{eq:SM_degen_defect} establish the direct spinful extension of the Kitaev-chain Josephson phenomenology: within each spin channel $\sigma$, the spin-resolved Majorana polarization $\mathcal{P}_{1,\sigma}^2$ acts as an effective junction transparency governing the $4\pi$-periodic coupling and the gap closing at $\phi = \pi$. At finite Zeeman splitting, however, virtual high-energy spin-up fluctuations play a dual role: (i) nonlocal spin-flip and extended-pairing processes ($c_-$) degrade the total Majorana polarization and lift the sweet-spot degeneracy between parity sectors in direct proportion to $1 - |\mathcal{P}_1|$, and (ii) local spin-up hybridization ($c_+$) opens a parallel transport channel with inverted spatial parity that interferes destructively with the spin-down current, renormalizing the Josephson amplitude even when $|\mathcal{P}_1| = 1$.

\subsection{Hybrid coupler}\label{sec:SM_hybrid_coupler}

When the direct tunnel junction is replaced by a central quantum dot or hybrid superconductor-semiconductor coupler, integrating out the coupler degrees of freedom $\{t_c, \mu_c, V_{z,c}, \Gamma_c\}$ in the static bGF limit ($\omega \to 0$) yields the local boundary renormalization Hamiltonian $H_0^c(\phi,\chi)$ and the inter-chain coupling Hamiltonian $H_T^c(\phi,\chi)$ given in Eqs.~(13) and (14) of the main text. All effective coupler parameters---namely $\delta\epsilon_{\sigma}^c$, $V_y^c$, $\Delta_s^c$, $t_{\sigma}^c$, $\alpha^c$, $\Delta_p^c$, and $\Delta_x^c$---follow the expressions of Table~I of the main text with the coupler denominator $\Lambda_c = \Gamma_c^2 + \mu_c^2 - V_{z,c}^2$ (recovering the normal QD coupler limit for $\Gamma_c \to 0$).

Including the real local boundary renormalizations ($\delta\epsilon_\sigma^c$, $V_y^c$, and the static part of $\Delta_s^c$) breaks intra-chain homogeneity between the outer ($E$) and inner ($I$) dots, so that $W_{I,\sigma} \neq W_{E,\sigma}$ and $\mathcal{P}_{I,\sigma} \neq -\mathcal{P}_{E,\sigma}$. Nevertheless, the junction retains exact left-right mirror symmetry (reversing the sign of the spin-flip terms $\alpha, V_y$). Keeping the same odd-parity sign convention $s_o = \pm 1$ as in Sec.~\ref{sec:SM_MP_spinful}, the normalized inner-dot amplitudes $a_{I,\sigma} \equiv a_{L2,\sigma}$ and $b_{I,\sigma} \equiv b_{L2,\sigma}$ still relate to those of the right inner-dot with opposite spatial parity in the two spin channels:
\be \label{eq:SM_mirror_locking}
a_{R1,\dw} = -s_o a_{I,\dw} \, , \qquad b_{R1,\dw} = +s_o b_{I,\dw} \, , \qquad a_{R1,\up} = +s_o a_{I,\up} \, , \qquad b_{R1,\up} = -s_o b_{I,\up} \, .
\ee
Unlike direct tunneling, $H_T^c(\phi,\chi)$ combines spin-conserving terms ($t_\sigma^c, \Delta_p^c$) with spin-flip terms ($\alpha^c, \Delta_x^c$) that directly hybridize the spin-down channel of one chain with the virtual spin-up channel of the other. Alongside the intra-spin inner-dot observables $(W_{I,\sigma}, q_{I,\sigma}, \mathcal{P}_{I,\sigma})$ of Sec.~\ref{sec:SM_MP_spinful}, projecting $H_T^c(\phi,\chi)$ onto the joint parity states introduces three cross-spin inner-dot overlaps:
\be \label{eq:SM_cross_spin_obs}
W_{I,\dw\up} = 2(a_{I,\dw} a_{I,\up} + b_{I,\dw} b_{I,\up}) \, , \qquad q_{I,\dw\up} = 2(b_{I,\dw} b_{I,\up} - a_{I,\dw} a_{I,\up}) \, , \qquad M_{I,\dw\up} = 2(a_{I,\dw} b_{I,\up} + a_{I,\up} b_{I,\dw}) \, .
\ee
Applying Eq.~\eqref{eq:SM_mirror_locking} yields the exact all-order spin-channel decomposition of the hybrid-coupler potentials ($\eta_\dw = +1$, $\eta_\up = -1$):
\begin{subequations}\label{eq:SM_V_coupler_exact}
\begin{align}
\mathcal{V}_e(\phi,\chi) &= \sum_{\sigma} s_o\,\eta_\sigma \left[ \Delta_p^c \big(W_{I,\sigma}\cos(\chi) - i q_{I,\sigma}\sin(\chi)\big) - t_\sigma^c W_{I,\sigma} \mathcal{P}_{I,\sigma} \cos\left(\frac{\phi}{2}\right) \right] \nonumber \\
&\quad + s_o \Big \{ \Delta_x^c \big[ W_{I,\dw\up}\cos(\chi) - i q_{I,\dw\up}\sin(\chi)\big] - \alpha^c M_{I,\dw\up} \cos\left(\frac{\phi}{2}\right)\Big \} \, , \\[2mm]
\mathcal{V}_o(\phi,\chi) &= \sum_{\sigma} s_o\,\eta_\sigma \left[ t_\sigma^c \left(W_{I,\sigma}\cos\left(\frac{\phi}{2}\right) - i q_{I,\sigma}\sin\left(\frac{\phi}{2}\right)\right) - \Delta_p^c W_{I,\sigma} \mathcal{P}_{I,\sigma} \cos(\chi) \right] \nonumber \\
&\quad +  s_o \Big \{ \alpha^c \left[W_{I,\dw\up}\cos\left(\frac{\phi}{2}\right) - i q_{I,\dw\up}\sin\left(\frac{\phi}{2}\right)\right] - \Delta_x^c M_{I,\dw\up} \cos(\chi)\Big \} \, .
\end{align}
\end{subequations}
Setting $t_\dw^c = t_\up^c = t_c$ and $\Delta_p^c = \alpha^c = \Delta_x^c = 0$ in Eqs.~\eqref{eq:SM_V_coupler_exact}---together with $\mathcal{P}_{I,\sigma} = -\mathcal{P}_{1,\sigma}$ in the homogeneous limit---recovers Eqs.~\eqref{eq:SM_V_spin_exact}.

Equations~\eqref{eq:SM_V_coupler_exact} highlight two key structural features of the hybrid coupler. First, the spin-flip antisymmetry of $\alpha^c$ and $\Delta_x^c$ compensates the inverted spatial parity of the spin-up channel in Eq.~\eqref{eq:SM_mirror_locking}, so the two cross-spin paths add constructively and enter already at $\mathcal{O}(\lambda^1)$---one order lower than the $\mathcal{O}(\lambda^2)$ intra-spin interference of direct tunneling. Second, $\mathcal{V}_e(\phi,\chi)$ and $\mathcal{V}_o(\phi,\chi)$ satisfy an exact algebraic mapping under the transformation $\{t_\dw^c, t_\up^c, \alpha^c, \phi/2\} \leftrightarrow \{\Delta_p^c, \Delta_p^c, \Delta_x^c, \chi\}$.

Neglecting virtual spin-up excitations ($W_{I,\up} = q_{I,\up} = W_{I,\dw\up} = q_{I,\dw\up} = M_{I,\dw\up} = 0$) and using Eq.~\eqref{eq:SM_MP_id} in the low-energy spin-down channel reduces Eqs.~\eqref{eq:SM_V_coupler_exact} to the $2\times 2$ $\mathcal{O}(\lambda^0)$ projection:
\begin{subequations}\label{eq:SM_V_coupler_2x2}
\begin{align}
\mathcal{V}_e^{(0)}(\phi,\chi) &= s_o\,W_{I,\dw}^{(0)} \left\{ \Delta_p^c \left[ \cos(\chi) - i\,\sgn(q_{I,\dw}^{(0)})\sqrt{1 - \big[\mathcal{P}_{I,\dw}^{(0)}\big]^2}\,\sin(\chi) \right] - t_\dw^c \mathcal{P}_{I,\dw}^{(0)} \cos\left(\frac{\phi}{2}\right) \right\} \, , \\[2mm]
\mathcal{V}_o^{(0)}(\phi,\chi) &= s_o\,W_{I,\dw}^{(0)} \left\{ t_\dw^c \left[ \cos\left(\frac{\phi}{2}\right) - i\,\sgn(q_{I,\dw}^{(0)})\sqrt{1 - \big[\mathcal{P}_{I,\dw}^{(0)}\big]^2}\,\sin\left(\frac{\phi}{2}\right) \right] - \Delta_p^c \mathcal{P}_{I,\dw}^{(0)} \cos(\chi) \right\} \, .
\end{align}
\end{subequations}
For weak inner-dot asymmetry ($|\delta\epsilon_\dw^c| \ll |t_\dw|$), where $W_{I,\dw}^{(0)} \approx 1/2$ and $\mathcal{P}_{I,\dw}^{(0)} \approx s_o\,\Delta_p/\sqrt{\varepsilon_\dw^2 + \Delta_p^2}$, with $\varepsilon_\dw = \epsilon_\dw + \delta\epsilon_\dw^c/2$, particularizing Eqs.~\eqref{eq:SM_V_coupler_2x2} for the positive sweet-spot branch ($s_o = +1$, $t_\dw < 0$) directly recovers Eqs.~(15a) and (15b) of the main text. Note that, unlike direct tunneling ($t_c > 0$), the effective normal coupler hopping $t_\dw^c = -t_c^2[\mu_c\cos(\theta) + V_{z,c}]/\Lambda_c$ is negative. This sign reversal flips the normal ECT term relative to direct coupling so that $-t_\dw^c \mathcal{P}_{I,\dw}^{(0)}\cos(\phi/2) > 0$ interferes constructively with $+\Delta_p^c\cos(\chi) > 0$ at $\phi = \chi = 0$, yielding the bare sweet-spot frequency $\Omega_q^{(0)}(\phi,\chi)$ and tunable zero-energy crossings $\bar{\mu}_c^\pm(\chi)$ in Eqs.~(16)--(18) of the main text 

Retaining instead the leading $\mathcal{O}(\lambda^1)$ cross-spin overlaps in Eqs.~\eqref{eq:SM_V_coupler_exact} isolates the dominant spin-up effects in both physical regimes:

\textit{Off-resonant regime} ($\varepsilon_\dw \gg \Delta_p > 0$, $|\delta\epsilon_\dw^c| \ll |t_\dw|$, $s_o = +1$):

In this limit, the spin-down observables reduce to $W_{I,\dw}^{(0)} \approx 1/2$, $\mathcal{P}_{I,\dw}^{(0)} \approx \Delta_p/\varepsilon_\dw$, and $\sqrt{1 - [\mathcal{P}_{I,\dw}^{(0)}]^2} \approx 1$, while Eqs.~\eqref{eq:SM_spin_amplitudes} and \eqref{eq:SM_end_locking} give the leading $\mathcal{O}(\lambda^1)$ cross-spin overlaps $W_{I,\dw\up} = q_{I,\dw\up} \approx (\alpha + V_y)/(\epsilon_\up - \epsilon_\dw)$ and $M_{I,\dw\up} \approx -(\Delta_s + \Delta_x)/(\epsilon_\up + \epsilon_\dw)$ [where the local coupler shifts in the inner dots $V_y \to V_y - V_y^c$ and $\Delta_s \to \Delta_s + \Delta_s^c$ enter only at subleading order $\mathcal{O}(t_c^4/\Lambda_c^2)$]. Substituting them into Eqs.~\eqref{eq:SM_V_coupler_exact} yields the $\mathcal{O}(t^2/\Lambda_s)$ inter-chain couplings:
\begin{subequations}\label{eq:SM_V_coupler_offres}
\bea
\mathcal{V}_{e}(\phi,\chi) &\approx&  \left[ \frac{\Delta_{p}^c}{2} + \frac{V_y+\alpha}{\epsilon_\up - \epsilon_\dw} \Delta_{x}^c \right] e^{-i\chi} -  \left[ \frac{\Delta_p}{\varepsilon_\dw} \frac{t_{\dw}^c}{2} - \frac{\Delta_s + \Delta_x}{\epsilon_\up + \epsilon_\dw} \alpha^c \right] \cos \left(\frac{\phi}{2}\right) \, , \\[2mm]
\mathcal{V}_{o}(\phi,\chi) &\approx&  \left[ \frac{t_{\dw}^c}{2} + \frac{V_y+\alpha}{\epsilon_\up - \epsilon_\dw} \alpha^c \right] e^{-i\phi/2} -  \left[ \frac{\Delta_p}{\varepsilon_\dw} \frac{\Delta_{p}^c}{2} - \frac{\Delta_s + \Delta_x}{\epsilon_\up + \epsilon_\dw} \Delta_{x}^c \right] \cos(\chi) \, .
\eea
\end{subequations}
Remarkably, $\mathcal{V}_e(\phi,\chi)$ and $\mathcal{V}_o(\phi,\chi)$ map onto one another under the transformation $\{\Delta_p^c, \Delta_x^c, \chi\} \leftrightarrow \{t_\dw^c, \alpha^c, \phi/2\}$. Dropping the non-resonant spin-up dressing ($\epsilon_\up \pm \epsilon_\dw \gg \varepsilon_\dw$) recovers the off-resonant limit ($\varepsilon_\dw \gg \Delta_p$) of Eqs.~(15a) and (15b) of the main text.

\textit{Compensated Majorana sweet spot} ($\epsilon_\dw = 0$, $|t_\dw| = \Delta_p$, $\delta\epsilon_\dw^c \to 0$, $s_o = +1$):

When the inner-dot shift $\delta\epsilon_\dw^c$ (Sec.~\ref{sec:SM_MP_renorm}) is electrostatically compensated ($\varepsilon_\dw \to 0$, $u_e = 1$, $v_e = -1$, $u_o = v_o = 1$), the spin-down sector satisfies $W_{I,\dw}^{(0)} = 1/2$, $\mathcal{P}_{I,\dw}^{(0)} = 1$, and $q_{I,\dw}^{(0)} = 0$, while the three cross-spin overlaps of Eq.~\eqref{eq:SM_cross_spin_obs} collapse onto the local ($c_+$) and nonlocal ($c_-$) spin-up amplitudes of Eq.~\eqref{eq:SM_c_pm}: $W_{I,\dw\up} = M_{I,\dw\up} = -c_+ + \mathcal{O}(\lambda^3)$ and $q_{I,\dw\up} = -c_- + \mathcal{O}(\lambda^3)$. Substituting into Eqs.~\eqref{eq:SM_V_coupler_exact} yields
\begin{subequations}\label{eq:SM_V_coupler_SS_O1}
\begin{align}
\mathcal{V}_e(\phi,\chi) &= \frac{1}{2}\left[\Delta_p^c \cos(\chi) - t_\dw^c \cos\left(\frac{\phi}{2}\right)\right] + c_+ \left[\alpha^c \cos\left(\frac{\phi}{2}\right) - \Delta_x^c \cos(\chi)\right] + i\,c_-\,\Delta_x^c \sin(\chi) + \mathcal{O}(\lambda^2) \, , \\[2mm]
\mathcal{V}_o(\phi,\chi) &= \frac{1}{2}\left[t_\dw^c \cos\left(\frac{\phi}{2}\right) - \Delta_p^c \cos(\chi)\right] + c_+ \left[\Delta_x^c \cos(\chi) - \alpha^c \cos\left(\frac{\phi}{2}\right)\right] + i\,c_-\,\alpha^c \sin\left(\frac{\phi}{2}\right) + \mathcal{O}(\lambda^2) \, .
\end{align}
\end{subequations}
Equations~\eqref{eq:SM_V_coupler_SS_O1} separate the two spin-up mechanisms in a hybrid coupler at first order: local spin-up hybridization ($c_+$, which preserves $|\mathcal{P}_1|=1$) dresses the real collinear terms identically in both parity sectors, preserving parity degeneracy at symmetric phases ($\phi = 0$, $\chi \in \{0,\pi\}$) while shifting the ECT-CAR cancellation points $\bar{\mu}_c^\pm$ at $\mathcal{O}(\lambda^1)$. Conversely, the nonlocal spin-up contribution ($c_-$, governing the polarization defect $1 - |\mathcal{P}_1| = 2c_-^2$) enters exclusively through the imaginary terms, lifting exact zero-energy crossings $\Omega_q(\phi,\chi) = 0$ and breaking sweet-spot parity degeneracy $|\mathcal{V}_e| = |\mathcal{V}_o|$ already at $\mathcal{O}(\lambda^1)$ for general phase biases.

\subsection{Extension to arbitrary chain length} \label{sec:SM_arbitrary_N}

Remarkably, the derivation of Eqs.~\eqref{eq:SM_V_spin_exact}--\eqref{eq:SM_V_coupler_exact} relies neither on $N=2$ nor on the perturbative elimination of the hybrid segments, but solely on projecting the junction onto the four-state low-energy manifold of mirror-symmetric chains with real eigenstates. Indeed, the microscopic Hamiltonian $h_{kc}$ of Sec.~\ref{sec:SM_microscopic_model} is invariant for arbitrary length $L = 2N - 1$ under the mirror transformation $U_M$ combining spatial reflection $j \leftrightarrow L + 1 - j$ with the spin-dependent gauge rotation $c_{j,\sigma} \to -i s_\sigma c_{L+1-j,\sigma}$, which enforces Eq.~\eqref{eq:SM_mirror_locking} identically between the two inner QDs. Consequently, Eqs.~\eqref{eq:SM_V_coupler_exact} (and the direct-coupling limit $t_\dw^c = t_\up^c = t_c$, $\Delta_p^c = \alpha^c = \Delta_x^c = 0$) remain valid for extended chains with explicit hybrid segments, provided all observables are evaluated locally on the inner QD. Unlike homogeneous $N=2$ chains (where $W_{I,\dw} + W_{I,\up} = 1/2$), in extended explicit-hybrid arrays the zero mode is normalized over all sites, so the local inner-dot spectral weight $W_I \equiv W_{I,\dw} + W_{I,\up} \le 1/2$ directly measures its degree of localization on the inner QD and drops whenever the mode leaks into adjacent hybrids or bulk dots.

In the long-chain limit ($N \to \infty$)the outer MZM decouples exponentially. Thus $\mathcal{P}_{I,\dw} = \mathcal{P}_{I,\up} = \mathcal{P}_I \to s_o$, $q_{I,\sigma} = q_{I,\dw\up} \to 0$, and $M_{I,\dw\up} = s_o W_{I,\dw\up}$, reducing Eqs.~\eqref{eq:SM_V_coupler_exact} to
\be \label{eq:SM_V_coupler_Ninf}
\mathcal{V}_e(\phi,\chi) = -s_o \, \mathcal{V}_o(\phi,\chi) = s_o \Big[\Delta_p^c(W_{I,\dw} - W_{I,\up}) + \Delta_x^c W_{I,\dw\up}\Big]\cos(\chi) - \Big[t_\dw^c W_{I,\dw} - t_\up^c W_{I,\up} + \alpha^c W_{I,\dw\up}\Big]\cos\left(\frac{\phi}{2}\right) \, .
\ee
Equation~\eqref{eq:SM_V_coupler_Ninf} shows that even when $\mathcal{P}_I = 1$ is exponentially protected, the Josephson amplitude remains governed by the local inner-dot spectral weights $W_{I,\sigma}$ and $W_{I,\dw\up}$. Thus, gate fluctuations in the inner-dots $\delta\mu_{\mathrm{in}}$ continue to modulate $W_{I,\sigma}$ at first order independently of $N$, establishing the chain-limited inner-dot dephasing plateau observed for $N \ge 6$ in Figs.~6 and 7 of the main text.

\section{Majorana Polarization in Coupled Junctions}\label{sec:SM_MP}

In this section we analyze how inter-chain coupling and coupler-induced boundary shifts affect the Majorana polarization (MP) of the junction. We first benchmark the local observables in the spinless Kitaev chain (Sec.~\ref{sec:SM_MP_chain}), then derive the coupled-junction MP within the four-state low-energy manifold (Sec.~\ref{sec:SM_MP_junction}), and finally quantify the degradation caused by the local coupler renormalization on the inner dots (Sec.~\ref{sec:SM_MP_renorm}).

\subsection{Spinless Kitaev-chain benchmark}\label{sec:SM_MP_chain}

To benchmark the low-energy spin-down sector of Secs.~\ref{sec:SM_SW_projection} and \ref{sec:SM_parity_qubit}, we evaluate the local observables $(W_i, q_i, \mathcal{P}_i)$ of Sec.~\ref{sec:SM_MP_spinful} in the spinless two-site Kitaev chain of Eq.~(B1) of the main text, with $t<0<\Delta$. The even sector $\{\ket{00},\ket{11}\}$ and the odd sector $\{\ket{10},\ket{01}\}$ are two-level systems coupled by $\Delta$ and $t$ and split by $2\mu$ and $2\delta$, respectively. With $A=\sqrt{t^2+\delta^2}$ and $B=\sqrt{\Delta^2+\mu^2}$, their lowest states are
\be
\ket{e} = \frac{\sqrt{B+\mu}\ket{00}-\sqrt{B-\mu}\ket{11}}{\sqrt{2B}}, \quad \ket{o} = \frac{\sqrt{A-\delta}\ket{10}+\sqrt{A+\delta}\ket{01}}{\sqrt{2A}},
\ee
with energies $\mu-B$ and $\mu-A$. Using $c_1\ket{11}=\ket{01}$ and $c_2\ket{11}=-\ket{10}$, the local particle and hole amplitudes $a_i = \bra{o} c_i \ket{e}$ and $b_i = \bra{o} c_i^\dagger \ket{e}$ are
\be\label{eq:SM_MP_amplitudes}
    a_{1/2}=\mp\frac{\sqrt{(B-\mu)(A\pm\delta)}}{2\sqrt{AB}}, \quad b_{1/2} = \frac{\sqrt{(B+\mu)(A\mp\delta)}}{2\sqrt{AB}}.
\ee
Since $\sqrt{B^2-\mu^2}=\Delta$ and $\sqrt{A^2-\delta^2}=|t|=-t$, Eqs.~\eqref{eq:SM_MP} and \eqref{eq:SM_MP_amplitudes} yield the local spectral weights, BCS charges, and Majorana polarizations for arbitrary detunings $(\mu,\delta)$:
\be\label{eq:SM_Kitaev_WqP}
W_{1,2}^K = \frac{1}{2}\left(1 \mp \frac{\mu\delta}{AB}\right), \quad q_{1,2}^K = \frac{1}{2}\left(\frac{\mu}{B} \mp \frac{\delta}{A}\right), \quad \mathcal{P}_{1,2}^K = -\frac{t\Delta}{\mu\delta\mp AB},
\ee
satisfying the total spectral-weight sum rule $W_1^K + W_2^K = 1$, where the expression for $\mathcal{P}_{1,2}^K$ is Eq.~(C1) of the main text. Due to mirror simmetry in the junction ($\delta\to-\delta$), so that $\mathcal{P}_{R1}^K=-\mathcal{P}_{L2}^K$ and $\mathcal{P}_{R2}^K=-\mathcal{P}_{L1}^K$. We denote the amplitudes of the inner-dot by $a_I\equiv a_{L2}=-a_{R1}$ and $b_I\equiv b_{L2}=b_{R1}$, and the corresponding Majorana amplitudes by $w_I=a_I+b_I$ and $z_I=a_I-b_I$.

The Josephson potentials of Eqs.~(B3) of the main text follow from the same amplitudes, with the operators of the left chain ordered before those of the right chain in the product states. For the spinless counterpart of the direct coupling of Eq.~(7) of the main text, $H_T^c=t_ce^{i\phi/2}c_{L2}^\dagger c_{R1}+\mathrm{H.c.}$, only the inner-dot amplitudes enter, e.g., $\bra{ee}c_{L2}^\dagger c_{R1}\ket{oo}=-a_{L2}b_{R1}$. With the mirror relations above, this gives
\begin{align}\label{eq:SM_MP_Vab}
\mathcal{V}_e^K = \bra{ee}H_T^c\ket{oo} &=-2t_ca_Ib_I\cos\frac{\phi}{2} = -t_c W_I^K \mathcal{P}_I^K \cos\frac{\phi}{2},
\\
\mathcal{V}_o^K = \bra{eo}H_T^c\ket{oe}&=t_c\left[(a_I^2+b_I^2)\cos\frac{\phi}{2}+i(a_I^2-b_I^2)\sin\frac{\phi}{2}\right]
= t_c W_I^K \left[\cos\frac{\phi}{2} - i\,\sgn(q_I^K)\sqrt{1 - \big[\mathcal{P}_I^K\big]^2}\,\sin\frac{\phi}{2}\right].
\end{align}
Inserting Eq.~\eqref{eq:SM_Kitaev_WqP} into Eqs.~\eqref{eq:SM_MP_Vab} directly reproduces Eqs.~(B3) of the main text and shows transparently how each physical inner-dot observable governs the junction: $W_I^K$ sets the overall tunneling weight, $\mathcal{P}_I^K$ fixes the even-to-odd ratio $\mathcal{V}_e^K(0) = -\mathcal{P}_I^K \mathcal{V}_o^K(0)$, and the local BCS charge $q_I^K$ drives the imaginary $\sin(\phi/2)$ component of $\mathcal{V}_o^K$, yielding $|\mathcal{V}_o^K(\pi)| = \sqrt{1 - [\mathcal{P}_I^K]^2}\,|\mathcal{V}_o^K(0)|$ by Eq.~\eqref{eq:SM_MP_id}. These are Eqs.~(C2) of the main text, valid for arbitrary detunings (in particular, at the Kitaev sweet spot, $W_I^K = 1/2$, $q_I^K = 0$, and $\mathcal{P}_I^K = 1$, corresponding to $w_I = 1$ and $z_I = 0$).

\subsection{Junction Majorana polarization}\label{sec:SM_MP_junction}

Using the projected Josephson potentials $\mathcal{V}_e$ and $\mathcal{V}_o$ of Sec.~\ref{sec:SM_parity_qubit}, we now evaluate the MP of the coupled junction within the four-state manifold $\{\ket{ee},\ket{oo},\ket{eo},\ket{oe}\}$. Our derivation relies on only two properties: (a) the single-chain eigenstates are real, and (b) the odd block is exactly degenerate, $\mathcal{E}^\mathrm{odd}=0$, which holds for identical or mirror-symmetric chains. Both hold for the Kitaev chains and for the chains of Eqs.~(4) and (5) of the main text, for which $c_{j,i}$ stands for $c_{j,i,\dw}$. The local term $H_0^c$ of the coupler [Eq.~(13) of the main text] is included in the single-chain Hamiltonians, and its effect on the chain polarizations is discussed in Sec.~\ref{sec:SM_MP_renorm}.

In the basis $\{\ket{ee},\ket{oo}\}$, with $\mathcal{V}_e=|\mathcal{V}_e|e^{i\xi_e}$, the eigenstates of $V_\mathrm{even}^{JJ}$ [Eq.~(9) of the main text] are
\be\label{eq:SM_MP_Estates}
    \ket{E_-}=\cos\beta\ket{ee}-e^{-i\xi_e}\sin\beta\ket{oo}, \quad \ket{E_+}=\sin\beta\ket{ee}+e^{-i\xi_e}\cos\beta\ket{oo},
\ee
with energies $\mp\Omega_q/2$, $\sin2\beta=2|\mathcal{V}_e|/\Omega_q$, $\cos2\beta=2\mathcal{E}/\Omega_q$, and $\beta\in[0,\pi/2]$. In the basis $\{\ket{eo},\ket{oe}\}$, with $\mathcal{V}_o=|\mathcal{V}_o|e^{i\xi_o}$, the eigenstates of $V_\mathrm{odd}^{JJ}$ [Eq.~(11) of the main text] are
\be\label{eq:SM_MP_Ostates}
    \ket{O_\pm}=\frac{1}{\sqrt{2}}\left(\ket{eo}\pm e^{-i\xi_o}\ket{oe}\right),
\ee
with energies $\pm|\mathcal{V}_o|$. The two blocks thus behave differently: for $\mathcal{E}\neq0$, the even mixing angle $\beta$ grows continuously from zero with $t_c$, whereas the odd states are equal-weight superpositions as soon as $t_c\neq0$. Since both blocks are centered at $\mathcal{E}_e+\mathcal{E}_o$, the transitions $(O_-,E_-)$ and $(O_+,E_+)$ have energy $|\Omega_q/2-|\mathcal{V}_o||$ and the crossed ones $\Omega_q/2+|\mathcal{V}_o|$. Within the manifold, the spectrum is that of two independent fermionic modes with these energies, $E_0$ and $E_1$ of Sec.~V of the main text.

A local Majorana operator $\gamma_{j,i}^\pm=c_{j,i}\pm c_{j,i}^\dagger$ changes the parity of chain $j$ only. With the ordering convention above and the orthogonality of the states of the other chain, its only nonzero matrix elements between these states are
\begin{align}\label{eq:SM_MP_paths}
    \bra{eo}\gamma_{L,i}^+\ket{oo}=\bra{oe}\gamma_{L,i}^+\ket{ee}=w_{L,i},& \quad &-\bra{eo}\gamma_{L,i}^-\ket{oo}=\bra{oe}\gamma_{L,i}^-\ket{ee}=z_{L,i},
    \\
    -\bra{oe}\gamma_{R,i}^+\ket{oo}=\bra{eo}\gamma_{R,i}^+\ket{ee}=w_{R,i},& \quad &\bra{oe}\gamma_{R,i}^-\ket{oo}=\bra{eo}\gamma_{R,i}^-\ket{ee}=z_{R,i}.
\end{align}
The relative signs have two origins: $\gamma^+$ is Hermitian, whereas $\gamma^-$ is anti-Hermitian and changes sign between $\bra{e}\gamma^-\ket{o}$ and $\bra{o}\gamma^-\ket{e}$; and, for $j=R$, an odd left factor contributes a minus sign. Each Majorana operator thus connects an even and an odd state through two paths. For the transitions $(O_\mp,E_-)$, Eqs.~\eqref{eq:SM_MP_Estates}--\eqref{eq:SM_MP_Ostates} give the junction amplitudes $w_{j,i}^J=\bra{O_\mp}\gamma_{j,i}^+\ket{E_-}$ and $z_{j,i}^J=\bra{O_\mp}\gamma_{j,i}^-\ket{E_-}$,
\be
\begin{aligned}
    &w_{L,i}^J=-\frac{w_{L,i}}{\sqrt{2}}\left(e^{-i\xi_e}\sin\beta\pm e^{i\xi_o}\cos\beta\right), \quad && z_{L,i}^J=\frac{z_{L,i}}{\sqrt{2}}\left(e^{-i\xi_e}\sin\beta\mp e^{i\xi_o}\cos\beta\right),
    \\
    &w_{R,i}^J=\frac{w_{R,i}}{\sqrt{2}}\left(\cos\beta\mp e^{i(\xi_o-\xi_e)}\sin\beta\right), \quad && z_{R,i}^J=\frac{z_{R,i}}{\sqrt{2}}\left(\cos\beta\pm e^{i(\xi_o-\xi_e)}\sin\beta\right).
\end{aligned}
\ee
The two paths interfere constructively in one Majorana channel and destructively in the other,
\be\label{eq:SM_MP_wzJ}
    |w_{j,i}^J|^2=\frac{w_{j,i}^2}{2}(1+\kappa_j^\pm), \quad |z_{j,i}^J|^2=\frac{z_{j,i}^2}{2}(1-\kappa_j^\pm),
\ee
with $\kappa_L^\pm=\pm\sin2\beta\cos(\xi_e+\xi_o)$ and $\kappa_R^\pm=\mp\sin2\beta\cos(\xi_e-\xi_o)$, Eqs.~(C4) of the main text. The replacement $\beta\to\beta-\pi/2$ takes $\ket{E_-}$ into $\ket{E_+}$ and reverses the sign of $\sin2\beta$, so that the expressions for $\kappa_j^\pm$ also hold for the transitions $(O_\pm,E_+)$. In both cases, the upper sign corresponds to the same-branch transitions, $(O_-,E_-)$ and $(O_+,E_+)$.

The junction MP follows from the difference and the sum of the two Majorana weights, which by Eq.~\eqref{eq:SM_MP_wzJ} are
\be\label{eq:SM_MP_sumdiff}
\begin{aligned}
    &|w_{j,i}^J|^2-|z_{j,i}^J|^2=\frac{1}{2}(w_{j,i}^2+z_{j,i}^2)(\mathcal{P}_{j,i}+\kappa_j^\pm),
    \\
    &|w_{j,i}^J|^2+|z_{j,i}^J|^2=\frac{1}{2}(w_{j,i}^2+z_{j,i}^2)(1+\kappa_j^\pm\mathcal{P}_{j,i}).
\end{aligned}
\ee
Their ratio [Eq.~(26) of the main text] is Eq.~(C3) of the main text. The sum, $|w_{j,i}^J|^2+|z_{j,i}^J|^2=2(|\bra{O}c_{j,i}\ket{E}|^2+|\bra{O}c_{j,i}^\dagger\ket{E}|^2)$, is the spectral weight of dot $i$ in the transition, i.e., it measures the probability of inducing the transition by adding or removing an electron on that dot. It determines on which dots a transition resides, whereas the MP only characterizes the Majorana content of this weight. Since $\kappa_j^-=-\kappa_j^+$, the two transitions from a given even state, one same-branch and one crossed, share the weight $w_{j,i}^2+z_{j,i}^2$ of the dot in the isolated chain in the proportions $(1\pm\kappa_j^+\mathcal{P}_{j,i})/2$. At the Kitaev sweet spot, each dot carries a single Majorana component, $\mathcal{P}_E=-\mathcal{P}_I=-1$, and by Eqs.~\eqref{eq:SM_MP_Vab} with $w_I=1$ and $z_I=0$, $\mathcal{V}_e^K=-\mathcal{V}_o^K=-(t_c/2)\cos(\phi/2)$ is real, so that $\kappa_L^+=-\kappa_R^+=-1$. Since $\kappa_j^+$ and $\mathcal{P}_{j,i}$ both change sign between the chains, the same-branch transitions take the fraction $(1-\mathcal{P}_i)/2$ of the weight of dot $i$ in both chains, i.e., the full weight of the outer dots and none of the inner-dots, and the crossed transitions the reverse, as stated in App.~C of the main text. Where the weight of a dot vanishes, Eq.~(C3) of the main text is indeterminate, $0/0$: the junction MP of a dot is defined only for the transitions that reside on it.

\subsection{Coupler-induced boundary renormalization}\label{sec:SM_MP_renorm}

In the Kitaev benchmark of Sec.~\ref{sec:SM_MP_chain}, the shift $\delta\epsilon_\dw^c$ of the inner-dots of both chains gives $\mu_E=\epsilon_\dw$ and $\mu_I=\epsilon_\dw+\delta\epsilon_\dw^c$, i.e., $\mu=\varepsilon_\dw\equiv\epsilon_\dw+\delta\epsilon_\dw^c/2$ and $\delta=-\delta\epsilon_\dw^c/2$, and preserves the mirror symmetry of the junction. At $|t|=\Delta=\Delta_p$, Eq.~(C1) of the main text gives
\be
    \mathcal{P}_E^K\mathcal{P}_I^K = \frac{t^2\Delta^2}{(\mu\delta)^2-(\Delta^2+\mu^2)(t^2+\delta^2)}=-\frac{\Delta_p^2}{\Delta_p^2+\varepsilon_\dw^2+(\delta\epsilon_\dw^c/2)^2},
\ee
which is Eq.~(C6) of the main text. With $x\equiv\delta\epsilon_\dw^c/(2\Delta_p)$, its two limits follow directly. In the off-resonant regime, $\varepsilon_\dw\gg\Delta_p$, and to leading order in $\Delta_p/\varepsilon_\dw$,
\be
    \mathcal{P}_I^K\simeq\frac{\Delta_p}{\varepsilon_\dw}\left(\sqrt{1+x^2}+x\right), \quad \mathcal{P}_E^K\simeq-\frac{\Delta_p}{\varepsilon_\dw}\left(\sqrt{1+x^2}-x\right).
\ee
The shift thus displaces the two polarizations in opposite directions at first order in $x$, whereas their product, $-(\Delta_p/\varepsilon_\dw)^2$, depends on it only through the average level. The symmetric off-resonant prescription $\mathcal{P}_{1/2}^{(0)}\simeq\mp\Delta_p/\varepsilon_\dw$ (the $\varepsilon_\dw \gg \Delta_p$ limit of Sec.~V.A of the main text) therefore holds for the global MP up to relative corrections of order $(\delta\epsilon_\dw^c/2\varepsilon_\dw)^2$, but for the individual polarizations only for $|x|\ll1$.

At the isolated sweet spot, $\epsilon_\dw=0$, one has instead $\mu=-\delta=\delta\epsilon_\dw^c/2$, so that Eqs.~\eqref{eq:SM_Kitaev_WqP} and \eqref{eq:SM_MP_Vab} [Eqs.~(C1) and (B3) of the main text] give
\be\label{eq:SM_MP_renorm_SS}
\mathcal{P}_I^K=1, \quad \mathcal{P}_E^K=-\frac{1}{1+2x^2}, \quad W_I^K=\frac{1}{2(1+x^2)}, \quad W_E^K=\frac{1+2x^2}{2(1+x^2)}, \quad \mathcal{V}_e^K=-\mathcal{V}_o^K=-\frac{t_c}{2}\frac{1}{1+x^2}\cos\frac{\phi}{2}.
\ee
The shift neither splits the parity sectors nor changes the $4\pi$-periodicity, and the inner-dot keeps a single Majorana component. The Majorana mode of the inner end, however, spreads onto the outer dot, transferring local spectral weight from $W_I^K$ to $W_E^K$ while preserving $W_I^K + W_E^K = 1$. This depletion of $W_I^K$ reduces both Josephson couplings equally by $(1+x^2)^{-1}$, consistent with the sublinear qubit frequency of Fig.~4(a) of the main text. Electrostatic compensation of the inner-dots sets $x\to0$ and restores $W_I^K \to 1/2$, $\mathcal{P}_E^K$, and the bare couplings.

\section{Charge-Noise Model and Decoherence Rates}\label{sec:SM_noise}

In this section we outline how low-frequency fluctuations of the control parameters translate into qubit decoherence, leading to the pure-dephasing rate in Eq.~(19) of the main text together with the second-order contributions included in the numerical results of Sec.~V. The adiabatic modulation of the qubit frequency by classical Gaussian noise with $1/f$ spectrum is a well-established description of dephasing in solid-state qubits~\cite{SM-Ithier2005, SM-RevModPhys.86.361}. Here we summarize the main steps of the derivation, state the approximations involved, and emphasize the elements specific to our microscopic description.

\subsection{Noise sources and spectral model}\label{sec:SM_noise_model}

We consider electrostatic (charge) noise acting on the microscopic chemical potentials $\lambda_i\in\{\mu_j,\mu_{s,j},\mu_c\}$ of the QDs, the intra-chain hybrid segments, and the coupler [Eq.~(1) and Sec.~III of the main text], where $j$ runs over all the sites of both chains, so that $\lambda_i(t)=\lambda_i^0+\delta\lambda_i(t)$. All other microscopic parameters, such as the tunnel couplings and the fluxes threading the superconducting loops, are kept fixed. The fluctuations $\delta\lambda_i$ are expressed directly in energy units, so that the lever arm of the corresponding gate is absorbed into the noise amplitude; this is how the electrostatic screening of the hybrid coupler enters through its amplitude $A_{\mu_c}^{sc}$ (Table~II of the main text).

Each $\delta\lambda_i$ is modeled as a classical, stationary Gaussian process of zero mean, as appropriate for a large ensemble of weakly coupled two-level fluctuators with a broad distribution of switching rates~\cite{SM-RevModPhys.86.361}. This excludes the random-telegraph noise of a single, strongly coupled fluctuator, and the classical description holds for the low frequencies, $\hbar\omega\ll k_BT$, that dominate dephasing. The different $\lambda_i$ are assumed to fluctuate independently,
\be\label{eq:SM_correlator}
    \langle\delta\lambda_i(\tau)\delta\lambda_j(0)\rangle = \delta_{ij}C_i(\tau), \quad C_i(\tau) = \int_{-\infty}^\infty \frac{d\omega}{2\pi}S_{\lambda_i}(\omega)e^{i\omega \tau},
\ee
with the two-sided $1/f$ spectral density $S_{\lambda_i}(\omega)=2\pi A_i^2/|\omega|$ for $\omega_{ir}\leq|\omega|\leq\omega_{uv}$, and $S_{\lambda_i}(\omega)=0$ outside this band. The amplitude $A_i^2$ is the two-sided spectral density of $\lambda_i$ at 1~Hz. The infrared cutoff $\omega_{ir}$ is commonly identified with the inverse of the total acquisition time of the experiment~\cite{SM-Ithier2005}. The upper limit $\omega_{uv}$ of the $1/f$ behavior only needs to lie well above $1/t_\mathrm{exp}$: it fixes the total variance $C_i(0)=2A_i^2\ln(\omega_{uv}/\omega_{ir})$ but, as shown below, it does not enter the dephasing rate. It is used only to fix the amplitudes $A_i$ from the total variances $\sigma_i^2=C_i(0)$, cf. Table~II of the main text. Correlated fluctuations of neighboring sites, e.g., due to capacitive cross-talk between gates, would add cross-spectral densities, and the corresponding mixed terms, to the rates derived below.

\subsection{Pure dephasing}\label{sec:SM_dephasing}

In either global-parity sector, the projected Josephson Hamiltonians of Eqs.~(9) and (11) of the main text take the pseudo-spin-$1/2$ form $V^{JJ}_\mathrm{even/odd}=\vec{d}\cdot\vec{\sigma}$, with $\vec{\sigma}=(\sigma_x,\sigma_y,\sigma_z)$ (cf. Sec.~III.A) and $\Omega_q=2|\vec{d}|$, where $\vec{d}=(\Re[\mathcal{V}_e],-\Im[\mathcal{V}_e],-\mathcal{E})$ in the even sector and $\vec{d}=(\Re[\mathcal{V}_o],-\Im[\mathcal{V}_o],0)$ in the odd sector. Since the analysis is identical in both sectors, we drop the sector label hereafter, $V^{JJ}\equiv V^{JJ}_\mathrm{even/odd}$. A fluctuation enters as $\delta\lambda_i\partial_{\lambda_i}\vec{d}\cdot\vec{\sigma}$. Its component along the quantization axis $\vec{d}$ modulates the qubit splitting and causes pure dephasing, whereas its transverse component, $\vec{d}\times\partial_{\lambda_i}\vec{d}$, induces transitions only through noise at the qubit frequency, which causes relaxation (Sec.~\ref{sec:SM_relaxation}). Since the $1/f$ spectral weight is concentrated at $\hbar\omega\ll\Omega_q$, the qubit follows the slow fluctuations adiabatically, up to corrections of relative order $\hbar\omega/\Omega_q$, provided that the qubit doublet remains spectrally isolated from the other states of the junction. The qubit frequency then takes, at each instant, its value for the instantaneous parameters, and to second order
\be\label{eq:SM_dOmega}
    \delta\Omega_q(t) = \sum_i\partial_{\lambda_i}\Omega_q\delta\lambda_i(t) + \frac{1}{2}\sum_{i,j}\partial_{\lambda_i}\partial_{\lambda_j}\Omega_q\delta\lambda_i(t)\delta\lambda_j(t) + \mathcal{O}(\delta\lambda^3).
\ee
For the two-level model, the slope $\partial_{\lambda_i}\Omega_q=2\vec{d}\cdot\partial_{\lambda_i}\vec{d}/|\vec{d}|$ is purely longitudinal, whereas the curvature
\be\label{eq:SM_curvature}
    \partial_{\lambda_i}\partial_{\lambda_j}\Omega_q = \frac{2\vec{d}\cdot\partial_{\lambda_i}\partial_{\lambda_j}\vec{d}}{|\vec{d}|} + \frac{2(\vec{d}\times\partial_{\lambda_i}\vec{d})\cdot(\vec{d}\times\partial_{\lambda_j}\vec{d})}{|\vec{d}|^3}
\ee
also contains a level-repulsion term generated by the adiabatic tilt of the quantization axis. This is the only way in which transverse noise enters pure dephasing, and it becomes relevant at first-order sweet spots. In our description, the fluctuating $\lambda_i$ are microscopic parameters, whereas $\Omega_q$ depends on them through the effective low-energy couplings obtained by integrating out the hybrid segments and the coupler (Table~I of the main text). A QD potential $\mu_j$ only shifts the on-site energies $\epsilon_{j,\sigma}$. A hybrid potential $\mu_s$ modifies, through both the numerators and the cotunneling denominator $\Lambda_s$, all the couplings mediated by that segment: the on-site renormalizations of its two neighboring QDs and the bond between them. The coupler potential $\mu_c$ acts analogously through $H_0^c$ and $H_T^c$ [Eqs.~(13) and (14) of the main text]. Differentiating with respect to the microscopic $\lambda_i$ therefore automatically accounts for the correlated on-site and bond fluctuations induced by a single microscopic fluctuation. The numerical rates of the main text are obtained by evaluating these derivatives on the transition frequency of the full microscopic junction (Secs.~IV.A and V.B of the main text, cf. Sec.~\ref{sec:SM_bdg_formalism}); the two-level model only makes the structure of the expansion explicit. Since every QD and hybrid segment carries its own noise source, the number of terms in the sums grows with the chain length $N$.

During a free evolution of duration $t$, as in a Ramsey experiment, a superposition of the qubit eigenstates accumulates the random phase $\delta\varphi(t)=\hbar^{-1}\int_0^t dt'\delta\Omega_q(t')$, and its coherence is reduced by the factor $\langle e^{i\delta\varphi(t)}\rangle$, averaged over noise realizations. We retain the first two cumulants,
\be\label{eq:SM_cumulant}
    \langle e^{i\delta\varphi}\rangle\simeq \exp\left[ i\langle\delta\varphi\rangle - \frac{1}{2}\left(\langle\delta\varphi^2\rangle - \langle\delta\varphi\rangle^2\right) \right],
\ee
which is exact when only the first-order terms of Eq.~\eqref{eq:SM_dOmega} contribute, since $\delta\varphi$ is then Gaussian, and otherwise describes the onset of the decay~\cite{SM-Ithier2005}. The mean, $\langle\delta\varphi\rangle=(t/2\hbar)\sum_i\partial_{\lambda_i}^2\Omega_qC_i(0)$, is a static frequency shift, which is absorbed into the calibrated qubit frequency and does not dephase the qubit. In the variance, first- and second-order terms do not interfere, since odd moments of zero-mean Gaussian fluctuations vanish, and Wick's theorem reduces the four-point correlators to products of two-point ones. Since the noise is stationary, the double integral reduces to a single one over the delay $\tau$ between the two fluctuations, and the decay exponent in Eq.~\eqref{eq:SM_cumulant} reads
\be\label{eq:SM_variance}
    \frac{1}{2}\left(\langle\delta\varphi^2\rangle-\langle\delta\varphi\rangle^2\right)=\frac{1}{\hbar^2}\int_0^td\tau\,(t-\tau)\left[ \sum_i(\partial_{\lambda_i}\Omega_q)^2C_i(\tau) + \frac{1}{2}\sum_{i,j}(\partial_{\lambda_i}\partial_{\lambda_j}\Omega_q)^2C_i(\tau)C_j(\tau) \right].
\ee
For the $1/f$ spectrum and $1/\omega_{uv}\ll|\tau|\ll1/\omega_{ir}$, $C_i(\tau)\simeq2A_i^2\ln(1/\omega_{ir}|\tau|)$. The integral in Eq.~\eqref{eq:SM_variance} is then dominated by the fluctuations slower than the free evolution, which remain frozen during a single run, and to leading order in the logarithm $\int_0^td\tau(t-\tau)C_i(\tau)\simeq A_i^2t^2\ln[1/(\omega_{ir}t)]$ and $\int_0^td\tau(t-\tau)C_i(\tau)C_j(\tau)\simeq 2A_i^2A_j^2t^2\ln^2[1/(\omega_{ir}t)]$. Evaluating the result at $t=t_\mathrm{exp}$ (Table~II of the main text) and defining $\Gamma_\varphi^2=(\langle\delta\varphi^2\rangle-\langle\delta\varphi\rangle^2)/(2t_\mathrm{exp}^2)$, we obtain
\be\label{eq:SM_gamma_full}
    \Gamma_\varphi^2=\frac{1}{\hbar^2}\sum_iA_i^2\left(\frac{\partial\Omega_q}{\partial\lambda_i}\right)^2\ln\left(\frac{1}{\omega_{ir}t_\mathrm{exp}}\right) + \frac{1}{\hbar^2}\sum_{i,j}A_i^2A_j^2\left(\frac{\partial^2\Omega_q}{\partial\lambda_i\partial\lambda_j}\right)^2\ln^2\left(\frac{1}{\omega_{ir}t_\mathrm{exp}}\right),
\ee
so that the coherence decays as $\exp(-\Gamma_\varphi^2t^2)=\exp[-(t/T_\varphi)^2]$ with $T_\varphi=1/\Gamma_\varphi$. The first term is Eq.~(19) of the main text. In the second term, all diagonal ($i = j$) and cross-derivative ($i \neq j$) contributions across the independent microscopic gates give $\Gamma_{\varphi,2}^2$ in Sec.~V of the main text, capturing both the local curvature at first-order sweet spots and the inter-dot level-repulsion cross terms that dominate the large-detuning splitting-noise tail across all chain lengths while remaining negligible throughout the coupler- and polarization-noise plateaus of extended chains ($N \ge 6$).

Three approximations underlie Eq.~\eqref{eq:SM_gamma_full}. (i) Leading logarithm: for simplicity, we neglect the Euler constant $\gamma_E$ in $C_i(\tau)\simeq2A_i^2\{\ln[1/(\omega_{ir}|\tau|)]-\gamma_E\}$, together with the subleading terms generated by the $\tau$ integrals, which barely change the rates since the logarithm is larger. (ii) Fixed evaluation time: the logarithm depends weakly on $t$, so that the decay is not strictly Gaussian. We evaluate at a single, short free-evolution time $t_\mathrm{exp}$ for all configurations. Since the rates decrease with $t$, and the time scale of the decay, $t\sim T_\varphi$, largely exceeds $t_\mathrm{exp}$ for the optimized and longer chains, this choice overestimates the dephasing rates, and the coherence times reported in the main text are therefore conservative estimates. (iii) Taylor expansion: Eq.~\eqref{eq:SM_dOmega} assumes small fluctuations, over which $\Omega_q$ varies smoothly.

\subsection{Coupler susceptibility and first-order sweet spots}\label{sec:SM_coupler_sweetspots}

The first-order term of Eq.~\eqref{eq:SM_gamma_full} vanishes wherever the linear susceptibility $\partial_{\lambda_i}\Omega_q$ does. For the coupler gate, these first-order sweet spots can be obtained analytically from the leading-order qubit frequency, Eq.~(16) of the main text. In the hybrid coupler architecture, the inter-chain coupling emerges from the coherent superposition of normal elastic cotunneling (ECT) and anomalous crossed Andreev reflection (CAR). At the chain sweet spot, for the symmetric gauge choices where the coupler superconducting phase aligns with the real axis ($\chi = 0$ and $\chi = \pi$, parameterized by $s_\chi = \cos(\chi) = \pm 1$), the normal and anomalous channels are collinear and the leading-order effective coupling $2t_{\mathrm{eff}}(\mu_c) = \Omega_q^{(0)}(\mu_c)$ reduces to the rational function:
\be \label{eq:t_eff}
t_{\mathrm{eff}}(\mu_c) \approx \frac{t_c^2}{2} \left| \frac{[\mu_c \cos(\theta) + V_{z,c}]\cos \left (\frac{\phi}{2} \right ) + s_\chi \Gamma_c \sin(\theta)}{\mu_c^2 + \Gamma_c^2 - V_{z,c}^2} \right|.
\ee

Differentiating Eq.~\eqref{eq:t_eff} with respect to $\mu_c$ and solving the first-order sweet-spot condition $\partial_{\mu_c}\Omega_q^{(0)} = 0$ [Eqs.~(20) and (21) of the main text] yields the exact analytical roots as a function of the phase bias $\phi$:
\be 
\tilde{\mu}_c^\pm(\phi) = -\left[ V_{z,c} \sec(\theta) + s_\chi \Gamma_c \tan(\theta)\sec\left(\frac{\phi}{2}\right) \right] \mp \sqrt{\left[ V_{z,c} \tan(\theta) + s_\chi \Gamma_c \sec(\theta)\sec\left(\frac{\phi}{2}\right) \right]^2 - \Gamma_c^2 \tan^2\left(\frac{\phi}{2}\right)} \,.
\ee
In the Zeeman-dominated regime ($V_{z,c} \gg \Gamma_c$), this expression is accurately approximated by
\be
\tilde{\mu}_c^\pm(\phi) \approx -(V_{z,c} \pm s_\chi \tilde{\Gamma}_c) \left[ \sec(\theta) \pm \tan(\theta) \right] \, ,
\ee
where $\tilde{\Gamma}_c = \Gamma_c \sec(\phi/2)$. Notably, at $\phi=0$ the $\tan^2(\phi/2)$ term under the square root vanishes identically, so that this factorized expression becomes exact for arbitrary values of $\Gamma_c = \tilde{\Gamma}_c$, directly reproducing Eq.~(22) of the main text. These analytical solutions emerge from the linear superposition of the Zeeman energy and the induced pairing, scaled by the spin-orbit mixing angle $\theta$. In the absence of induced superconductivity in the coupler ($\Gamma_c = 0$), this expression seamlessly recovers the normal-dot coupler sweet spots $\tilde{\mu}_c^\pm = -V_{z,c} [\sec(\theta) \pm \tan(\theta)]$.

\subsection{Longitudinal relaxation}\label{sec:SM_relaxation}

Longitudinal relaxation, at the rate $\Gamma_1 = 1/T_1$, is driven by noise at the qubit frequency acting through the transverse component of $\partial_{\lambda_i}\vec{d}$ perpendicular to the quantization axis $\vec{d}$. Geometrically, the transverse matrix element between the qubit eigenstates $\ket{0}$ and $\ket{1}$ is
\be
|M_{01,\lambda_i}| = \left|\bra{0}\partial_{\lambda_i} V^{JJ}\ket{1}\right| = \frac{|\vec{d} \times \partial_{\lambda_i}\vec{d}|}{|\vec{d}|} \, .
\ee
Within Fermi's golden rule, summing over all independent microscopic gates for the extrapolated symmetric $1/f$ spectrum of Sec.~\ref{sec:SM_noise_model} yields
\be\label{eq:SM_Gamma1}
\Gamma_1 = \sum_i \frac{|M_{01,\lambda_i}|^2}{\hbar^2}\left[S_{\lambda_i}(\Omega_q/\hbar) + S_{\lambda_i}(-\Omega_q/\hbar)\right] = \sum_i \frac{4\pi A_{\lambda_i}^2}{\hbar\Omega_q}\,|M_{01,\lambda_i}|^2 \, .
\ee

At the Majorana sweet spot ($\mathcal{E} \to 0$), the Bloch vector lies in the equatorial plane, so longitudinal fluctuations of the Josephson coupling $\partial_{\lambda_i} \mathcal{V}_{e/o}$ drop out of $|M_{01,\lambda_i}|$ whenever they do not rotate its complex phase. For a real coupling (normal QD coupler, or hybrid coupler at $\phi = 0$ and $\chi \in \{0,\pi\}$), relaxation is therefore governed solely by fluctuations of the diagonal parity splitting, $|M_{01,\lambda_i}| \approx |\partial_{\lambda_i} \mathcal{E}|$.

\textit{Central coupler channel} ($\lambda = \mu_c$):

In the global odd-parity sector, left-right mirror symmetry pins the diagonal detuning identically to zero ($\mathcal{E}^{\mathrm{odd}} = 0$), yielding an exact geometric cancellation $M_{01,c}^{\mathrm{odd}} = 0$ (for general $(\phi,\chi)$ with $\phi \neq 0$ and $\Gamma_c\cos\chi \neq 0$, a weak phase rotation of $\mathcal{V}_o$ arises but remains negligible). In the even-parity sector, $\mu_c$ shifts the diagonal splitting $\mathcal{E} = (\mathcal{E}_{oo} - \mathcal{E}_{ee})/2$ only through the local boundary Hamiltonian $H_0^c$ [Eq.~(13) of the main text]. Evaluating $\bra{oo}H_0^c\ket{oo} - \bra{ee}H_0^c\ket{ee}$ with the local inner-dot BCS charge $q_{I,\dw} = \bra{o}\hat{n}_{I,\dw}\ket{o} - \bra{e}\hat{n}_{I,\dw}\ket{e}$ of Sec.~\ref{sec:SM_MP_spinful} yields
\be
\delta\mathcal{E}(\mu_c) \approx q_{I,\dw}\,\delta\epsilon_\dw^c + \mathcal{O}(\lambda H_0^c) \, ,
\ee
where the subleading $\mathcal{O}(\lambda H_0^c)$ terms stem from virtual spin-up hybridization ($V_y^c, \Delta_s^c$). At the sweet spot ($q_{I,\dw} \to 0$, cf. Sec.~\ref{sec:SM_MP_renorm}), the leading spin-down shift cancels identically, leaving $|M_{01,c}^{\mathrm{even}}|$ strongly suppressed (and exponentially suppressed with chain length $N$, since the outer MZM decouples from the central junction). 

Moreover, since $\partial_{\mu_c}\delta\epsilon_\dw^c\propto \varepsilon_c^{-2}$, and $\partial_{\mu_c}V_y^c \propto \varepsilon_c^{-2}$ while $\Omega_q \propto \varepsilon_c^{-1}$ in the normal-coupler regime, Eq.~\eqref{eq:SM_Gamma1} gives $T_1[\mu_c] \propto \varepsilon_c^3$ (regularized to a finite plateau $\propto \varepsilon_{sc}^3$ for a hybrid coupler). Consequently, coupler-induced $1/f$ relaxation is orders of magnitude slower than coupler pure dephasing throughout the operational window. 

Only when a normal QD coupler crosses the Fermi level ($\varepsilon_c \lesssim t_c$) does strong hybridization with the resonant coupler level enhance $|M_{01}|$ and mix qubit states with coupler charge degrees of freedom; while $1/f$ noise remains weak at GHz frequencies, realistic high-frequency baths (e.g., ohmic or phonon environments) could then activate relaxation, a regime avoided altogether by the gapped hybrid coupler ($\Gamma_c > V_{z,c}$).

\textit{Splitting-noise tail} ($\lambda_i = \mu_i$):

Independent gate fluctuations on a single QD $i$ belonging to chain $\alpha \in \{L,R\}$ break left--right symmetry and shift only that chain's parity splitting $\mathcal{E}_\alpha = \mathcal{E}_{o,\alpha} - \mathcal{E}_{e,\alpha}$. Because $\mathcal{E}^{\mathrm{even}} = (\mathcal{E}_L + \mathcal{E}_R)/2$ and $\mathcal{E}^{\mathrm{odd}} = (\mathcal{E}_L - \mathcal{E}_R)/2$, both global parity sectors acquire the same diagonal sensitivity, $|\partial_{\mu_i}\mathcal{E}^{\mathrm{even}}| = |\partial_{\mu_i}\mathcal{E}^{\mathrm{odd}}| = |\partial_{\mu_i}\mathcal{E}_\alpha|/2$. By the Hellmann--Feynman theorem, $\partial_{\mu_i}\mathcal{E}_\alpha = \bra{\Psi_o}\hat{n}_i\ket{\Psi_o} - \bra{\Psi_e}\hat{n}_i\ket{\Psi_e} = q_i$, so Eq.~\eqref{eq:SM_MP_id} directly links longitudinal relaxation to the local MP defect:
\be
|M_{01,\mu_i}| = \frac{|q_i|}{2} \approx \frac{1}{2}\,W_i\sqrt{1 - \mathcal{P}_i^2} \, , \qquad \Gamma_1 \approx \frac{\pi A_{\mu_i}^2}{\hbar\Omega_q} \sum_{i} W_i^2\left(1 - \mathcal{P}_i^2\right) \, .
\ee
As the coupler is detuned into the splitting-noise tail ($\Omega_q \propto \varepsilon_c^{-1}$), $1/f$ relaxation therefore follows the same asymptotic power law as second-order splitting-noise dephasing, $T_1 \propto \Omega_q \propto \varepsilon_c^{-1}$, as both originate from the same transverse matrix elements $|M_{01,\mu_i}|$. However, $T_1$ remains strictly subdominant to $T_\varphi$ throughout the tail (and is exponentially suppressed as $N$ grows and $\mathcal{P}_i \to 1$), justifying the pure-dephasing approximation ($T_2 \approx T_\varphi$) adopted in the main text.

\section{Numerical Methods: Explicit-Hybrid BdG Model and Optimization}\label{sec:SM_bdg_formalism}

This section summarizes the numerical framework used to evaluate qubit spectra, sweet spots, and decoherence rates beyond second-order perturbation theory and across arbitrary chain lengths. We introduce the explicit-hybrid Bogoliubov--de Gennes (BdG) Hamiltonian in Sec.~\ref{sec:SM_bdg_hamiltonian}, detail the CMA-ES isolated-chain optimization protocol in Sec.~\ref{sec:SM_cmaes}, and describe the single-diagonalization evaluation of pure-dephasing and relaxation rates in Sec.~\ref{sec:SM_pert_suscept}.

\subsection{Explicit-hybrid BdG Hamiltonian}\label{sec:SM_bdg_hamiltonian}

Beyond the second-order perturbative elimination of Sec.~\ref{sec:SM_microscopic_model}, strong tunneling and near-resonant coupler regimes ($\Lambda_c \to 0$) require retaining all superconducting hybrid segments explicitly. Because Coulomb interactions are neglected throughout this work, the microscopic junction can be solved exactly at the single-particle Bogoliubov--de Gennes (BdG) level across arbitrary chain lengths. 

Working in the $4\times 4$ Nambu spinor basis $\hat{\Psi}_j = (\psi_{j,\uparrow}, \psi_{j,\uparrow}^\dagger, \psi_{j,\downarrow}, \psi_{j,\downarrow}^\dagger)^T$ of Sec.~\ref{sec:SM_microscopic_model}, each proximitized hybrid segment is described by dressing its bare semiconductor block $\hat{h}_{0,j} = \mu_j\,\sigma_0\tau_z + V_{z,j}\,\sigma_z\tau_z$ with the static ($\omega \to 0$) superconducting lead self-energy $\hat{\Sigma}_{s,j}(0) = -\Gamma_j\,\sigma_y[\cos(\varphi_j)\,\tau_y + \sin(\varphi_j)\,\tau_x]$, where $\varphi_j$ is the superconducting phase of the lead. Every site $j$ of the array thus enters through the unified $4\times 4$ on-site block
\be 
\hat{H}_{jj} = \mu_j\,\sigma_0\tau_z + V_{z,j}\,\sigma_z\tau_z - \Gamma_j\,\sigma_y\!\left[\cos(\varphi_j)\,\tau_y + \sin(\varphi_j)\,\tau_x\right] ,
\ee 
with $\Gamma_j = 0$ on normal QDs, $\Gamma_j = \Gamma_s$ ($\varphi_j = \mp\phi/2$) on the left/right intra-chain hybrids, and $\Gamma_{k_c} = \Gamma_c$ ($\varphi_{k_c} = \chi$) on the central coupler at site $k_c = 2N$ (with total length of the junction $L^J = 4N - 1$).

Coupling neighboring sites via the spin-orbit tunneling matrix $\hat{h}_{T,j} = t_j\cos(\theta_j/2)\,\sigma_0\tau_z - i\,t_j\sin(\theta_j/2)\,\sigma_y\tau_z$ introduced in Sec.~\ref{sec:SM_microscopic_model} assembles the full $4L^J \times 4L^J$ block-tridiagonal BdG Hamiltonian $\hat{H}_{\mathrm{BdG}}$ with off-diagonal blocks $\hat{H}_{j,j+1} = \hat{H}_{j+1,j}^\dagger = \hat{h}_{T,j}$, where $t_j = t$ on intra-chain bonds and $t_j = t_c$ on the two coupler links ($j = k_c - 1, k_c$). From its two lowest positive eigenvalues ($0 \le E_0 \le E_1$), the exact many-body qubit transition energies in the global even- and odd-parity sectors follow as $\Omega_q^{\mathrm{even/odd}} = E_1 \pm P_{\mathrm{GS}} E_0$, where the ground-state fermion parity $P_{\mathrm{GS}} = \mathrm{sgn}[\mathrm{Pf}(-i\,U_{\mathrm{Maj}}\hat{H}_{\mathrm{BdG}}U_{\mathrm{Maj}}^\dagger)]$ is evaluated in the real Majorana basis~\cite{SM-Kitaev2001}.

\subsection{CMA-ES sweet-spot optimization}\label{sec:SM_cmaes}

Because explicit-hybrid renormalizations shift the Majorana sweet spots away from Eq.~(6) of the main text and break the perturbative coordination scaling $\mu_{\mathrm{bulk}} - V_z = 2(\mu_{\mathrm{edge}} - V_z)$ for $N \ge 3$, we determine the independent potentials $\mathbf{x} = (\mu_{\mathrm{edge}}, \mu_{\mathrm{bulk}}, \mu_s)$ [reducing to $(\mu_{\mathrm{edge}}, \mu_s)$ for $N = 2$] on isolated explicit-hybrid chains using CMA-ES~\cite{SM-Deb2000, SM-Hansen2016}. The algorithm minimizes the multiobjective cost function
\be 
\mathcal{F}(\mathbf{x}) = -\mathcal{P} - \kappa_{\mathrm{out}}\,W_{\mathrm{out}} - \kappa_{\mathrm{gap}}\,(\mathcal{E}_1-\mathcal{E}_0) + \kappa_{\mathrm{gs}}\,\mathcal{E}_0 + \mathcal{L}_{\mathrm{pen}}(\mathbf{x}) \, ,
\ee 
where $\mathcal{P}$ is the global MP of the isolated chain, $W_{\mathrm{out}}$ is the zero-mode probability weight localized on the outer QD, and the balanced reference weights are $(\kappa_{\mathrm{out}}, \kappa_{\mathrm{gap}}, \kappa_{\mathrm{gs}}) = (0.2, 0.075, 0.1)$. 

The quadratic penalty $\mathcal{L}_{\mathrm{pen}}(\mathbf{x})$ enforces five feasibility constraints: (i) vanishing zero-mode splitting ($\mathcal{E}_0 \le 10^{-8}\Delta$ and $\mathcal{E}_0/(\mathcal{E}_1-\mathcal{E}_0) \le 0.02$), (ii) high global MP ($\mathcal{P} \ge 0.99995$), (iii) a minimum excitation-gap floor $(\mathcal{E}_1-\mathcal{E}_0) \ge 2.0$~GHz, (iv) bounded bulk-QD leakage ($W_{\mathrm{bulk}} \le 0.15$) to preserve edge localization, and (v) a soft intra-chain ABS detuning barrier $\varepsilon_{A,s} = \sqrt{\mu_s^2 + \Gamma_s^2} - V_{z,s} \ge  2.5$~GHz, which is inactive in the off-resonant reference regime ($\varepsilon_{A,s} \ge 24.2$~GHz) while preventing near-resonant ABS sweet-spot configurations when $V_{z,s} = \Gamma_s$. For the $N = 3^*$ configuration in Fig.~5 of the main text, the objective instead maximizes the excitation gap subject to $\mathcal{P} \ge 0.96$.

\subsection{Evaluation of dephasing and relaxation}\label{sec:SM_pert_suscept}

To obtain both the channel-resolved and total pure dephasing rates from Eq.~\eqref{eq:SM_gamma_full}, we exploit the fact that $\hat{H}_{\mathrm{BdG}}$ depends linearly on every local gate potential $\lambda_s \in \{\mu_j, \mu_{s,j}, \mu_c\}$ across all $L^J$ sites, with perturbation operator $V_s \equiv \partial_{\lambda_s}\hat{H}_{\mathrm{BdG}} = \Pi_s(\sigma_0\tau_z)$ (where $\Pi_s$ projects onto site $s$) and $\partial_{\lambda_s}\partial_{\lambda_r}\hat{H}_{\mathrm{BdG}} \equiv 0$. From a single diagonalization $\hat{H}_{\mathrm{BdG}}\ket{\psi_m} = E_m\ket{\psi_m}$, first-order Hellmann--Feynman and exact second-order Rayleigh--Schr{\"o}dinger perturbation theory directly yield 
\be 
\frac{\partial E_n}{\partial \lambda_s} = \bra{\psi_n} V_s \ket{\psi_n} \, , \qquad \frac{\partial^2 E_n}{\partial \lambda_s \partial \lambda_r} = 2\,\Re \sum_{m \neq n} \frac{\bra{\psi_n} V_s \ket{\psi_m} \bra{\psi_m} V_r \ket{\psi_n}}{E_n - E_m} \, ,
\ee 
from which $\partial_{\lambda_s}\Omega_q$ and $\partial_{\lambda_s}\partial_{\lambda_r}\Omega_q$ follow immediately via $\Omega_q^{\mathrm{even/odd}} = E_1 \pm P_{\mathrm{GS}} E_0$. 

Combining the first-order and diagonal second-order contributions of all independent sites in quadrature yields the individual spatial noise channels ($T_\varphi[\mu_{\mathrm{out}}]$, $T_\varphi[\mu_{\mathrm{bulk}}]$, $T_\varphi[\mu_{\mathrm{in}}]$, $T_\varphi[\mu_s]$, and $T_\varphi[\mu_c]$), whereas summing the entire Hessian---including all off-diagonal cross-derivative pairs across QDs, hybrids, and the coupler---gives the total pure dephasing rate $\Gamma_\varphi$.
Crucially, because the global dephasing rate is evaluated directly on the full coupled explicit-hybrid junction $\hat{H}_{\mathrm{BdG}}$---rather than from isolated chains or a statically eliminated coupler---it automatically captures all coupler-induced renormalizations and direct hybridization effects on the inner QDs beyond the second-order perturbative approximation, including uncompensated anomalous pairing shifts and strong-coupling level repulsion across $\Lambda_c \to 0$ even after linear gate compensation ($\mu_{\mathrm{in}} = \mu_{\mathrm{edge}} - \delta\epsilon_\downarrow^c$) is applied.

The same single-diagonalization matrix elements $\bra{\psi_1}V_s\ket{\psi_m}$ directly yield the longitudinal relaxation rate $\Gamma_1$ of Sec.~\ref{sec:SM_relaxation}. Expressing $\delta H = \delta\lambda_s \sum_\sigma \hat{n}_{s,\sigma} = \frac{1}{2}\delta\lambda_s\hat{\Psi}^\dagger V_s\hat{\Psi} + \mathrm{const.}$ in the Bogoliubov basis of $\hat{H}_{\mathrm{BdG}}$ (where particle-hole symmetry $\mathcal{C} = \sigma_0\tau_x\mathcal{K}$ enforces $\mathcal{C}V_s\mathcal{C}^{-1} = -V_s$ and defines $\ket{\bar{\psi}_0} = \mathcal{C}\ket{\psi_0}$ with eigenvalue $-E_0$), the exact many-body transverse matrix elements between the qubit states are
\be
M_{01,s}^{\mathrm{even}} = \bra{\psi_1} V_s \ket{\bar{\psi}_0} \, , \qquad M_{01,s}^{\mathrm{odd}} = \bra{\psi_1} V_s \ket{\psi_0}\, ,
\ee
with the two expressions interchanged when $P_{\mathrm{GS}} = -1$ and we sum over all independent local gates following Eq.~\eqref{eq:SM_Gamma1} for the extrapolated $1/f$ spectrum of Sec.~\ref{sec:SM_relaxation}. When $E_0 \to 0$ numerically in long chains at symmetric phase biases ($\phi = 0$, $\chi \in \{0,\pi\}$), we rotate the degenerate $\{\ket{\psi_0},\ket{\bar{\psi}_0}\}$ subspace into eigenstates of the mirror operator so that $M_{01,s}^{\mathrm{even}}$ and $M_{01,s}^{\mathrm{odd}}$ do not mix artificially.

\renewcommand{\bibsection}{\section*{Supplemental References}}

\providecommand{\noopsort}[1]{}\providecommand{\singleletter}[1]{#1}%

\makeatother
\endgroup

\end{document}